\documentclass[a4paper,11pt]{article}
\pdfoutput=1
\usepackage{jcappub}
\usepackage{ulem}
\usepackage{booktabs}
\usepackage{array}
\usepackage{bm}
\usepackage{xcolor}
\usepackage{float}
\usepackage{arydshln}
\usepackage{subcaption}
\usepackage{multirow}
\usepackage{amsthm,amsmath,amssymb,hyperref,mathrsfs}
\usepackage{cancel}
\usepackage{comment}

\allowdisplaybreaks

\renewcommand{\thesection}{\arabic{section}}
\renewcommand{\theequation}{\thesection.\arabic{equation}}

\def\laq{~\raise 0.4ex\hbox{$<$}\kern -0.8em\lower 0.62ex\hbox{$\sim$}~}
\def\gaq{~\raise 0.4ex\hbox{$>$}\kern -0.7em\lower 0.62ex\hbox{$\sim$}~}

\def\beq{\begin{equation}}
\def\eeq{\end{equation}}
\def\bea{\begin{eqnarray}}
\def\eea{\end{eqnarray}}

\def \o {_\text{o}}
\def \oz {|^\text{o}_z}
\def \t {\text}

\def \nex {\notag \\[1ex]}

\def \pa {\partial}

\def \mc {\mathcal}
\def \ms {\mathscr}
\def \pr {\prime}
\def \t {\text}

\def \ka {\epsilon}

\def \ga {\gamma}

\def \Hcal {\mathcal{H}}

\def \U {\Upsilon}

\newcommand{\quotes}[1]{``#1''} 
\usepackage{amsmath, amssymb, amscd}
\usepackage{amsthm}
\usepackage[scr=boondox]{mathalfa}
\usepackage{tikz,tikz-cd}

\newcommand\numberthis{\addtocounter{equation}{1}\tag{\theequation}}

\title{Backreaction Effects on the Observed Celestial Sphere}

\author[a,b]{P. B\'echaz,}
\author[c,d]{F. Ferrarin,}
\author[a,b]{and G. Marozzi}

\affiliation[a]{Dipartimento di Fisica, Universit\`a di Pisa, Largo B. Pontecorvo 3, 56127 Pisa, 
Italy}
\affiliation[b]{Istituto Nazionale di Fisica Nucleare, Sezione di Pisa, Largo B. Pontecorvo 3, 56127 Pisa, Italy}
\affiliation[c]{Center of Gravity, Niels Bohr Institute, Blegdamsvej 17, DK-2100 Copenhagen \O, Denmark}
\affiliation[d]{Niels Bohr International Academy, Niels Bohr Institute, Blegdamsvej 17, DK-2100 Copenhagen \O, Denmark}

\emailAdd{pierre.bechaz@phd.unipi.it}
\emailAdd{francesco.ferrarin@nbi.ku.dk}
\emailAdd{giovanni.marozzi@unipi.it}

\abstract{
We study the cosmological evolution of the celestial two-sphere defined by surfaces of constant redshift, using a set of effective equations averaged over the observed past light-cone. By accounting for a stochastic spectrum of  cosmological perturbations, we quantify the backreaction of inhomogeneities on the dynamical evolution of such an observed two-sphere, and assess how it deviates from the corresponding background evolution. Finally, we explore the implications of these effects for the inference  of the Hubble parameter through such an observable, examining how the backreaction-induced modifications to the evolution of the celestial sphere can affect the value of the inferred $H_0$.}

\keywords{cosmological backreaction, cosmological perturbation theory,
geodesic light-cone gauge, light-cone averaging, relativistic effects
 
\vskip13pt plus8pt minus11pt

\noindent{\bfseries\large\sffamily{Preprints:}}}

\begin{document}

\maketitle

\section{Introduction}
In the era of precision cosmology,  ground- and space-based surveys, such as the Dark Energy Spectroscopic Instrument (DESI) \cite{DESI:2016fyo}, the Vera Rubin Observatory's LSST \cite{Abate:2012za}, the Square Kilometre Array (SKA) \cite{Dewdney:2009tmd}, Euclid \cite{Amendola:2012ys} and the  Nancy Grace Roman Space Telescope \cite{Spergel:2015sza}, can release images of the sky with increasingly higher resolution and depth, opening up new opportunities for current and future observational cosmology. In parallel, the theoretical side needs to keep up. On the one hand, the correct interpretation of data from Large-Scale Structure (LSS) surveys requires predictions for light-cone observables whose precision has to be on par with that of the measurements; on the other, it is equally important to estimate the extent to which these predictions may be impacted by systematic effects that could affect the interpretation of the data. Both precision and accuracy are therefore key ingredients that must be properly accounted for in the analytical evaluation of cosmological observables.

In order to match the level of precision achieved by cosmic surveys and investigate higher-order correlation functions (\textit{i.e.}~non-trivial three-point functions), observables must be computed in perturbation theory beyond the linear approximation. In the literature, there exist different techniques to develop a cosmological perturbation theory to non-linear orders, such as those of \cite{Schmidt:2012ne,Ben-Dayan:2012lcv,
Fanizza:2013doa,Fanizza:2015swa,Fanizza:2020xtv,Mitsou:2020czr,Frob:2021ore,Villey:2025xfz,Bechaz:2025ojy}, and second-order relativistic effects have been derived for various observables, such as the luminosity distance \cite{Ben-Dayan:2012lcv,Umeh:2012pn,Umeh:2014ana,Fanizza:2015swa,Marozzi:2014kua,Scaccabarozzi:2017ncm,Magi:2022nfy,Schiavone:2023olz,Bechaz:2025ojy},  galaxy number count \cite{Bertacca:2014dra,Bertacca:2014wga,Yoo:2014sfa,DiDio:2014lka},  CMB lensing \cite{Marozzi:2016uob,Pratten:2016dsm,Lewis:2016tuj,Marozzi:2016qxl,Marozzi:2016und},  redshift drift \cite{Bechaz:2026hjd} and pulsar time observables \cite{Magi:2026occ,Magi:2026upf}.

Regarding the need for accuracy, one potential source of  systematic effects is as old as modern cosmology itself: the very assumption underlying the standard cosmological model, namely that the Universe is described, on sufficiently large scales, by a homogeneous and isotropic Friedmann--Lema\^itre--Robertson--Walker (FLRW) geometry. Given the inhomogeneous distribution of matter in the late Universe, this crucially rests on a smoothing procedure that removes small-scale inhomogeneities, so that the FLRW metric should be understood as an averaged description. However, as first pointed out in~\cite{Ellis:1984bqf}, Einstein's equations are non-linear and do not commute with averaging: the averaged dynamics of an inhomogeneous Universe differs from the dynamics of a homogeneous model, and inhomogeneities backreact on the large-scale evolution, giving rise to additional backreaction terms \cite{Buchert:1999er,Buchert:2001sa}.

The possibility that this backreaction could affect the late-time expansion, and even mimic dark energy, has motivated an extensive literature (see, \textit{e.g.},~\cite{Buchert:2007ik,Buchert:2011sx,Clarkson:2011zq} for reviews), and a long-standing debate on whether the effect is large, merely relevant, or altogether negligible. Various approaches have investigated the physical origin and potential cosmological implications of late-time backreaction. 
These range from recent studies  of the impact of long-wavelength fluctuations  on the averaged expansion rate \cite{Alvarez:2025kma} and the relation between local and global dynamics in inhomogeneous cosmologies \cite{Buchert:2026thv}, to  phenomenological descriptions in which  the backreaction of non-linear structures is modeled through effective fluids \cite{Giani:2024nnv}. Other recent works have  developed relativistic and non-perturbative approaches  beyond the standard treatment based on  small metric perturbations. In particular, an exact solution of Einstein's equations sourced by an anisotropic fluid has been proposed in \cite{Cadoni:2026etd} as a framework for describing non-linear cosmic structure formation, and subsequently confronted with the observational data from DESI DR2 Baryon Acoustic Oscillation (BAO) measurements and Type Ia supernovae, in order to investigate its implications for the late-time expansion history of the Universe \cite{Cadoni:2026cyh}.
Complementary to these studies of the large-scale dynamics, the  effects of inhomogeneities on light propagation and observables related to distance-redshift relations have been explored using
both relativistic perturbation theory
\cite{Barausse:2005nf,Bonvin:2005ps,Marozzi:2012ib,
Ben-Dayan:2012uam,Ben-Dayan:2012ccq,Ben-Dayan:2013nkf,Breton:2020puw,Fanizza:2019pfp} and exact inhomogeneous
models \cite{Peel:2014qaa,Koksbang:2020zej}, with particular attention to their potential impact on
the inference of cosmological parameters \cite{Ben-Dayan:2014swa,Fanizza:2021tuh}
and the possibility of mimicking apparent dark energy evolution \cite{Ginat:2026fpo,Macpherson:2026bzj,Davari:2026ezk}.
Cosmic inhomogeneities have also been investigated through  other observational tracers of the expansion history, including cosmic chronometers and redshift drift \cite{Koksbang:2021qqc,Koksbang:2023guu}. More recently, model-independent consistency tests based on distance- and expansion-rate measurements have been proposed to study possible deviations from FLRW predictions and to constrain backreaction directly from observations \cite{Koksbang:2026tfw,Davari:2026ezk}.

In any case, at the current level of precision,  small does not mean negligible, since corrections at the percent level are comparable with the targeted accuracy of current and forthcoming cosmological surveys. The debate outlined above has often concerned averages over spatial hypersurfaces, which are not what we observe: supernovae, galaxy surveys and the CMB all probe the Universe along our past light-cone, with the signals propagating along it, and they are labelled by redshift, not cosmic time. Quantifying backreaction in a way that can be confronted with data therefore requires averages free of gauge ambiguities~\cite{Gasperini:2009wp,Gasperini:2009mu} and defined on the light-cone \cite{Gasperini:2011us,Buchert:2022zaa}. 
So far, such a program has mostly targeted distance-redshift-related observables \cite{Ben-Dayan:2012uam,Ben-Dayan:2012ccq,Ben-Dayan:2013nkf,Fanizza:2019pfp} and, through them, the inference of the Hubble parameter $H_0$~\cite{Ben-Dayan:2014swa,Fanizza:2021tuh}, while the geometry of the observed light-cone itself remains largely unexplored.

Inspired by these motivations, in this paper we focus on investigating the celestial two-sphere of constant observed redshift. Its area defines an effective scale factor, and the average of its logarithmic derivative w.r.t.~the redshift, the area expansion rate $E_{\rm eff}$, measures how fast the observed sphere grows as we look deeper into the sky. Therefore, $ E_{\rm eff}$ can be directly related to the dynamical evolution of the observed angular distance-redshift relation. In this respect, the backreaction on $ E_{\rm eff}$ provides a complementary and dynamical characterization of the impact of inhomogeneities  of the LSS to the one obtained from the angular-diameter distance alone, as it probes how their effects evolve on the  past light-cone.

Using the gauge-invariant light-cone average of~\cite{Gasperini:2011us}, with the light-cone foliated by the observed redshift, we derive exact, non-perturbative expressions for $ E_{\rm eff}$ and for the corresponding area acceleration law, and express the former using a physically motivated set of coordinates, called the Geodesic Light-Cone (GLC) coordinates \cite{Gasperini:2011us}, in which the past light-cone and the observed angles are fixed by construction, and the propagation of light is solved at the level of the metric.

Focusing on the area expansion rate, its evaluation requires an explicit model of the inhomogeneities, which we provide in terms of a stochastic background of scalar perturbations as, \textit{e.g.}, in \cite{Ben-Dayan:2012uam,Ben-Dayan:2013nkf}. To this end, building on  previous linear analyses \cite{Fanizza:2020xtv,Fanizza:2023ixk}, we rely on the second-order light-cone perturbation theory developed in \cite{Bechaz:2025ojy} 
 to derive $E_{\rm eff}$ up to second order accounting for all source, path, and observer contributions. Since the first-order correction has vanishing ensemble average, the backreaction arises as a second-order effect. We evaluate it numerically both in a CDM and in a $\Lambda$CDM universe. In agreement with previous studies \cite{Ben-Dayan:2012ccq,Ben-Dayan:2013nkf,Fanizza:2019pfp}, we obtain a result free of infrared and ultraviolet divergences, and essentially independent of the ultraviolet cutoff. We confirm that backreaction is systematically suppressed in $\Lambda$CDM compared to CDM, with the difference becoming more pronounced at low redshift, as a result of the late-time evolution of the gravitational potentials.

In the final part of this manuscript, in the spirit of  \cite{Ben-Dayan:2014swa,Fanizza:2021tuh} -- where the light-cone averaging of \cite{Gasperini:2011us,Ben-Dayan:2012uam,Ben-Dayan:2013nkf,Fanizza:2019pfp} was used to evaluate the impact of the backreaction of a stochastic background of  cosmological perturbations  in connection with the inference of cosmological parameters -- we 
relate the area expansion rate to the determination of $H_0$ that could be inferred from such an observable.
While the background counterpart of $ E_{\rm eff}$ itself is insensitive to the normalization of the area, and hence to the Hubble parameter, its backreaction determines how the inferred value of $H_0$ changes with the redshift at which it is measured. 
In particular, we find that neglecting backreaction effects on the area expansion rate leads to an underestimate of $H_0$ from low-redshift data. A consistent result also follows from the backreaction on the observed luminosity flux. These outcomes highlight the relevance of backreaction for the interpretation of late-time observations even within perturbation theory. In other words, perturbation theory tells us that backreaction does contribute to the inference of $H_0$, but it cannot tell us how much in the regime where the contribution is largest. Answering this requires non-perturbative approaches, such as those of~\cite{Carfora:2024cps,Carfora:2025vjj}. 

The paper is organized as follows. In Sec.~\ref{sec:LC-effective-eqs}, we introduce the gauge-invariant averaging prescription on the past light-cone outlined above, define the effective scale factor of the observed celestial sphere, and derive its evolution equations in the GLC gauge. In Sec.~\ref{sec:LC-pert-theory} we recall from \cite{Fanizza:2020xtv,Bechaz:2025ojy} the linear and non-linear light-cone perturbation theory and its gauge-invariant formulation. Then, in Sec.~\ref{sec:Eeff-perturbations} we apply these tools to derive first- and second-order relativistic corrections to the area expansion rate in a fully gauge-invariant way,  by properly including both source and observer effects. Thereafter, in Sec.~\ref{sec:LC-ensemble-averages} we combine the light-cone and ensemble averages to obtain a spectral decomposition of the area expansion rate, considering 
a stochastic spectrum of cosmological fluctuations of primordial 
origin.  In Sec.~\ref{sec:numerics} we then present our numerical results  in CDM and $\Lambda$CDM, discussing the sensitivity of backreaction effects to the ultraviolet cutoff, their overall magnitude and the dispersion related to our observable. Finally, the impact of backreaction on the inference of the Hubble parameter $H_0$ is analyzed. In conclusion, in Sec.~\ref{sec:conclusions} we summarize our findings and discuss possible directions for future work. 
Technical details related to the full expression of the second-order relativistic effects on the area expansion rate, and the  spectral coefficients with a $k^2$-enhanced momentum dependence, are collected in Appendices~\ref{app:E2full} and \ref{app:Ci-leading}, respectively.

\section{Light-Cone Effective Equations for the Backreaction}
\label{sec:LC-effective-eqs}
The evaluation of  the backreaction generated by the procedure of averaging out inhomogeneities requires both a choice of what to average over (that matches how the expansion is actually measured) and a well-defined averaging prescription  suited for this choice. 
In this section, we build an effective description of the expansion of the Universe from quantities defined on the past light-cone, and labelled by the observed redshift $z$.
This requires a covariant and gauge-invariant notion of integration over regions of constant redshift, which we set up in Subsec.~\ref{subsec:averages}. In Subsec.~\ref{subsec:effeq} we define the effective scale factor and  discuss its homogeneous limit, highlighting explicitly different contributions. We then introduce a system of coordinates that is well-suited for this endeavor in Subsec.~\ref{subsec:GLC}, and we derive the evolution equations for the effective scale factor in this gauge.

\subsection{Gauge-invariant averages on constant-redshift surfaces}
\label{subsec:averages}

We adopt the covariant and gauge-invariant light-cone averaging prescription of~\cite{Gasperini:2011us}, which extends to null hypersurfaces the construction of~\cite{Gasperini:2009wp, Gasperini:2009mu}. Consider the average of a
generic scalar $S$ over an integration region $\Omega$ selected by a window function
$W_\Omega$. If $W_\Omega$ is specified through coordinate conditions, a gauge transformation pulls back the scalar density $\sqrt{-g}\,S$, but not $W_\Omega$, so the result is gauge dependent. If instead $W_\Omega$ is built from scalar fields, the domain is dragged along with the integrand, and the average is gauge invariant.

In particular, let $V(x)$ be a null scalar, $\partial_\mu V\partial^\mu V=0$, whose level set $V=V_0$ is the past light-cone of the observer, and let $k_\mu\equiv\partial_\mu V$ be its null generator. Taking a timelike scalar $A(x)$, satisfying $\partial_\mu A\partial^\mu A<0$, its level sets cut the cone into spacelike 2-surfaces. Following \cite{Ben-Dayan:2013nkf}, these 2-dimensional surfaces can then be seen as an  averaging domain for $S$, with the integral of $S$ over them given by
\begin{equation}
  I(S;V_0,A_0)=\int_{\mathcal M}\t{d}^4x\sqrt{-g}\;
  \delta(V_0-V)\,\delta(A-A_0)\,\big|k^\mu\partial_\mu A\big|\,S(x)\,,
  \label{eq:I_def}
\end{equation}
where $\mathcal{M}$ indicates the full 4-dimensional space-time.
The corresponding average is then defined by
\begin{equation}
  \langle S\rangle_{V_0,A_0}\equiv\frac{I(S;V_0,A_0)}{I(1;V_0,A_0)}\,. 
  \label{eq:avg_def}
\end{equation}
The factor $|k^\mu\partial_\mu A|$ turns the product of $\delta$-functions into the induced area element of the surface, so that $I(1;V_0,A_0)$ is its area. Both the integral $I(S;V_0,A_0)$ and, as a consequence, $\langle S\rangle_{V_0,A_0}$ depend on the observer, through $V$, and on the choice of slicing, through $A$, but not on the coordinates or the gauge used to compute them.

Following the discussion above, we choose $A$ to be the redshift measured by the observer defining the light-cone, $A=z$, with 
\begin{equation}
    1+z\equiv\frac{(u^\mu k_\mu)_\t{s}}{(u^\mu k_\mu)_\t{o}}\,,\label{eq:z}
\end{equation}
where $u$ is the four-velocity of the observer, and the subscripts \quotes{s} and \quotes{o} stand for evaluation at the source and observer positions respectively. The averaging domain is then $\Sigma(V_0,z_\t{s})$, the surface of all sources observed at redshift $z_\t{s}$, which we will refer to as screen space, or light front. This slicing is well defined only if $z$ is strictly monotonic along every ray reaching the observer, $k^\mu\partial_\mu z\neq0$; otherwise, the leaves of the foliation are not causally ordered. Monotonicity can fail inside collapsing regions~\cite{Buchert:2022zaa}, but not in the regime we want to consider. Indeed, we want to model the matter as irrotational dust, a description valid above the scales at which structures virialise, where the redshift is monotonic along the rays. We also take the domain to be the whole surface. In the absence of caustics, $\Sigma(V_0,z_\t{s})$ is closed, with the topology of a sphere, so differentiating integrals over it w.r.t.~$z_\t{s}$ produces no boundary terms.

For the purpose of our work, we study the variation of Eq.~\eqref{eq:I_def} w.r.t.~the slicing parameter. In the first derivative, the expansion of the null congruence,
$\Theta\equiv\nabla_\mu k^\mu$, appears (see also \cite{MasterThesis}):
\begin{equation}
    \frac{\partial}{\partial A_0}I(1;V_0,A_0) = \int_{\mathcal{M}} \t{d}^4x \sqrt{-g} \, \delta(V_0-V) \, \delta(A-A_0) \,\Theta \,. \label{eq:first_der_I}
\end{equation}
The second derivative reads
\begin{align*}
    \frac{\partial^2}{\partial A_0^2}I(1;V_0,A_0) = &  \int_{\mathcal{M}} \t{d}^4x \sqrt{-g} \, \delta(V_0-V) \, \delta(A-A_0)  \\[1ex] & \times \biggl [ \frac{\Theta^2}{k^{\nu}\partial_{\nu}A} + \frac{k^{\mu}\partial_{\mu}\Theta}{k^{\nu}\partial_{\nu}A} - \frac{\Theta}{(k^{\nu}\partial_{\nu}A)^2} k^{\mu}\partial_{\mu} \bigl ( k^{\rho}\partial_{\rho}A \bigr ) \biggr ]. \numberthis
    \label{eq:double_der_I}
\end{align*}

\subsection{The effective scale factor}
\label{subsec:effeq}

The area of the screen space provides a natural scale describing the light-cone. Inspired by this, and following the literature~\cite{Gasperini:2009mu,Buchert:2022zaa}, we define an effective scale factor as
\begin{equation}
  \tilde a(z_\t{s}) \equiv\left(\frac{I(1;V_0,z_\t{s})}{I(1)_{\rm ref}}\right)^{1/2}\,,
  \label{eq:atilde}
\end{equation}
tracking the size of the screen space in terms of the redshift. Here $I(1)_{\rm ref}$ is the area of a reference screen, allowing $\tilde a$ to be dimensionless. Its rate of change with the redshift of the sources
defines the \textit{area expansion rate},
\begin{equation}
  E_{\rm eff}(z)\equiv \frac{1}{\tilde a}\frac{\partial\tilde a}{\partial z_\t{s}}
  =\frac{1}{2\,I(1)}\frac{\partial I(1)}{\partial z_\t{s}}\,,
  \label{eq:Eeff_def}
\end{equation}
where $I(1)\equiv I(1;V_0,z_\t{s})$, and the factor $1/2$ reflects the
2-dimensional nature of the averaging domain. Both $\tilde a$ and $E_{\rm eff}$ are built from integrals of the type of Eq.~\eqref{eq:I_def}, and are therefore gauge invariant by construction. They refer to a physically specified observer and to the class of sources identified by the observed redshift $z_\t{s}$, while they do not refer to any coordinate system.

The area expansion rate measures how the linear size of the screen space changes as the sources are taken at different redshifts. Two effects enter this variation:
\begin{itemize}
  \item The expansion of the Universe, which increases the physical area of the screen space;
  \item The shrinking of the light-cone: since the screen space lies on the past light-cone, it becomes smaller as the sources approach the  observer, collapsing to a point at the vertex.
\end{itemize}

At the background level, both can be read off explicitly. The screen space is a sphere of physical radius $a_\t{s} (\eta_\t{o}-\eta_\t{s})$, whose size grows with the conformal time $\eta$ of the source at the rate
\begin{align}
  \frac{1}{I(1)^{1/2}}\frac{\t{d}}{\t{d}\eta_\t{s}}I(1)^{1/2}
  =\mathcal H_\t{s}-\frac{1}{ \eta_\t{o}-\eta_\t{s}}\,,
\end{align}
where the first term, $\mathcal H_s=(a^{-1}\t{d}a/\t{d}\eta)_{\t{s}}$, is the expansion contribution and the second term, negative and de Sitter-like, is the light-cone contribution. In terms of the source redshift, we can write
\begin{align}
  E^{(0)}_{\rm eff}(z_\t{s})=\frac{1}{1+z_s}
  \left[\frac{1}{\mathcal H_\t{s}(\eta_\t{o}-\eta_\t{s})}-1\right]\,.
  \label{eq:Eeff-bg}
\end{align}
Even in the absence of inhomogeneities, $E_{\rm eff}$ differs from the Hubble rate by a geometric term due to the light-cone. We define the backreaction as the departure of the averaged inhomogeneous area expansion rate from Eq.~\eqref{eq:Eeff-bg}, and it is what we will explicitly compute in Sec.~\ref{sec:Eeff-perturbations}.

\subsection{Effective evolution equations in Geodesic Light-Cone coordinates}
\label{subsec:GLC}
\paragraph{Fully non-linear Geodesic Light-Cone gauge.}
In the following, we evaluate the light-cone integrals introduced above in the Geodesic Light-Cone (GLC) coordinates $x^\mu=(\tau,w,\tilde\theta^a)$, $a=1,2$ \cite{Gasperini:2011us}, defined by
\begin{equation} 
   ds^2 = - 2 \Upsilon \t{d}\tau\t{d}w +\Upsilon^2 \t{d}w^2  + \ga_{ab}(\t{d}\tilde \theta^a-\mc{U}^a \t{d}w)(\t{d}\tilde \theta^b-\mc{U}^b \t{d}w)\,,
   \label{eq:GLCmetric-start}
\end{equation}
with $\Upsilon>0$, $\ga_{ab}$ positive definite, and $\sqrt{-g}=\Upsilon\sqrt{|\gamma|}$. 

Three properties make these coordinates suited to light-cone averaging. First, $w$ is a null coordinate, so identifying $V=w$ defines the past light-cone of the observer on the hypersurface $w=w_\t{o}$. Second, $\partial_\mu\tau$ defines a geodesic flow, $\partial^\nu\tau\,\nabla_\nu\partial_\mu\tau=0$, so $\tau$ can be identified with the proper time of free-falling observers with four-velocity $u_\mu=-\partial_\mu\tau$. Third, the angles are constant along the null rays, $\partial^\mu w\,\partial_\mu\tilde\theta^a=0$, so the light rays reaching the observer are straight lines in coordinate space. As a result, the geodesic equations for the observer and for the light rays are solved at the level of the metric, non-perturbatively. Therefore, instead of solving differential equations along the line of sight for photon propagation, as is usually done already at linear order, observables written in terms of the GLC coordinates depend only on the metric at the source and at the observer. Redshift perturbations, the (integrated) Sachs--Wolfe effect, Redshift-Space Distortions (RSD) and lensing are all encoded in the metric functions rather than in line-of-sight integrals \cite{Fanizza:2015swa,Fanizza:2020xtv,Bechaz:2025ojy}.

With $k_\mu=\partial_\mu w$ and $u_\mu=-\partial_\mu\tau$, one has $u^\mu k_\mu=\Upsilon^{-1}$, and the redshift from Eq.~\eqref{eq:z} takes the exact form
\begin{equation}
  1+z  =\frac{\Upsilon(w_\t{o},\tau_\t{o},\tilde\theta^a)}{\Upsilon(w_\t{o},\tau_\t{s},\tilde\theta^a)}\qquad , \qquad 
  k^\mu\partial_\mu z=(1+z)\,\frac{\partial_\tau\Upsilon}{\Upsilon^2}\,.
  \label{eq:z_GLC}
\end{equation}
Monotonicity of $z$ along the rays thus amounts to $\partial_\tau\Upsilon>0$, \textit{i.e.}~to observed frequencies decreasing towards the source. Trading the integration over $\tau$ for one over $z$, the Jacobian in Eq.~\eqref{eq:I_def} cancels and the light-cone integral reduces to
\begin{equation}
I(S;w_\t{o},z)=\int_{\Sigma(w_\t{o},z)}\t{d}^2\tilde\theta\,\sqrt{|\gamma|}\,S\,,
  \label{eq:I_GLC}
\end{equation}
consistently with $\sqrt{|\gamma|}$ being the area element of the screen space. Finally, the expansion of the null congruence in the GLC coordinates is 
\begin{align}
\Theta=-\Upsilon^{-1}\partial_\tau\log\sqrt{|\gamma|}\, . 
\end{align}

Before moving on, we need to recall that one can recover  the background FLRW metric  by starting from the GLC one and  setting
\begin{equation}
\begin{split}
\tau = t \quad  , \quad w = r+\eta (\tau) \quad  ,  \quad  \Upsilon = a(t) \quad , \quad \mathcal{U}^a = 0 \quad , \quad \ga_{ab} \text{d}\tilde{\theta}^a \text{d}  \tilde{\theta}^b = a^2(t) r^2 \text{d} \Omega^2 \, ,
\end{split}
\label{eq:GLC-background-FLRW}
\end{equation}
where here $t$  stands for the background proper time and $\t{d}\Omega^2 \equiv \t{d}\theta^2 +\sin^2 \theta \t{d}\varphi^2$.
In particular, the vector-like function $\mc{U}^a$ vanishes in the FLRW limit. 

Furthermore, let us remark that the metric of Eq.~\eqref{eq:GLCmetric-start} does not completely specify the gauge, because the   residual gauge transformations given by 
\begin{equation}
    w \rightarrow w^\prime = w^\prime (w) \qquad  , \qquad
      \tilde{\theta}^a \rightarrow \tilde{\theta}^{a \prime} = \tilde{\theta}^{a \prime} (w, \tilde{\theta}^a)  
     \label{eq:glc-residual-freedom}
\end{equation}
preserve the form of the line element. As  highlighted in \cite{Fanizza:2013doa,Fleury:2016htl},  the first above transformation amounts to re-labelling light-cones, while the second one to re-labelling light rays with the angles $\tilde{\theta}^a$ and to  how
such a  labelling is transferred from one past light-cone to another.

\paragraph{Effective evolution equations.} Setting $A=z$ in Eq.~\eqref{eq:first_der_I}, the area expansion rate becomes
\begin{align}
  E_{\rm eff}(z)
&=\frac12\left\langle\frac{\Theta}{k^\mu\partial_\mu z}\right\rangle_{w\o,z}
  =\frac{1}{2(1+z_s)}\left\langle\frac{\Upsilon^2\,\Theta}{\partial_\tau\Upsilon}\right\rangle_{w\o,z}
  =\frac12\left\langle\frac{\partial}{\partial z}\log\sqrt{|\gamma|}\right\rangle_{w\o,z} 
  \nex
  & =\frac{1}{2I(1)}\frac{1}{1+z}\int \t{d}^2 \tilde{\theta} \, \frac{\sqrt{|\ga|}}{\U}\frac{\Theta}{k^\mu \pa_\mu \U^{-1}}\, .
  \label{eq:Eeff_GLC}
\end{align}
From now on we will omit the subscripts \quotes{$w\o,z$} to denote the light-cone average. 
Notice that Eq.~\eqref{eq:Eeff_GLC} is exact. Slicing the cone by $\tau$ instead of $z$, it reduces to the expansion law of~\cite{Buchert:2022zaa}, while in a homogeneous background it reproduces Eq.~\eqref{eq:Eeff-bg} owing to the leading-order map between GLC and standard spacelike coordinates  (see Sec.~\ref{sec:LC-pert-theory}). We also notice that, since in the GLC gauge the fully non-linear angular distance is $d^2_\t{A}=\sqrt{|\ga|}/\sin \tilde{\theta}$ \cite{Fanizza:2013doa}, the light-cone average of a scalar field $S$ as defined in Eq.~\eqref{eq:avg_def} can  be recast as (see also \cite{Gasperini:2009mu,Gasperini:2011us,Ben-Dayan:2012uam})
\begin{align}
    \left \langle S \right \rangle =\frac{\int \t{d}\Omega \, d^2_\t{A} S}{\int \t{d}\Omega \, d^2_\t{A} } \, , \label{eq:dL-averaged} 
\end{align}
having defined $\t{d}\Omega \equiv \t{d}^2 \tilde{\theta} \, \sin \tilde{\theta}$.
Thus, the area expansion rate computed in Eq.~\eqref{eq:Eeff_GLC} is rewritten as
\begin{align}
     E_\t{eff}(z) =\frac{\int \t{d}\Omega \, d^2_\t{A}(z) \pa_z \log \left[d_\t{A}(z)\right]}{\int \t{d}\Omega \, d^2_\t{A}(z) } = \left \langle \pa_z \log \left[d_\t{A}(z)\right]\right \rangle \, .  \label{eq:Eeff-int-dA}
\end{align}
This expression establishes a direct connection between the effective area expansion rate and the  angular-diameter distance. Indeed, through the distance-duality relation, $d_\t{A}(z)$ can be inferred from luminosity-flux measurements, for instance using Type Ia supernovae as standard candles. Therefore, $E_\t{eff}(z)$ can be interpreted in terms of quantities accessible to cosmological observations, making it possible -- after having reconstructed the angular distribution of $d_\t{A}(z)$ and computed the average -- to probe the effective expansion of the Universe  from real galaxy surveys, going beyond the information provided by distance measurements alone.

Finally, for completeness, we also report the area acceleration law, obtained from Eq.~\eqref{eq:double_der_I} as
\begin{equation}
  \frac{1}{\tilde a}\frac{\partial^2\tilde a}{\partial z_s^2}
  =\frac{1}{2(1+z_s)^2}\left\langle\frac{\Upsilon^4}{(\partial_\tau\Upsilon)^2}
  \left[k^\mu\partial_\mu\Theta+\hat\theta^2
  -3\Theta\,\frac{\partial_\tau\Upsilon}{\Upsilon^2}
  +\Theta\,\frac{\partial^2_\tau\Upsilon}{\Upsilon\,\partial_\tau\Upsilon}\right]\right\rangle
  -E_{\rm eff}^2\,,
  \label{eq:acc_GLC}
\end{equation}
where the last two terms in brackets account for $z$ not being an affine parameter and $k^\mu\partial_\mu\Theta$ is fixed by the Raychaudhuri equation for the null congruence.
Eqs.~\eqref{eq:Eeff_GLC} and~\eqref{eq:acc_GLC} are exact, but they do not form a closed system, similarly to~\cite{Buchert:1999er}, because the acceleration law involves averages of $\Theta^2$, of the shear and of the matter density. In Sec.~\ref{sec:numerics} we will numerically evaluate Eq.~\eqref{eq:Eeff_GLC} directly for an explicit model of the inhomogeneities, a stochastic spectrum of perturbations, using the analytical  tools described in Secs.~\ref{sec:LC-pert-theory} and \ref{sec:Eeff-perturbations}. The analysis of the acceleration law is left for future work.

\section{Light-Cone Perturbation Theory to Second Order}
\label{sec:LC-pert-theory}
Following \cite{Fanizza:2020xtv, Fanizza:2023ixk,Bechaz:2025ojy}, we now describe a  useful formalism  to derive  first- and second-order relativistic effects on the area expansion rate introduced in the previous section. In particular, we  provide a set of  linear and non-linear gauge-invariant variables  corresponding to the values that the light-cone fluctuations acquire in the perturbative counterparts of the fully non-linear GLC gauge.

\subsection{Standard and light-cone metric perturbations}
\paragraph{Standard perturbations.} In standard cosmological perturbation theory, using the conformal time and spherical spatial coordinates, $y^\mu = (\eta, r, \theta^a)$, the perturbed FLRW metric is 
\begin{align}
\text{d}s^2 & \equiv g_{\mu \nu} \text{d}y^\mu \text{d}y^\nu = (\bar{g}_{\mu \nu} +  g^{(1)}_{\mu \nu} +g^{(2)}_{\mu \nu} )\text{d}y^\mu \text{d}y^\nu \notag \\[1ex]
& = a^2(\eta) \Big [-\big (1+2(\phi^{(1)}+\phi^{(2)})\big )\text{d}\eta^2 -2(\mathcal{B}^{(1)}_r+\mathcal{B}^{(2)}_r) \text{d}\eta \text{d}r -2 (\mathcal{B}^{(1)}_a+ \mathcal{B}^{(2)}_a) \text{d}\eta \text{d} \theta^a  \notag \\[1ex]
& \quad + (1+ \mathcal{C}^{(1)}_{rr}+\mathcal{C}^{(2)}_{rr}) \text{d}r^2  + 2 (\mathcal{C}^{(1)}_{ra} + \mathcal{C}^{(2)}_{ra})\text{d} r \text{d} \theta^a+ (\bar{\gamma}_{ab} + \mathcal{C}^{(1)}_{ab}+ \mathcal{C}^{(2)}_{ab}) \text{d}\theta^a \text{d}\theta^b \Big ] \, ,
\label{eq:FLRW-metric-perturb}
\end{align}
where we indicate with $\bar{g}_{\mu \nu}$ the homogeneous and isotropic background metric, with $\bar{\gamma}_{ab} = \text{diag} \left(r^2, r^2 \sin^2 \theta\right)$ the 2-dimensional angular metric, and  with the superscript $n = 1,2$  first- and second-order perturbations. By  labeling the spatial coordinates with the index  $i=(r, \theta, \varphi)$,  the fluctuations  can be  split, order by order,  according to the Scalar-Vector-Tensor (SVT) decomposition, \textit{i.e.}
\begin{align}
\mathcal{B}^{(n)}_i &= \partial_i B^{(n)} + B^{(n)}_i  \qquad , \qquad \mathcal{C}^{(n)}_{ij} = -2\psi^{(n)} \bar{\gamma}_{ij} +2 D_{ij}E^{(n)} +2 \nabla_{(i}F^{(n)}_{j)}+2h^{(n)}_{ij}   \, , 
\end{align}
where 
\begin{align}
\bar{\gamma}_{ij} = \text{diag}\left(1, \bar{\gamma}_{ab}\right) \qquad , \qquad D_{ij} \equiv \nabla_{(i} \nabla_{j)} -\frac{1}{3} \bar{\gamma}_{ij} \Delta_3 \, , 
\end{align}
with $\Delta_3$ the 3-dimensional Laplacian.
The symmetrization between the two lower indices of two vectors is defined as $X_{(\mu}Y_{\nu)} \equiv (1/2)(X_\mu Y_\nu + X_\nu Y_\mu)$. In the SVT decomposition, the vectors $B^{(n)}_i$ and $F^{(n)}_i$ are divergenceless, and the tensor $h^{(n)}_{ij}$ is traceless and divergenceless.

\paragraph{Light-cone perturbations.} We can then move to the set of background light-cone coordinates indicated as $x^\mu = (\tau, w, \tilde{\theta}^a)$, where $\tau$ is the proper time of a timelike particle, $w$ defines the background light-cone of an observer and the angles $\tilde{\theta}^a$ are defined as the two polar angles  observed in the sky. 
These coordinates are related to $y^\mu$ through the mapping
\begin{equation}
\eta (\tau)-\eta_{\t{in}} = \int_{\tau_{\text{in}}}^\tau \frac{\text{d}\tau^\prime}{a(\tau^\prime)} \qquad  , \qquad r = w - \eta(\tau) \qquad  ,  \qquad \theta^a = \tilde{\theta}^a \, ,
\label{eq:spherical-to-glc}
\end{equation}
where  the initial condition $\eta_{\text{in}}$ is chosen so as to cancel with the integral on the r.h.s. evaluated at the time $\tau_{\text{in}}$. Using the  transformation rule under  diffeomorphisms
\begin{equation}
f_{\mu \nu} = \frac{\partial y^\rho}{\partial x^\mu} \frac{\partial y^\sigma}{\partial x^\nu} \, g_{\rho \sigma}  \, ,
\label{eq:diff}
\end{equation}
we can compute the background light-cone geometry $\bar{f}_{\mu \nu}$, and then add first- and second-order perturbations on top of it:
\begin{align}
\text{d}s^2 & \equiv f_{\mu \nu} \text{d}x^\mu \text{d}x^\nu = (\bar{f}_{\mu \nu} +  f^{(1)}_{\mu \nu}+ f^{(2)}_{\mu \nu}) \text{d}x^\mu \text{d}x^\nu  \notag \\[1ex]
& = a^2(\tau) \bigg [(L^{(1)}+L^{(2)}) \text{d}\tau^2 -\frac{2}{a}\big (1-a(M^{(1)}+M^{(2)}) \big ) \text{d}\tau \text{d}w\notag \\[1ex]
& \quad + 2 (V^{(1)}_a+V^{(2)}_a)  \text{d}\tau \text{d}\tilde{\theta}^a +(1+N^{(1)}+N^{(2)})\text{d}w^2  \notag \\[1ex]
& \quad + 2  (U^{(1)}_a+U^{(2)}_a) \text{d}w \text{d}\tilde{\theta}^a   +(\bar{\gamma}_{ab}+ \gamma^{(1)}_{ab}+\gamma^{(2)}_{ab}) \text{d}\tilde{\theta}^a \text{d}\tilde{\theta}^b \bigg ]  \, .
\label{eq:metricGLC}
\end{align}
Here we are adopting the notation 
\begin{equation}
\bar{\gamma}_{ab} =  \big [ w- \eta(\tau)\big ]^2\text{diag} (1, \sin^2 \tilde{\theta}^1) \equiv \big [ w- \eta(\tau)\big ]^2 q_{ab} \, , 
\end{equation}
where $q_{ab}$ is the unit-round metric induced on the 2-dimensional sphere $\mathbb{S}^2$. Then, we indicate with $D_a$ the covariant derivative on $\mathbb{S}^2$ and with $\tilde{D}_a \equiv \epsilon^b_a D_b$ its dual, where $\epsilon^b_a$ is the covariant volume form on $\mathbb{S}^2$ defined as
\begin{equation}
    \ka_{ab} \equiv \sqrt{\t{det}[q_{cd}]}  \, \varepsilon_{ab}  = \sin \tilde{\theta}^1 \, \varepsilon_{ab} \, , 
    \label{eq:volume-form}
\end{equation}
$\varepsilon_{ab}$ being the totally anti-symmetric Levi-Civita symbol.

The geometric perturbations in Eq.~\eqref{eq:metricGLC} can be split into scalars and pseudo-scalars (indicated with a \quotes{hat}) as
\begin{equation}
\begin{split}
V^{(n)}_a & =r^2 \big [ D_a v^{(n)} + \tilde{D}_a \hat{v}^{(n)} \big ]  \, ,  \\[1ex]
U^{(n)}_a &=r^2 \big [ D_a u^{(n)}+ \tilde{D}_a \hat{u}^{(n)}  \big ]\, , \\[1ex]
 \gamma^{(n)}_{ab} &= 2r^2 \big [ q_{ab} \nu^{(n)} + D_{ab} \mu^{(n)} + \tilde{D}_{ab} \hat{\mu}^{(n)}  \big ] \, , 
 \label{eq:SPS-vec-tensor}
\end{split}
\end{equation}
where we have defined the traceless derivative operators
\begin{equation}
D_{ab} \equiv D_{(a}D_{b)} - \frac{1}{2}q_{ab}D^2 \qquad  , \qquad  \tilde{D}_{ab} \equiv \tilde{D}_{(a}D_{b)}= D_{(a} \tilde{D}_{b)} 
\label{eq:D-ab-def}
\end{equation}
with $D^2$  the angular Laplacian. This was dubbed \textit{Scalar-PseudoScalar} (SPS) decomposition in \cite{Fanizza:2020xtv}.

\paragraph{Map between standard and light-cone perturbations.}
In \cite{Fanizza:2020xtv,Bechaz:2025ojy}, a dictionary between the standard metric perturbations $g^{(n)}_{\mu \nu}$ and the light-cone ones $f^{(n)}_{\mu \nu}$ was established. By exploiting the diffeomorphism law of Eq.~\eqref{eq:diff}, 
we obtain the following relations and their inverse expressions \cite{Fanizza:2020xtv}:
\begin{align}
\begin{cases}
a^2L = -2 \big ( \phi - \frac{1}{2} \mathcal{C}_{rr} - \mathcal{B}_r\big )\\
aM = - \mathcal{B}_{r}- \mathcal{C}_{rr}\\
N = \mathcal{C}_{rr}\\
aV_a = -\mathcal{B}_a - \mathcal{C}_{ra}\\
U_a = \mathcal{C}_{ra}\\
\delta \gamma_{ab} = \mathcal{C}_{ab} 
\end{cases}
\qquad \Rightarrow \qquad 
\begin{cases}
\phi =-\frac{1}{2} ( a^2 L + N + 2aM )\\
\mathcal{B}_r =  -N-aM\\
\mathcal{C}_{rr} = N\\
\mathcal{B}_a = -U_a - aV_a\\
\mathcal{C}_{ra} = U_a\\
\mathcal{C}_{ab} =\delta \gamma_{ab}
\end{cases} \,\,\,\,\,\,\,\, . 
\label{eq:dictionary}
\end{align}
We have omitted the superscript $n = 1,2$ in the above formulae  because  they are valid at any perturbative order $n$. 

As a consequence, using Eqs.~\eqref{eq:dictionary},  the SPS variables can be expressed in terms of the SVT ones at any order in perturbation theory as follows \cite{Bechaz:2025ojy}: 
\begin{align}
    L &= -\frac{2}{a^2} \bigg \{\phi + \psi - \bigg (\nabla_r \nabla_r - \frac{1}{3}\Delta_3 \bigg ) E - \partial_r B - B_r - \nabla_r F_r - h_{rr}\bigg \} \, , \notag \\[1ex]
    M &= -\frac{1}{a} \bigg \{-2\psi + 2 \bigg (\nabla_r \nabla_r - \frac{1}{3}\Delta_3 \bigg ) E + \partial_r B + B_r + 2 \nabla_r F_r + 2 h_{rr}  \bigg \} \, , \notag \\[1ex]
    N &= -2\psi + 2 \bigg (\nabla_r \nabla_r - \frac{1}{3}\Delta_3  \bigg ) E + 2 \nabla_r F_r + 2 h_{rr} \, , \notag \\[1ex]
    v &=-\frac{1}{a}\frac{1}{D^2}\bigg \{ \bar{\ga}^{ab} D_{a} \big [ 2 \nabla_{(r}\nabla_{b)}E + \partial_{b}B + B_{b} + 2 \nabla_{(r} F_{b)} + 2h_{rb}\big ] \bigg \}\, \, , \notag \\[1ex]
    \hat{v} &=-\frac{1}{a}\frac{1}{D^2}\bigg \{ \bar{\ga}^{ab} \tilde{D}_{a} \big [2 \nabla_{(r}\nabla_{b)}E + \partial_{b}B + B_{b} + 2 \nabla_{(r} F_{b)} + 2h_{rb}\big ] \bigg \}\, , \notag \\[1ex]
    u &= \frac{2}{D^2}\bigg \{ \bar{\ga}^{ab} D_{a} \big [\nabla_{(r}\nabla_{b)}E + \nabla_{(r}F_{b)}+ h_{rb}\big ] \bigg \}\, , \notag \\[1ex] 
    \hat{u} &= \frac{2}{D^2}\bigg \{ \bar{\ga}^{ab} \tilde{D}_{a} \big [\nabla_{(r}\nabla_{b)}E + \nabla_{(r}F_{b)}+ h_{rb}\big ] \bigg \}\, , \notag \\[1ex]
    \nu &= - \bigg ( \psi + \frac{1}{3}\Delta_3 E \bigg ) + \frac{\bar{\ga}^{ab}}{2} \bigg \{\nabla_{a} \big (\nabla_{b}E+ F_{b} \big )+ h_{ab} \bigg \}\, , \notag \\[1ex]
    \mu &= \frac{2}{r^2} \frac{1}{D^2 (D^2+2)} \bigg \{D^{ab} \bigg [\nabla_{a} \big (\nabla_{b}E + F_{b} \big ) + h_{ab} \bigg ] \bigg \}\, , \notag \\[1ex]
    \hat{\mu} &= \frac{2}{r^2} \frac{1}{D^2 (D^2+2)} \bigg \{\tilde{D}^{ab} \bigg [\nabla_{a} \big (\nabla_{b}E + F_{b} \big ) + h_{ab} \bigg ] \bigg \}\, .
    \label{eq:SPS-in-terms-SVT}
\end{align}
As described in \cite{Bechaz:2025ojy},  relativistic effects on lightlike cosmological observables can be more easily computed directly on the past light-cone of an observer. Then,  the  relations \eqref{eq:SPS-in-terms-SVT} can be exploited to rewrite the final results in terms of standard perturbations, in particular using  gauge-invariant gravitational potentials, as done in \cite{Bechaz:2025ojy} for the angular distance-redshift relation and in \cite{Bechaz:2026hjd} for the redshift drift.

\subsection{Gauge-invariant perturbation theory on the light-cone} 
\label{subsec:gaue-inv-LC}
We  now recall from \cite{Fanizza:2020xtv,Bechaz:2025ojy} how to develop a gauge-invariant perturbative framework on the light-cone, by properly accounting for the residual gauge freedom along the world-line of the observer. 

\paragraph{Gauge-invariant variables.} In the perturbed light-cone geometry of Eq.~\eqref{eq:metricGLC}, there are 10 d.o.f.s because the gauge has not been specified. In order to eliminate 4 unphysical d.o.f.s, we decide to fix the GLC gauge order by order in perturbation theory, by comparing the entries of the fully non-linear GLC metric of Eq.~\eqref{eq:GLCmetric-start} with those of  Eq.~\eqref{eq:metricGLC}. 

The  full calculations were reported  in \cite{Fanizza:2020xtv,Bechaz:2025ojy} both at first and second order. We thus refer the interested reader to these papers for  the technical details. Here we limit ourselves to recalling the set of first- and second-order gauge-invariant variables amounting to the values that perturbations acquire in the perturbative realizations of the GLC gauge.  

A second-order gauge transformation on the coordinates $x^\mu = (\tau, w, \tilde{\theta}^a)$ acts as
\begin{equation}
x^\mu \rightarrow \tilde{x}^\mu = x^\mu + \xi^\mu_{(1)}+ \frac{1}{2}  \left (\xi^\nu_{(1)} \partial_\nu \xi^\mu_{(1)}+ \xi^\mu_{(2)} \right )  \, , 
\label{eq:gauge-trans-coord}
\end{equation}
where the angular components of the gauge modes $\xi^\mu_{(n)}$ (for $n=1,2$) can be decomposed as
\begin{equation}
\xi^a_{(n)} = q^{ab} \big ( D_b \chi_{(n)}+ \tilde{D}_b \hat{\chi}_{(n)}\big ) \, , 
\end{equation}
 with $\chi_{(n)}$ pure scalar gauge d.o.f.s, and $\hat{\chi}_{(n)}$  pure pseudo-scalar ones.
Then, under the gauge transformation of Eq.~\eqref{eq:gauge-trans-coord},  the  metric perturbations  of Eq.~\eqref{eq:metricGLC} transform as 
\begin{align}
    \tilde{f}^{(1)}_{\mu \nu} &= f^{(1)}_{\mu \nu} - \mathcal{L}_{\xi_{(1)}}\bar{f}_{\mu \nu} \, , \nex
    \tilde{f}^{(2)}_{\mu \nu} &= f^{(2)}_{\mu \nu}-\mathcal{L}_{\xi_{(1)}}f^{(1)}_{\mu \nu}+ \frac{1}{2} \left (\mathcal{L}^2_{\xi_{(1)}}\bar{f}_{\mu \nu}-\mathcal{L}_{\xi_{(2)}}\bar{f}_{\mu \nu}\right ) \, , 
\label{eq:gauge-2nd-rule}
\end{align}
where $\mathcal{L}_{\xi_{(1)}}$ and $\mathcal{L}_{\xi_{(2)}}$ are the Lie derivatives along the first- and second-order gauge modes.

In particular, we can obtain the explicit forms of $\xi^\mu_{(n)}$  needed to move to the linearized and quadratic counterparts of the GLC gauge within the light-cone perturbation theory. The  conditions to fix the GLC gauge are \cite{Fanizza:2020xtv, Bechaz:2025ojy}
\begin{align}
& \tilde{L}^{(1)}=0 \, , \quad\quad\quad\quad\quad\quad\quad\quad \quad\quad\quad\quad \tilde{L}^{(2)}=0\,,\notag \\[1ex]
& \tilde{v}^{(1)} =0 \, ,\quad\quad\quad\quad\quad\quad\quad\quad \quad\quad\quad\quad \tilde{v}^{(2)} =0\, , \notag \\[1ex]
& \tilde{\hat{v}}^{(1)} =0 \, ,\quad\quad\quad\quad\quad\quad\quad\quad \quad\quad\quad\quad  \tilde{\hat{v}}^{(2)} =0\, , \notag \\[1ex]
& \tilde{N}^{(1)}+2a\tilde{M}^{(1)} =0 \, ,\quad\quad \quad\quad\quad\quad\quad \tilde{N}^{(2)}- \frac{1}{4}
(\tilde{N}^{(1)})^2 +2a\tilde{M}^{(2)}- \tilde{U}^2_{(1)} =0\, . 
\label{eq:fixing-GLC-gauge-orde1-2}
\end{align}

By calling $\tau\o$ the present time of observation and $\tau_\t{in}$ an initial time at which perturbations were negligible,  the solutions for the first-order gauge modes are \cite{Fanizza:2020xtv}
\begin{align}
\xi^\tau_{(1)} &= -\frac{1}{2}\int_{\tau_{\text{in}}}^\tau \text{d}\tau^\prime \, \big ( a^2L^{(1)} + N^{(1)}+2aM^{(1)}\big )\big (\tau^\prime, w-\eta (\tau)+ \eta (\tau^\prime) \big ) \ ,  \notag \\[1ex]
\xi^w_{(1)} &= \frac{1}{2} \int_\tau^{\tau_\t{o}} \text{d}\tau^\prime aL^{(1)} + w^{(1)}\o(w) \, , \notag\\[1ex]
\chi_{(1)} &= - \int_\tau^{\tau_\t{o}} \text{d}\tau^\prime \bigg (v^{(1)}+\frac{1}{2ar^2} \int_{\tau^\prime}^{\tau_\t{o}} \text{d}\tau^{\prime \prime} aL^{(1)} + \frac{w^{(1)}_0}{ar^2} \bigg )+ \chi^{(1)}\o(w, \tilde{\theta}^a) \, , \notag \\[1ex]
\hat{\chi}_{(1)} &= -\int_\tau^{\tau_\t{o}} \text{d}\tau^\prime \, \hat{v}^{(1)} + \hat{\chi}^{(1)}\o(w, \tilde{\theta}^a) \, , 
\label{eq:xi-1st-order}
\end{align}
and those for the second-order gauge modes are   \cite{Bechaz:2025ojy}
\begin{align}
\xi^\tau_{(2)} & =  \int_{\tau_{\text{in}}}^\tau \text{d}\tau^{\prime} \bigg (-(a^2L^{(2)}+2aM^{(2)}+N^{(2)})+\frac{1}{4}(N^{(1)})^2+F^{(2)} \bigg )\big (\tau^{\prime}, w-\eta (\tau) + \eta (\tau^{\prime}) \big ) \, , \nex
\xi^w_{(2)} & = \int_\tau^{\tau_\t{o}} \text{d}\tau^\prime \, a \bigg [ L^{(2)} -\xi^i_{(1)} \partial_i L^{(1)}+ aL^{(1)} \bigg (M^{(1)}+ \frac{a}{4}L^{(1)} \bigg )-r^2 q^{ab} \mathscr{L}^{(2)}_{ab} \bigg ] \notag\\[1ex]
& \quad + a L^{(1)}\xi^\tau_{(1)}+\xi^\mu_{(1)}\pa_\mu \xi^w_{(1)} + w^{(2)}\o (w) \, , \nex
\chi_{(2)} 
& = - \int_\tau^{\tau_\t{o}} \text{d}\tau^\prime \bigg \{
2v^{(2)}+\frac{1}{ar^2} \bigg [\int_{\tau^\prime}^{\tau_\t{o}} \text{d}\tau^{\prime \prime} \, a \bigg (L^{(2)}-\xi^i_{(1)}\partial_i L^{(1)}+ aL^{(1)}\bigg (M^{(1)}+\frac{a}{4}L^{(1)} \bigg ) \notag \\[1ex]
& \quad - r^2 q^{ab} \mathscr{L}^{(2)}_{ab}
\bigg ) +aL^{(1)}\xi^\tau_{(1)}+w^{(2)}\o (w, \tilde{\theta}^a)\bigg ] + \frac{2}{r^2D^2}\mc{V}^{(2)}
\bigg \}  + \chi^{(2)}\o (w, \tilde{\theta}^a)\, , \notag \\[1ex]
\hat{\chi}_{(2)} &=-2 \int_\tau^{\tau_\t{o}} \text{d}\tau^\prime \, \bigg [\hat{v}^{(2)}+ \frac{1}{r^2D^2}\hat{\mc{V}}^{(2)} \bigg ] + \hat{\chi}^{(2)}\o(w, \tilde{\theta}^a) \, , 
\label{eq:xi-2nd-order}
\end{align}
where the quantities $F^{(2)}$, $\mathscr{L}^{(2)}_{ab}$, $\mathcal{V}^{(2)}$ and $\hat{\mathcal{V}}^{(2)}$ in Eqs.~\eqref{eq:xi-2nd-order} are non-linear combinations of first-order perturbations that can be respectively found  in Eqs.~(3.19), (3.15) and (2.68) of \cite{Bechaz:2025ojy}. The  free  functions $w\o^{(n)}$, $\chi\o^{(n)}$ and $\hat{\chi}\o^{(n)}$ account for the residual gauge transformations of Eqs.~\eqref{eq:glc-residual-freedom}.

Then, by using Eqs.~\eqref{eq:xi-1st-order}-\eqref{eq:xi-2nd-order}, we compute a set of first- and second-order gauge-invariant variables, which are identified as the values that perturbations acquire in the linearized and quadratic versions of the perturbed GLC gauge, expressed in general without fixing any gauge. At first order we have \cite{Fanizza:2020xtv}
\begin{align}
\mathscr{V}^{(1)} &\equiv \nu^{(1)} - \frac{1}{2}D^2 \chi_{(1)} - \xi^\tau_{(1)} \bigg (H-\frac{1}{ar} \bigg )- \frac{\xi^w_{(1)}}{r} \, , \notag \\[1ex]
\mathscr{N}^{(1)} & \equiv N^{(1)}-2H\xi^\tau_{(1)} +\frac{2}{a}\partial_w \xi^\tau_{(1)} - 2\partial_w \xi^w_{(1)} \, , \notag \\[1ex]
\mathscr{M}^{(1)} &\equiv  \mu^{(1)} - \chi_{(1)} \, , \notag \\[1ex]
\mathscr{\hat{M}}^{(1)} &\equiv \hat{\mu}^{(1)} -\hat{\chi}_{(1)} \, , \notag \\[1ex]
\mathscr{U}^{(1)} &\equiv u^{(1)} + \frac{\xi^\tau_{(1)}}{ar^2} - \frac{\xi^w_{(1)}}{r^2}-\partial_w \chi_{(1)} \, , \notag \\[1ex]
\mathscr{\hat{U}}^{(1)} &\equiv \hat{u}^{(1)} - \partial_w \hat{\chi}_{(1)} \, , 
\label{eq:gauge-inv-quantities-1st-order}
\end{align}
whereas at second order we obtain \cite{Bechaz:2025ojy}
\begin{align}
\mathscr{V}^{(2)} & \equiv \nu^{(2)} -\frac{1}{4}D^2 \chi_{(2)}- \frac{1}{2}\xi^\tau_{(2)} \bigg (H-\frac{1}{ra} \bigg )-\frac{1}{2}\frac{\xi^w_{(2)}}{r}+\mathbb{V}^{(2)} \, , \notag \\[1ex]
\mathscr{N}^{(2)} & \equiv N^{(2)}-H\xi^\tau_{(2)}+\frac{1}{a}\partial_w \xi^\tau_{(2)}-\partial_w \xi^w_{(2)}+\mc{N}^{(2)} \, , \notag \\[1ex]
\mathscr{M}^{(2)} & \equiv \mu^{(2)}-\frac{1}{2}\chi_{(2)} +\frac{1}{r^2} \mathcal{D}^{-1} D^{ab} \mc{M}^{(2)}_{ab} \notag \, , \\[1ex]
\hat{\mathscr{M}}^{(2)} & \equiv \hat{\mu}^{(2)}-\frac{1}{2}\hat{\chi}_{(2)} +\frac{1}{r^2} \mathcal{D}^{-1} \tilde{D}^{ab} \mc{M}^{(2)}_{ab} \, , 
\notag \\[1ex]
\mathscr{U}^{(2)} & \equiv u^{(2)}+ \frac{1}{2ar^2}\xi^\tau_{(2)}-\frac{1}{2r^2} \xi^w_{(2)}-\frac{1}{2} \partial_w \chi_{(2)}-\frac{1}{2ar^2}\xi^\mu_{(1)} \partial_\mu \xi^\tau_{(1)}+ \frac{1}{r^2D^2}\mc{U}^{(2)} \, , 
\notag \\[1ex]
\hat{\mathscr{U}}^{(2)} & \equiv \hat{u}^{(2)}- \frac{1}{2} \partial_w \hat{\chi}_{(2)}+ \frac{1}{r^2D^2}\hat{\mc{U}}^{(2)} \, ,
\label{eq:glc-gauge-inv-2nd-order}
\end{align}
where $\mathcal{D}$ is an operator defined as $\mathcal{D} \equiv \left ((D^2)^2 + 2D^2 \right )$. The \quotes{dot} indicates the derivative w.r.t.~the time $\tau$.
The quantities   $\mathbb{V}^{(2)}$, $\mc{N}^{(2)}$  $\mc{M}^{(2)}_{ab}$, $\mc{U}^{(2)}$ and $\hat{\mc{U}}^{(2)}$ are quadratic combinations of first-order gauge modes whose full expressions are reported in 
Eqs.~(5.9), (2.74) and (2.70) of \cite{Bechaz:2025ojy}.

\paragraph{Evaluation in terms of standard gravitational potentials.}  Since  the variables written in Eqs.~\eqref{eq:gauge-inv-quantities-1st-order}-\eqref{eq:glc-gauge-inv-2nd-order} are gauge invariant, they can be used to compute gauge-invariant observables which can be re-expressed in any gauge. We can then rewrite these observables in terms of the gravitational (or Bardeen) potentials $\Phi$ and $\Psi$, which correspond to the value that the standard perturbations $\phi$ and $\psi$ of Eq.~\eqref{eq:FLRW-metric-perturb} assume in the so-called Poisson Gauge (PG). The latter is defined by the constraints $E^{(n)}=0$ and $B^{(n)}=0$, at any perturbative order $n$ (by neglecting vector and tensor modes). These relations can be then imposed in Eqs.~\eqref{eq:SPS-in-terms-SVT}, in order to fix the gauge corresponding to PG within the light-cone  perturbation theory. Therefore, we obtain the following non-perturbative definition of the PG:
\begin{align}
    L &= -\frac{2}{a^2} (\Phi + \Psi) \quad  , \quad  M = \frac{2}{a}\Psi \quad  , \quad N = -2\Psi \quad  , \quad \nu = -\Psi \, ,  \notag \\[1ex]
    v &=0 \quad  , \quad \hat{v} =0 \quad 
    ,\quad u = 0
    \quad ,\quad \hat{u} = 0
    \quad ,\quad \mu = 0
    \quad ,\quad \hat{\mu} =0 
    \, .
\label{eq:SPS-NG}
\end{align}
From now on, following the formalism introduced in \cite{BenDayan:2012wi,Marozzi:2014kua,Fanizza:2015swa}, we will use the definitions
\begin{equation}
  P \equiv \frac{1}{a(\tau)}\int_{\tau_{\t{in}}}^\tau \t{d}\tau^\pr \, \Phi^{(1)}\big ( w-\eta(\tau)+\eta(\tau^\pr)\big ) \qquad 
   , \qquad Q \equiv \int_{\tau}^{\tau_\t{o}} \frac{\t{d}\tau^\pr}{a} (\Psi^{(1)}+\Phi^{(1)} ) \, .
  \label{eq:P-Q-defined}
\end{equation}
Hereafter, for brevity, we will omit the superscript \quotes{1} for the first-order potentials $\Phi$ and $\Psi$. Furthermore, we introduce the isotropic and anisotropic parts of the Bardeen potentials as
\begin{align}
    \Psi^\t{I} \equiv \frac{\Psi +\Phi}{2} \qquad  ,  \qquad  \Psi^\t{A} \equiv \frac{\Psi - \Phi}{2} \, .
    \label{eq:IA-potentials-defined}
\end{align}
Keeping (for the moment) $\Phi \neq \Psi$ already at first order allows us to consider also the case of non-vanishing anisotropic stress in the Einstein equations, which would be relevant to dark energy or modified gravity theories (see, for example, \cite{Sawicki:2012re, Amendola:2012ky, Amendola:2013qna, Sobral-Blanco:2021cks, Castello:2022uuu}). 

For the purposes of the next section,  we also report from \cite{Bechaz:2025ojy} the explicit formulae of the first- and second-order gauge modes needed to fix the GLC gauge rewritten in terms of the Bardeen potentials. At first order we find
\begin{align}
    \xi^\tau_{(1)} &= aP \, , \notag \\[1ex]
    \xi^w_{(1)} &= -Q + w^{(1)}\o (w, \tilde{\theta}^a) \, , \notag \\[1ex]
    \xi^a_{(1)} &= q^{ab}\int_\tau^{\tau_\t{o}} \frac{\text{d}\tau^\prime}{ar^2}\, \pa_b \big [Q-w^{(1)}\o (w)\big ] + \xi^{a}_{(1)\t{o}} (w, \tilde{\theta}^a) \, , 
     \label{eq:gauge-modes-NG-1st}
\end{align}
while at second order we have
\begin{align}
    \xi^\tau_{(2)}  &= \int_{\tau_{\t{in}}}^\tau \t{d}\tau^\pr \,  \bigg [2\Phi^{(2)}-\Phi^2 + (\pa_w P)^2 + \bar{\ga}^{ab}\pa_a P \pa_b P \bigg ]   - \pa_w P \o  \int_{\tau_{\t{in}}}^\tau \t{d}\tau^\pr \, \pa_w P \nex
    & \quad -a(\Psi^\t{I}-\Psi^\t{A}) P + aP\pa_w P - a (P\o - Q) \pa_w P - a\xi^a_{(1)}\pa_a P \, , \nex
    \xi^w_{(2)}&= \int_{\tau}^{\tau_\t{o}}\, \frac{\t{d}\tau^\pr}{a} \bigg [-4\Psi^\t{I}_{(2)}-\bar{\ga}^{ab} \pa_a Q \pa_b Q +4 \Psi^\t{I}\pa_w Q  - 8 \Psi^\t{I}\Psi^\t{A}-4 (\Psi^\t{I})^2 \bigg ]+2\Psi^\t{I}_\t{o} P\o -2  \Psi^\t{I}P\nex
    & \quad  +(P\o -2Q)\pa_w Q - Q (\pa_w P\o -\pa_w Q) + \xi^a_{(1)}\pa_a Q+w^{(2)}\o(w, \tilde{\theta}^a)\,  ,\nex
    \xi^a_{(2)} &= q^{ab}\int_{\tau}^{\tau_\t{o}}\frac{\t{d}\tau^\pr}{ar^2} \, \bigg \{\int_{\tau^\pr}^{\tau_\t{o}}\frac{\t{d}\tau^{\pr \pr}}{a} \, \pa_b \Big [4\Psi^\t{I}_{(2)} + \bar{\ga}^{cd}\pa_c Q \pa_d Q - 4\Psi^\t{I}\pa_w Q +8\Psi^\t{I}\Psi^\t{A}+4(\Psi^\t{I})^2 \Big ]\nex
    & \quad -2 \pa_b (\xi^c\pa_c Q)- \pa_b \big [(P\o -2Q)\pa_w Q \big ]+\frac{2}{r}(P\o -2Q)\pa_b Q + 2 \pa_c Q (\pa_b \xi^c + \bar{\ga}^{dc}\xi^e\pa_e \bar{\ga}_{bd})\nex
    & \quad +4\Psi^\t{I}\pa_b Q \bigg \} + \bar{\ga}^{ab}P \pa_b Q +\xi^w_{(1)}\pa_w \xi^a_{(1)}+\xi^b_{(1)}\pa_b \xi^a_{(1)}+ \xi^a_{(2)\t{o}}(w, \tilde{\theta}^a)  \, . 
    \label{eq:gauge-modes-NG-2nd}
\end{align}
Such Eqs.~\eqref{eq:gauge-modes-NG-1st}-\eqref{eq:gauge-modes-NG-2nd} are derived by inserting the conditions \eqref{eq:SPS-NG}  into the gauge modes written in Eqs.~\eqref{eq:xi-1st-order} and \eqref{eq:xi-2nd-order}. This is because, by adopting a gauge-invariant procedure, the PG can be directly fixed at the level of
the gauge modes.

\paragraph{Gauge fixing at the observer position.} The free functions $w^{(n)}\o(w, \tilde{\theta}^a)$ and $\xi^a_{(n)\t{o}}(w, \tilde{\theta}^a)$   in Eqs.~\eqref{eq:gauge-modes-NG-1st}-\eqref{eq:gauge-modes-NG-2nd} originate from the GLC gauge being defined up to the residual transformations of Eqs.~\eqref{eq:glc-residual-freedom}. This residual gauge freedom around the observer position  is removed once a specific prescription for  these  functions is adopted.

We choose the observer to be set at the center of the polar frame, \textit{i.e.}~$r\o = w\o-\eta(\tau \o)=0$. Then, in order to preserve the condition $w\o=\eta(\tau \o)$ in any other gauge, by taking the first-order gauge transformations
\begin{equation}
    \tau \rightarrow \tilde{\tau} = \tau + \xi^\tau_{(1)} \qquad , \qquad w \rightarrow \tilde{w} = w + \xi^w_{(1)}  \,  , 
\end{equation}
we have to demand that, locally around the observer, the following holds
\begin{equation}
    \left(\xi^w_{(1)}\right)\o \equiv w^{(1)}\o =\frac{\left(\xi^\tau_{(1)}\right)\o}{a\o} \, , \label{eq:monopole-firstorder}
\end{equation}
so that $w^{(1)}\o$ is a pure monopole, namely $w^{(1)}\o=w^{(1)}\o(w)$.

Furthermore,  the residual angular gauge mode $\xi^a_{(1)\t{o}}(w, \tilde{\theta}^a)$ can be fixed by requiring that  the angles $\tilde{\theta}^a$ coincide with the observed angular directions of incoming photons in the sky, as in the Fermi Normal Coordinates  \cite{Fanizza:2018tzp}. Let us consider the first-order gauge transformation mapping the angles as $\tilde{\theta}^a_\t{o} \rightarrow \tilde{\theta}^a_\t{o} + \xi^a_{(1)\t{o}}$. In the GLC gauge, the angles are precisely the background ones of the polar frame, namely $\tilde{\theta}^a = \theta^a_\t{o}$ (see also \cite{Fanizza:2015swa}), so we require that 
\begin{align}
   \xi^a_{(1)}(w\o,\tilde{\theta}^a\o)=0  \, . \label{eq:angles-residual}
\end{align}
More generally, in this \quotes{observational gauge}, since no preferred angular  direction at the center of the polar frame is allowed, any quantity $X$ evaluated at the observer position must satisfy $D_a X \o \equiv 0$.

As  discussed in \cite{Bechaz:2025ojy}, the first-order gauge conditions \eqref{eq:monopole-firstorder}-\eqref{eq:angles-residual} can be consistently  extended also to second order. Thus, the gauge at the observer position can be fixed by the geometrical conditions
\begin{align}
    w^{(1,2)}\o(w)= \frac{\xi^\tau_{(1,2)}(w\o)}{a\o} \qquad , \qquad \xi^{a}_{(1,2)\t{o}}(w,\tilde{\theta}^a) = 0\, .
    \label{eq:obs-gauge-fixing}
\end{align}
We refer to \cite{Bechaz:2025ojy} for a more in-depth discussion about such a gauge fixing.

\section{Relativistic Effects on the Area Expansion Rate}
\label{sec:Eeff-perturbations}
We  now proceed with a systematic derivation of the first- and second-order relativistic corrections to the area expansion rate using the light-cone perturbation theory summarized in the previous section. Our methodology is based on a perturbative expansion of the fully non-linear formula \eqref{eq:Eeff_GLC} following these logical steps:
\begin{enumerate}
    \item  We expand  Eq.~\eqref{eq:Eeff_GLC}, valid in the GLC gauge,  up to second order, and substitute each fluctuation with its gauge-invariant counterpart provided in Eqs.~\eqref{eq:gauge-inv-quantities-1st-order}-\eqref{eq:glc-gauge-inv-2nd-order}. This directly gives a formula for the expansion rate expressed in terms of the observed past light-cone and observed angles;
    \item Afterwards, by Taylor expanding each function around the time of the source corresponding to the observed redshift, we derive the fully gauge-invariant formula for the expansion rate  in terms of the observed redshift;
    \item Finally, we express the  relativistic effects in terms of the gravitational potentials $\Phi$ and $\Psi$ as detailed in Subsec.~\ref{subsec:gaue-inv-LC}.
\end{enumerate}

\subsection{Redshift perturbations and redshift parameterization}
\label{subsec:redshift-pert}
The  perturbations to the cosmological redshift are obtained  by expanding the fully non-linear formula of Eqs.~\eqref{eq:z_GLC} up to second order:
\begin{align}
    1+z & = (1+\bar{z})(1+\delta^{(1)}z+\delta^{(2)}z)\nex
    &=\frac{a_\text{o}}{a_\text{s}} \bigg \{ 1+\Upsilon^{(1)}|^\t{o}_\t{s} +\Upsilon^{(2)}|^\t{o}_\t{s} + (\Upsilon^{(1)}_\t{s})^2 - \Upsilon^{(1)}_\t{o}\Upsilon^{(1)}_\t{s} \bigg \} \nex
    & = \frac{a_\text{o}}{a_\text{s}} \bigg \{ 1+\frac{N^{(1)}|^\text{o}_\text{s}}{2}+\frac{N^{(2)}|^\text{o}_\text{s}}{2}-\frac{(N^{(1)})^2|^\text{o}_\text{s}}{8}+ \bigg (\frac{N^{(1)}_\text{s}}{2}\bigg )^2- \frac{N^{(1)}_\text{o}N^{(1)}_\text{s}}{4}-\frac{1}{2}\left[U_{(1)}^2\right]^\text{o}_\text{s} \bigg \} \, .
    \label{eq:perturbed-z}
\end{align}
To move from the second to the third line,  it is necessary to express the non-linear functions $\Upsilon$ and $\mathcal{U}^a$ in terms of the light-cone geometric fluctuations  of Eq.~\eqref{eq:metricGLC}. This can be done by writing\footnote{Here we account for the fact that  $\mathcal{U}^a$ has zero background value, as specified after Eqs.~\eqref{eq:GLC-background-FLRW}.} 
\begin{equation}
    \Upsilon = \bar{\Upsilon} (1+ \Upsilon^{(1)} + \Upsilon^{(2)})    \qquad  , \qquad 
    \mathcal{U}^a = \mathcal{U}^a_{(1)}+ \mathcal{U}^a_{(2)} \, ,
\label{eq:decomposition-LC-functions}
\end{equation}
and by comparing the $ww$ and $wa$ entries of the fully non-linear GLC metric of Eq.~\eqref{eq:GLCmetric-start} with its perturbative counterpart in Eq.~\eqref{eq:metricGLC}. The results are  \cite{Bechaz:2025ojy}
\begin{equation}
\bar{\Upsilon} = a\qquad , \qquad 
\Upsilon^{(1)} = \frac{1}{2}N^{(1)} \qquad , \qquad 
\Upsilon^{(2)} = \frac{1}{2}N^{(2)}- \frac{1}{8} \big (N^{(1)} \big )^2 - \frac{1}{2}U^2_{(1)} \,  ,
\label{eq:Upsilon_pertubations}
\end{equation}
and 
\begin{align}
    \mathcal{U}^a_{(1)} = - \bar{\gamma}^{ab} U^{(1)}_b \qquad , \qquad \mathcal{U}^a_{(2)} =-\bar{\gamma}^{ab}  (U^{(2)}_b - \gamma^{(1)}_{bc} \bar{\gamma}^{cd} U^{(1)}_d )\, . \label{eq:U-perturbations-map}
\end{align}

Generally, from LSS survey catalogs, for each  redshift $z$ of some cosmic source, we have  the corresponding value of an observable. Hence, it is convenient to perturbatively redefine the proper time of the source as
\begin{equation}
    \tau_\t{s} = \tau_z + \tau^{(1)}_z + \tau^{(2)}_z \, , 
    \label{eq:time-source-expanded}
\end{equation}
where $\tau_z$ indicates the proper time of the source evaluated at the observed redshift $z$, and $\tau^{(1,2)}_z$ are the distortions caused by inhomogeneities and anisotropies  along the line of sight (see, for example,  \cite{BenDayan:2012wi,Marozzi:2014kua,Scaccabarozzi:2017ncm, Fanizza:2018qux}). We do not have to implement similar expansions  also for the other coordinates $w$ and $\tilde{\theta}^a$ because,  working in the GLC gauge, we are automatically fixing the observed  past light-cone to be described by $w = \text{const.}$, and the angles to coincide with those of the background. 

Therefore, by using Eq.~\eqref{eq:time-source-expanded}, we first Taylor expand the scale factor as
\begin{equation}
    a(\tau) = a_z \bigg [1+H_z \tau^{(1)}_z + H_z \tau^{(2)}_z -\frac{1}{2}q_z (\tau^{(1)}_z)^2\bigg ] \, , 
    \label{eq:a-s-z-expanded}
\end{equation}
with
\begin{equation}
    a_z \equiv a(\tau_z) \qquad , \qquad H_z \equiv H(\tau_z) \qquad , \qquad q_z \equiv -\frac{\ddot{a}_z}{a_z} \, .
\end{equation}
Furthermore, any  function $X$ can be expressed in terms of the observed redshift working up to second order in perturbation theory. In the  simplest case in which its background counterpart only depends on the time $\tau$, namely $\bar{X}(x^\mu) \equiv \bar{X} (\tau)$ (as is the case for the expansion rate),  we have that
\begin{equation}
    X(x^\mu) = \bar{X} (\tau) + X^{(1)}(x^\mu) + X^{(2)}(x^\mu) \, . 
\end{equation}
Then, both the background  $\bar{X}$ and the perturbations $X^{(1,2)}$ must be expanded around $\tau_z$  as
\begin{align}
\bar{X}(\tau) &= \bar{X}(\tau_z) + \dot{\bar{X}}(\tau_z) \tau^{(1)}_z + \dot{\bar{X}}(\tau_z) \tau^{(2)}_z + \frac{1}{2}\ddot{\bar{X}}(\tau_z) (\tau^{(1)}_z)^2 \, ,  \nex
X^{(1)} (x^\mu) &= X^{(1)}(\tau_z) + \dot{X}^{(1)} (\tau_z) \tau^{(1)}_z \, ,  \nex
X^{(2)} (x^\mu) &= X^{(2)} (\tau_z) \, ,\label{eq:redshift-exp-X}
\end{align}
where, for  brevity, we have omitted to  report the dependence of the  perturbations on the other three coordinates $(w, \tilde{\theta}^a)$.
Thus, this procedure yields
\begin{equation}
    X(x^\mu) = \bar{X}_z + X^{(1)}_z + X^{(2)}_z \, , 
    \label{eq:expansion-obs-redshift}
\end{equation}
where
\begin{align}
    \bar{X}_z &\equiv \bar{X}(\tau_z) \, ,  \nex
    X^{(1)}_z &\equiv  \dot{\bar{X}}(\tau_z) \tau^{(1)}_z + X^{(1)}(\tau_z) \, , \nex
     X^{(2)}_z &\equiv \dot{\bar{X}}(\tau_z) \tau^{(2)}_z + \frac{1}{2}\ddot{\bar{X}}(\tau_z) (\tau^{(1)}_z)^2 + \dot{X}^{(1)}(\tau_z) \tau^{(1)}_z +X^{(2)}(\tau_z)\, .
     \label{eq:perturbations-with-z}
\end{align}
Then, Eqs.~\eqref{eq:a-s-z-expanded} and \eqref{eq:perturbations-with-z} can be used in Eq.~\eqref{eq:perturbed-z} to write the redshift in terms of the fluctuations $\tau^{(1,2)}_z$ as
\begin{align}
    1+z &=\frac{a_\text{o}}{a_z} \bigg \{1+\frac{N^{(1)}|^\text{o}_z}{2} -\frac{\dot{N}^{(1)}_z}{2}\tau^{(1)}_z + \frac{N^{(2)}|^\text{o}_z}{2} + \frac{3}{8}(N^{(1)}_z)^2 - \frac{(N^{(1)}_\text{o})^2}{8}-\frac{1}{2}[U^2_{(1)}]^\text{o}_z-\frac{N^{(1)}_\text{o}N^{(1)}_z}{4}\notag \\[1ex]
    & \quad -H_z \tau^{(1)}_z -H_z \tau^{(2)}_z +  \bigg (\frac{1}{2}q_z + H^2_z \bigg ) (\tau^{(1)}_z)^2 -\frac{1}{2}H_z \tau^{(1)}_z N^{(1)}|^\text{o}_z 
    \bigg \}   \, ,  
    \label{eq:z-z-expansion}
\end{align}
where, from now on, the subscript \quotes{$z$} means evaluation at the proper time $\tau_z$.
Finally,  demanding that the redshift is the observed one, namely $1+z = a_\text{o}/a_z$, gives the following expressions for the fluctuations $\tau^{(1,2)}_z$ \cite{Fanizza:2020xtv,Bechaz:2025ojy}:
\begin{align}
    \tau^{(1)}_z &= \frac{1}{2H_z} N^{(1)}|^\text{o}_z \, , \notag \\[1ex]
    \tau^{(2)}_z &= \frac{1}{2H_z} \Bigg \{ N^{(2)}|^\text{o}_z-\frac{1}{4}\left(N^{(1)}_\text{o}\right)^2+ \frac{3}{4}\left(N^{(1)}_z\right)^2 -\frac{1}{2}N^{(1)}_\text{o}N^{(1)}_z  \nex
    &  \quad -\left[U^2_{(1)} \right]^\text{o}_z + \frac{1}{4}\frac{q_z}{H^2_z} \left(N^{(1)}|^\text{o}_z\right)^2 - \frac{N^{(1)}\oz \dot{N}^{(1)}_z}{2H_z}\Bigg \} \, .
    \label{eq:time-z-perturbations}
\end{align}

 \subsection{Expansion rate at second order}
Using that, in the GLC gauge, the photon wave-vector is simply $k^\mu = -\U^{-1}\delta^\mu_\tau$, 
the expansion\footnote{See also \cite{Fanizza:2023fus} for a complementary way to define an effective expansion rate of the light bundle.}  $\Theta = \nabla_\mu k^\mu$ of the light bundle at the second perturbative order is 
\begin{align}
    \Theta &= -\frac{1}{\U \sqrt{|\ga|}} \pa_\tau \left ( \sqrt{|\ga|}\right )  \nex
    & = -\frac{1}{a}\bigg [2 \left ( H -\frac{1}{ar}\right ) \left ( 1-\U^{(1)} - \U^{(2)} + \left(\U^{(1)}\right) ^2\right )+2\dot{\nu}^{(1)} + 2\dot{\nu}^{(2)} +\frac{1}{2}\dot{\mathfrak{g}}^{(2)}\nex
    & \quad -4 \nu^{(1)}\dot{\nu}^{(1)}-2\dot{\nu}^{(1)}\U^{(1)}\bigg ] \, , 
\end{align}
where we have dubbed 
\begin{align}
\mathfrak{g}^{(2)} & \equiv
\frac{2}{\sin^2 \tilde{\theta}^1}\varepsilon^{ab}\varepsilon^{cd} \bigg [D_{ac}\mu^{(1)} D_{bd}\mu^{(1)}+2 D_{ac}\mu^{(1)} \tilde{D}_{bd}\hat{\mu}^{(1)} +\tilde{D}_{ac}\hat{\mu}^{(1)}\tilde{D}_{bd}\hat{\mu}^{(1)}\bigg ]\, .
    \label{eq:tilde-gamma-def}
\end{align}
It follows that the integrand of the area expansion rate up to second order has the expression
\begin{align}
    \sqrt{|\ga|} \frac{1}{\U} \frac{\Theta}{k^\mu \pa_\mu \U^{-1}} &= \frac{2a^2r^2 \sin \theta}{H} \Bigg [\left (H-\frac{1}{ar}\right ) \bigg (-1+\frac{\dot{\U}}{H} -2\nu - 2 \nu^{(2)}  -\frac{1}{H}\U \dot{\U} +\frac{\dot{\U}^{(2)}}{H}-\frac{\dot{\U}^2}{H^2}\nex
    & \quad -\frac{1}{2}\mathfrak{g}^{(2)}+\frac{2}{H}\nu \dot{\U} \bigg ) -\dot{\nu} -\dot{\nu}^{(2)} -\frac{1}{4}\dot{\mathfrak{g}}^{(2)}+\frac{\dot{\nu}\dot{\U}}{H}\Bigg ] \, . \label{eq:integrand-E-eff}
\end{align}
Moreover, the integral defining the surface area at second order is 
\begin{align}
    I(1)&\equiv \int \t{d}^2 \tilde{\theta}\, \sqrt{|\ga|} =a^2r^2 \int \t{d}\Omega  \left (1+2\nu^{(1)} + 2\nu^{(2)}+\frac{1}{2}\mathfrak{g}^{(2)} \right )   \, . \label{eq:I(1)-second-order}
\end{align}

According to the prescription of Subsec.~\ref{subsec:redshift-pert}, each function in the above Eqs.~\eqref{eq:integrand-E-eff}-\eqref{eq:I(1)-second-order} must be Taylor expanded around the proper time $\tau_z$ using Eqs.~\eqref{eq:redshift-exp-X}, and each perturbation must be replaced with its light-cone gauge-invariant counterpart of Eqs.~\eqref{eq:gauge-inv-quantities-1st-order}-\eqref{eq:glc-gauge-inv-2nd-order}, and then rewritten with gravitational potentials by means of Eqs.~\eqref{eq:gauge-modes-NG-1st}-\eqref{eq:gauge-modes-NG-2nd}. 

At the background level, we can check that this procedure gives the predicted area expansion rate 
\begin{align}
    E^{(0)}_{\t{eff}}(z)&= \frac{1}{8\pi a^2_zr^2_z}\frac{1}{1+z}\int_0^{2\pi} \t{d}\phi \int_0^\pi \t{d}\theta\, \sin \theta \left (\frac{2a^2_zr^2_z}{H_z}\right) \left ( -H_z +\frac{1}{a_zr_z}\right ) \nex
    &=-\frac{1}{1+z} \left ( 1-\frac{1}{a_zH_zr_z}\right ) \, , \label{eq:Eeff-bkg-computed}
\end{align}
which   agrees with  Eq.~\eqref{eq:Eeff-bg}.

At first order,  the area expansion rate can be written in compact form in terms of the light-cone fluctuations as 
\begin{align}
E^{(1)}_{\t{eff}}(z) = \frac{1}{H_z (1+z)} \int \frac{\t{d}\Omega}{4\pi} \, \mc{K}^{(1)}(z) \, , \label{eq:E1eff-def}
\end{align}
having defined the gauge-invariant kernel $\mc{K}^{(1)}(z)$  as
\begin{align}
    \mc{K}^{(1)}(z) \equiv \frac{\Xi_z}{2}\dot{\ms{N}}^{(1)}_z - \dot{\ms{V}}^{(1)}_z +\frac{1}{2H_z} \left (\frac{1}{a^2_zr^2_z}-\frac{H_z}{a_zr_z}-\frac{\dot{H}_z}{a_zH_zr_z} \right ) \ms{N}^{(1)}\oz \, ,\label{eq:K1-def} 
\end{align}
with $\Xi_z \equiv 1-(a_zH_zr_z)^{-1}$.
In order to express the final answer using standard perturbations, we recall that the derivatives w.r.t.~light-cone and standard coordinates are connected via (see Eqs.~\eqref{eq:spherical-to-glc})
\begin{equation}
    \pa_\tau = \frac{1}{a}(\pa_\eta - \pa_r) \qquad , \qquad \pa_w = \pa_r \qquad , \qquad \pa_{\tilde{\theta}^a} = \pa_{\theta^a}  \, ,  
    \label{eq:map-der}
\end{equation}
and that, for a generic quantity $X$, it holds \cite{Fanizza:2020xtv,Scaccabarozzi:2017ncm}
\begin{align}
    \pa_w X \big (\tau^\prime, w-\eta(\tau)+\eta(\tau^\prime) \big ) &= \pa_r X(\eta^\prime, \eta_\t{o}-\eta) \,   \, ,   \label{eq:map-deriv} 
    \end{align}
 and 
 \begin{align}
    \pa_w X(\tau^\prime, w) &= \pa_r X(\eta^\prime, \eta_\t{o}-\eta^\prime)  = \pa_{\eta^\prime} X(\eta^\prime, \eta_\t{o}-\eta^\prime) -\frac{\t{d}}{\t{d}\eta^\prime}X(\eta^\prime, \eta_\t{o}-\eta^\prime)  \, .
    \label{eq:map-deriv-2}
\end{align}
Moreover, let us define the first-order radial peculiar velocity
\begin{align}
    v_{|| \alpha} \equiv \pa_r P_\alpha = \frac{1}{a(\eta_\alpha)} \int_{\eta_{\t{in}}}^{\eta_\alpha} \t{d}\eta \, a(\eta) \pa_r \Phi\left (\eta,r \right) \qquad  , \qquad \alpha = \t{o}, z \, .
    \label{eq:pecvel-1st-defined}
\end{align}
By exploiting the above relations (and omitting the superscript \quotes{1} for first-order quantities), the full expression for the first-order relativistic effects on the area expansion rate is
\begin{align}
  E^{(1)}_\t{eff}(z)  &= \frac{1}{\Hcal_z(1+z)} \int \frac{\t{d}\Omega}{4\pi} \, \Bigg \{ \frac{1}{\Hcal_zr_z}\pa_\eta \left (\Psi^\t{I}_z +\Psi^\t{A}_z \right )-\Xi_z \left ( \pa_r v_{||z}+\Hcal_z v_{||z}\right ) - \pa_r \left(\Psi^\t{I}_z+\Psi^\t{A}_z\right)\nex
    & \quad  -\frac{1}{r^2_z}\int_{\eta_z}^{\eta_\t{o}}\t{d}\eta \, D^2 \Psi^\t{I}+\frac{2}{r_z}\Psi^\t{I}_z -\frac{2}{r^2_z}\int_{\eta_z}^{\eta_\t{o}}\t{d}\eta\, \Psi^\t{I}-\frac{2}{\Hcal_z r_z}\left (\frac{1}{r_z}-\frac{\Hcal^\pr_z}{\Hcal_z}\right)\int_{\eta_z}^{\eta_\t{o}}\t{d}\eta\, \pa_\eta  \Psi^\t{I} \nex
    & \quad +\frac{1}{a_\t{o}r^2_z}\int_{\eta_\t{in}}^{\eta_\t{o}}\t{d}\eta\,a \left(\Psi^\t{I}-\Psi^\t{A}\right)+\frac{1}{\Hcal_z r_z}\left (\frac{1}{r_z}-\frac{\Hcal^\pr_z}{\Hcal_z} \right )\bigg  (\Psi^\t{I}_\t{o}-\Psi^\t{A}_\t{o}-\Psi^\t{I}_z+\Psi^\t{A}_z+v_{||\t{o}}\nex
    & \quad-v_{||z} -\frac{\Hcal_\t{o}}{a_\t{o}}\int_{\eta_\t{in}}^{\eta_\t{o}}\t{d}\eta \, a \left ( \Psi^\t{I}-\Psi^\t{A}\right)\bigg )\Bigg \} \, .  \label{eq:E1-eff-final}
\end{align}

Let us then move to the second perturbative order. By dubbing for convenience
\begin{align}
    \frac{1}{I(1)}&\equiv \frac{1}{4\pi a^2_z r^2_z} \left [1-\int \frac{\t{d}\Omega}{4\pi} \mc{I}^{(1)}(z)-\int \frac{\t{d}\Omega}{4\pi} \mc{I}^{(2)}(z)+\left ( \int \frac{\t{d}\Omega}{4\pi} \mc{I}^{(1)}(z)\right )^2 \right ] \, ,\label{eq:Iint-exp} 
\end{align}
we write in compact notation
\begin{align}
   E^{(2)}_\t{eff}(z) = \frac{1}{H_z(1+z)} \left [\int \frac{\t{d}\Omega}{4\pi} \, \mc{K}^{(2)}(z)  -\int \frac{\t{d}\Omega}{4\pi}\,  \mc{K}^{(1)}(z) \int \frac{\t{d}\Omega}{4\pi} \, \mc{I}^{(1)}(z)\right ]\, , \label{eq:E2eff-compact}
\end{align}
where the  second-order gauge-invariant kernel is 
\begin{align}
    \mc{K}^{(2)}(z) & \equiv \frac{\Xi_z}{2} \left (\dot{\ms{N}}^{(2)}_z-\frac{1}{2}\dot{\ms{N}}^{(1)}_z \ms{N}^{(1)}_z -\pa_{\tau_z} \left(\ms{U}^{(1)}_z\right)^2 \right ) -\dot{\ms{V}}^{(2)}_z -\frac{\dot{\mathfrak{g}}^{(2)}_z}{4} \nex
    & \quad -\frac{1}{2a_zH_zr_z} \left ( H_z \Xi_z+\frac{\dot{H}_z}{H_z}\right )\left [\ms{N}^{(2)} -\frac{1}{4}\left(\ms{N}^{(1)}\right)^2 -\left (\ms{U}^{(1)}\right)^2\right]^\t{o}_z - \frac{\Xi_z}{4} \ms{N}^{(1)}_z\dot{\ms{N}}^{(1)}_z\nex
    & \quad +\frac{\Xi_z}{4H_z}\left ( \ms{N}^{(1)} \oz \ddot{\ms{N}}^{(1)}_z-\left(\dot{\ms{N}}^{(1)}_z\right)^2\right) + \frac{1}{4H_z}\left (2H_z\Xi_z -\frac{\dot{H}_z}{H_z}+\frac{3\dot{H}_z}{a_zH^2_zr_z} \right ) \ms{N}^{(1)} \oz \dot{\ms{N}}^{(1)}_z \nex
    & \quad -\frac{1}{4a_zH^2_zr_z}\left ( H^2_z\Xi^2_z +\frac{\dot{H}_z}{2}\Xi_z +\frac{\ddot{H}_z}{2H_z} -\frac{3\dot{H}^2_z}{2H^2_z}\right ) \left (\ms{N}^{(1)}\oz\right)^2\nex
    & \quad -\frac{1}{2a_zH_zr_z} \left ( H_z\Xi_z +\frac{\dot{H}_z}{H_z}\right )\ms{N}^{(1)} \oz \left (2\ms{V}^{(1)}_z-\frac{1}{2}\ms{N}^{(1)}_z \right ) \nex
    & \quad +\frac{1}{2H_z}\left [\left (\frac{\dot{H}_z}{H_z}-2H_z +\frac{2}{a_zr_z} \right ) \dot{\ms{V}}^{(1)}_z-\ddot{\ms{V}}^{(1)}_z\right] \ms{N}^{(1)}\oz+ \left (\Xi_z \ms{V}^{(1)}_z +\frac{1}{2H_z}\dot{\ms{V}}^{(1)}_z\right)\dot{\ms{N}}^{(1)}_z\, ,  \label{eq:K2-def}
\end{align}
and 
\begin{align}
     \mc{I}^{(1)}(z) &=  -2\Psi^\t{I}_z-2\Psi^\t{A}_z -\frac{2}{r_z}\int_{\eta_z}^{\eta_\t{o}} \t{d}\eta\, \frac{\eta - \eta_z}{\eta_\t{o}-\eta} D^2 \Psi^\t{I} +\frac{4}{r_z}\int_{\eta_z}^{\eta_\t{o}} \t{d}\eta\, \Psi^\t{I} \nex
    & \quad -\frac{2}{a_\t{o}r_z}\int_{\eta_\t{in}}^{\eta_\t{o}}\t{d}\eta \, a \left (\Psi^\t{I}-\Psi^\t{A} \right )+ 2\Xi_z \bigg (v_{||\t{o}}-v_{||z} + \Psi^\t{I}_\t{o}-\Psi^\t{A}\o-\Psi^\t{I}_z +\Psi^\t{A}_z\nex
    & \quad -2 \int_{\eta_z}^{\eta_\t{o}}\t{d}\eta \, \pa_\eta \Psi^\t{I}-\frac{\Hcal_\t{o}}{a_\t{o}} \int_{\eta_\t{in}}^{\eta_\t{o}}\t{d}\eta \, a \left (\Psi^\t{I}-\Psi^\t{A} \right ) \bigg ) \, .\label{eq:intI1-computed}
\end{align}
As an important consistency check of the above results, by combining all the contributions from Eq.~\eqref{eq:K1-def}, \eqref{eq:K2-def} and \eqref{eq:intI1-computed} to the area expansion rate averaged over the 2-sphere given in  Eq.~\eqref{eq:E2eff-compact},  the terms proportional to $\xi^\tau_{(1)z}$ and $\xi^\tau_{(2)z}$  (namely
those with the source velocity potential) cancel out. We report in Appendix~\ref{app:E2full} the full expression for the second-order relativistic corrections contained in the kernel $\mc{K}^{(2)}(z)$, with source, path and observer effects written with standard Bardeen potentials and peculiar velocities. It is also a matter of algebra to prove that the kernels $\mc{K}^{(1,2)}(z)$, weighted with the factor $[H_z(1+z)]^{-1}$, can be obtained from the redshift derivative of $\log[d_\t{A}(z)]$, with $d_\t{A}(z)$ as computed in \cite{Bechaz:2025ojy}, in compliance with what written in Eq.~\eqref{eq:Eeff-int-dA}.

Provided with these analytical results, we can now determine analytically and numerically how the inhomogeneities and anisotropies of the LSS backreact on the dynamics of the area expansion rate.

\section{Combining Light-Cone and Ensemble Averages}
\label{sec:LC-ensemble-averages}
We now estimate how a stochastic background of scalar primordial perturbations backreacts on the dynamics of the area expansion rate. Since $E^{(1)}_{\rm eff}$ is linear in Gaussian first-order perturbations, its ensemble average vanishes, and the leading effect comes from the second-order contribution
\begin{align}
   \mathbf{E}^{(2)}_\t{eff}(z) 
   \equiv \overline{ E^{(2)}_\t{eff}(z)} \, , 
\end{align}
where the overline indicates the ensemble average. In this section, we show how Eq.~\eqref{eq:E2eff-compact} can be written in terms of spectral coefficients, and how these  can be computed in the redshift and momentum space,  in the specific case of a CDM universe as well as in $\Lambda$CDM.

\subsection{Spectral decomposition of the area expansion rate}
\label{subsec:spectral-decomp-Eeff}
\paragraph{Formalism.} To implement the ensemble average of the stochastic background of metric perturbations, we decompose the first-order Bardeen potential in momentum space,
\begin{equation}
    \Psi(\eta, \mathbf{x}) = \int \frac{\t{d}^3k}{(2\pi)^{3/2}} \, E(\mathbf{k})\, \Psi_k(\eta)\,e^{i\mathbf{k} \cdot \mathbf{x}} \, , \label{eq:Fourier-decomposition}
\end{equation}
where, by statistical isotropy, each Fourier mode $\Psi_k(\eta)$ depends only on the magnitude $k \equiv |\mathbf{k}|$. For statistically homogeneous and isotropic fluctuations, $E(\mathbf{k})$ is a unit random variable that satisfies
\begin{equation}
    E^*(\mathbf{k})=E(-\mathbf{k}) \qquad , \qquad \overline{E(\mathbf{k})} = 0 \qquad , \qquad \overline{E(\mathbf{k})\,E(\mathbf{k}^\pr)} \, = \, \delta^{(3)}(\mathbf{k} + \mathbf{k}^\pr)\, .
    \label{eq:Ensemble-average conditions}
\end{equation}
As anticipated, the conditions in Eq.~\eqref{eq:Ensemble-average conditions} imply $\overline{\Psi}=0$, but $\overline{\Psi^2} \neq 0 $, so that non-trivial effects to the area expansion rate arise from quadratic- and higher-order perturbative corrections. We also introduce the dimensionless power spectrum of $\Psi$ as 
\begin{equation}
    P_{\Psi}(k,\eta) \equiv \frac{k^3}{2\pi^2}\,|\Psi_k(\eta)|^2\,. \label{eq:Power spectrum-psi}
\end{equation}

By performing the ensemble average of Eq.~\eqref{eq:E2eff-compact}, every term  (apart from the genuine second-order terms, discussed below, which lead to
the same structure) takes one of the two forms $\overline{\langle B_i \, B_j \rangle}$ or $\overline{\langle B_i \rangle \,  \langle B_j \rangle}$, where each $B_i$ is linear in $\Psi_k$ and is either a local term at the source or at the observer, or a line-of-sight integral. It follows that, in general, such terms can be written as
\begin{align}
    \overline{\langle B_i \, B_j \rangle} &= \int_0^{\infty} \frac{\t{d}k}{k} \, P_{\Psi}(k,\eta)\,C_{ij}(k,\eta)\,,\nex   
    \overline{\langle B_i \rangle \, \langle B_j \rangle} &= \int_0^{\infty} \frac{\t{d}k}{k} \, P_{\Psi}(k, \eta)\,C_{i}(k,\eta) \, C_{j}(k,\eta)\,, \label{eq:BiBj}
\end{align}
and we have that
\begin{equation}
    \mathbf{E}_{\text{eff}}^{(2)}(z) = \frac{1}{1+z} \, \int_0^{\infty} \frac{\t{d}k}{k} \, P_{\Psi}(k, \eta)\, \left ( \sum_{ij} C_{ij}(k, \eta) - \sum_{i
    \in \mc{K}^{(1)}}\sum_{j
    \in \mc{I}^{(1)}} C^{(\mc{K})}_{i}(k, \eta)C^{(\mc{I})}_j(k, \eta) \right), \label{eq:spectral_decomp}
\end{equation}
where the spectral coefficients $C_{ij}$ are read off from $\mathcal K^{(2)}$, while in the second sum $C^{(\mc{K})}_{i}$ and $C^{(\mc{I})}_j$ are the coefficients of the single terms $\mc{K}^{(1)}$ and $\mc{I}^{(1)}$, respectively. The prefactor $1/\Hcal_z$ present in Eq.~\eqref{eq:E2eff-compact} is absorbed in the definition of the dimensionless coefficients $C_{ij}$ and $C^{(\mc{K}, \mc{I})}_i$. In order to compute them, we first notice that, in the specific case of a CDM-dominated universe, the spectral distribution of scalar perturbations is time-independent, $\partial_{\eta}\Psi_k = 0$, so that every term of Eqs.~\eqref{eq:BiBj} is parametrized by constant spectral coefficients.
Instead, in the $\Lambda$CDM model, the closed equation for the Newtonian potential $\Phi=\Psi$ is
\begin{equation} 
   \Psi^{\prime \prime}_k+3\mathcal{H}\Psi^\prime_k + \bigg (2\frac{a^{\prime \prime}}{a}-\mathcal{H}^2 \bigg ) \Psi_k =0\, , 
\end{equation}
whose growing mode decays at late times, so the power spectrum is no longer time independent. By writing  the solution for the Fourier mode $\Psi_k(\eta)$ as 
\begin{align}
\Psi_k(\eta)=\frac{g(\eta)}{g(\eta\o)} \, \Psi_k(\eta\o)\, , \label{eq:psi-g-evol}
\end{align} 
the growth suppression factor $g$ is well approximated by~\cite{Eisenstein:1997ij,Peter:2013avv}
\begin{align}
  g&=\frac{5}{2}g_\infty\frac{\Omega_m}{\Omega_m^{4/7}-\Omega_\Lambda+\left(1+\Omega_m/2\right)\left(1+\Omega_\Lambda/70\right)}\,, 
  \label{eq:growth}
\end{align}
where $g_\infty$ stands for the value of $g(\eta)$ at early  times, when the Universe was matter dominated, and is fixed
by the requirement $g(\eta\o) = 1$. Moving to redshift space, the functions $\Omega_\t{m}$ and $\Omega_\Lambda$ read
\begin{align}
  \Omega_\t{m}(z)&=\frac{\Omega_{m0}(1+z)^3}{\Omega_{\Lambda}+\Omega_{m0}(1+z)^3}\qquad , \qquad \Omega_\Lambda(z)=\frac{\Omega_{\Lambda 0}}{\Omega_{\Lambda}+\Omega_{m0}(1+z)^3}\, .
\end{align}

\paragraph{Genuine second-order contributions.} The second-order potentials $\Psi^{(2)}$ and $\Phi^{(2)}$ enter $\mathbf E^{(2)}_{\rm eff}$ linearly, and they are related to the first-order Bardeen potential via the Einstein equations at second order. Following~\cite{Bartolo:2005kv,Ben-Dayan:2013nkf}, we use the solution obtained in the PG in~\cite{Bartolo:2005kv}, and we neglect second-order vector and tensor modes. Writing $\Psi\o(\mathbf x)\equiv\Psi(\eta\o,\mathbf x)$ for the potential today, so that $\Psi(\eta,\mathbf x)=g(\eta)\,\Psi\o(\mathbf x)$ with $g(\eta\o)=1$, such a solution in $\Lambda$CDM -- and neglecting primordial non-Gaussianity \cite{Planck:2019kim} -- reads  
\begin{align}
    \Psi^{(2)}(\eta)  &= \left ( B_1(\eta) - 2\,g_{\infty}\, g(\eta)  \right) \Psi\o^2 + \left (B_2(\eta) - \frac{4}{3}\,g_{\infty}\, g(\eta) \right )\mathcal{O}^{ij}\partial_i\Psi\o\,\partial_j\Psi\o\nex
    &  + B_3(\eta)\,\mathcal{O}_3^{ij}\partial_i\Psi\o\,\partial_j\Psi\o + B_4(\eta)\mathcal{O}_4^{ij}\partial_i\Psi\o\,\partial_j\Psi\o\, , \nex
    \Phi^{(2)}(\eta)  &= \left ( B_1(\eta) + 4\,g^2(\eta) - 2\,g_{\infty}\, g(\eta)  \right) \Psi\o^2 \nex
    & \quad  +\left [ B_2(\eta)+  \frac{4}{3}\, g^2(\eta) \, \left ( e(\eta) + \frac{3}{2} \right) - \frac{4}{3}\,g_{\infty}\, g(\eta) \right ]\, \mathcal{O}^{ij}\partial_i\Psi\o\,\partial_j\Psi\o \nex
    & 
\quad + B_3(\eta)\,\mathcal{O}_3^{ij}\partial_i\Psi\o\,\partial_j\Psi\o +B_4(\eta)\mathcal{O}_4^{ij}\partial_i\Psi\o\,\partial_j\Psi\o\, , \label{eq:Phi2_evol}
\end{align}
where
\begin{equation}
    \mathcal{O}^{ij} = \nabla^{-2} \left ( \delta^{ij} - 3 \frac{\partial^i \, \partial^j}{\Delta_3}\right) \qquad , \qquad \mathcal{O}_3^{ij} = \frac{\partial^i \, \partial^j}{\Delta_3} \qquad , \qquad \mathcal{O}_4^{ij} =  \delta^{ij} \,.
\end{equation}
 The time-dependent coefficients are
\begin{align}
    B_A(\eta)=\frac{1}{\Hcal^2\o\left[l(\eta\o)+\frac{3}{2}\Omega_{\rm m0}\right]}\int_{\eta_{\rm m}}^{\eta}\t{d}\tilde\eta\; Q_A(\tilde\eta)\, g^2(\tilde\eta)\,a(\tilde\eta)\left[g(\eta)\Hcal(\tilde\eta)-g(\tilde\eta)\frac{a^2(\tilde\eta)}{a^2(\eta)}\Hcal(\eta)\right] \, ,  \label{eq:B-def}
\end{align}
with 
\begin{align}
    Q_1=\Hcal^2(l-1)^2 \,\,   , \,\, Q_2=2\Hcal^2\left[2(l-1)^2-3+3\Omega_{\rm m}\right]  \,\,   , \,\,  Q_3=\frac{4}{3}\left(e+\frac{3}{2}\right) \,\,   , \,\,   Q_4=-1 \, , 
\end{align}
and with 
\begin{align}
    l(\eta) &= 1+\frac{g^\pr(\eta)}{\Hcal(\eta)\,g(\eta)}\qquad , \qquad e(\eta)=\frac{l^2(\eta)}{\Omega_\t{m}(\eta)}\,, \label{eq:l-e}
\end{align}
where $\eta_{\rm m}$ is the onset of matter domination. Its precise value does not affect the results~\cite{Ben-Dayan:2013nkf}.

In a CDM-dominated universe  we have $g=g_\infty=1$, $e=1$, $B_1=B_2=0$, $B_3=20/(21\mathcal H^2)$ and $B_4=-2/(7\mathcal H^2)$, with $\mathcal H=2/\eta$. Then, Eqs.~\eqref{eq:Phi2_evol} reduce to
\begin{align}
    \Psi^{(2)}(\eta) & = -2 \Psi\o^2 -\frac{4}{3} \mathcal{O}^{ij}\partial_i\Psi\o\partial_j\Psi\o + B_3(\eta)\mathcal{O}_3^{ij}\partial_i\Psi\o\partial_j\Psi\o + B_4(\eta)\mathcal{O}_4^{ij}\partial_i\Psi\o\partial_j\Psi\o\, , \nex
    \Phi^{(2)}(\eta)  &= 2\, \Psi\o^2 +2\, \mathcal{O}^{ij}\partial_i\Psi\o\,\partial_j\Psi\o + B_3(\eta)\,\mathcal{O}_3^{ij}\partial_i\Psi\o\,\partial_j\Psi\o + B_4(\eta)\mathcal{O}_4^{ij}\partial_i\Psi\o\,\partial_j\Psi\o\,. \label{eq:Phi2-CDM}
\end{align}

The ensemble and light-cone averages of the quadratic combinations $\mathcal{O}^{ij}\partial_i\Psi\o\,\partial_j\Psi\o$,  $\mathcal{O}_3^{ij}\partial_i\Psi\o\,\partial_j\Psi\o$ and \( \mathcal{O}_4^{ij}\partial_i\Psi\o\,\partial_j\Psi\o \) were computed in~\cite{Ben-Dayan:2013nkf}, with the results
\begin{align}
    \overline{\left \langle \mc{O}^{ij}\pa_i \Psi\o \pa_j \Psi\o\right \rangle}&= \int_0^\infty \t{d}k\, \frac{k^2}{2\pi^2} \left (\frac{8k}{15}\Psi_k \pa_k \Psi^*_k +\frac{2k^2}{15}\Psi_k \pa^2_k \Psi^*_k \right )\, , \nex
    \overline{\left \langle \mc{O}_3^{ij}\pa_i \Psi\o \pa_j \Psi\o\right \rangle}&= \frac{1}{3}  \overline{\left \langle \mc{O}_4^{ij}\pa_i \Psi\o \pa_j \Psi\o\right \rangle}=\int_0^\infty \frac{\t{d}k}{k}\, \frac{k^2}{3}P_\Psi (k,\eta\o)\, .\label{eq:average-Oij}
\end{align}

\subsection{Analytical derivation of the spectral coefficients}
\label{subsec:spectral-coeff}
In this subsection, we  give a proof-of-concept derivation of some  of the spectral coefficients $C_{ij}$ and $C^{(\mc{K}, \mc{I})}_{i}$ introduced before, discussing  the general computational strategy and their overall rescaling in momentum space.

\paragraph{Computational tools.} As an illustrative example, let us calculate the following two spectral coefficients in the simplest case of a CDM-dominated universe, where the gravitational potentials are independent of time. For instance, dubbing for brevity $r(z) \equiv \eta\o-\eta(z)\equiv r_z$, we have
\begin{align}
    \overline{\left \langle \Psi_z \frac{Q_z}{r_z }\right \rangle} &=\frac{2}{r_z}\int \frac{\t{d}^3 k \, \t{d}^3k^\pr}{(2\pi)^3}\, \overline{E(\mathbf{k})E(\mathbf{k}^\pr)} \int \frac{\t{d}\Omega}{4\pi} \,  \Psi_k(\eta_z) e^{ikr_z \cos\theta} \int_{\eta_z}^{\eta\o}\t{d}\eta\, \Psi_{k^\pr}(\eta)e^{ik^\pr (\eta\o-\eta)\cos\theta}\nex
    &= 2\int_0^\infty \frac{\t{d}k}{k}\, P_\Psi(k,\eta\o) \frac{\t{SinInt}(kr_z)}{kr_z}\, , \nex
    \overline{\left \langle \Psi_z \right\rangle \left \langle \frac{Q_z}{r_z}\right\rangle}&=\frac{2}{r_z}\int \frac{\t{d}^3 k \, \t{d}^3k^\pr}{(2\pi)^3}\, \overline{E(\mathbf{k})E(\mathbf{k}^\pr)}\left [\int \frac{\t{d}\Omega}{4\pi}\Psi_k(\eta_z)e^{ikr_z\cos\theta} \right ] \nex
    & \quad \times \left [\int \frac{\t{d}\Omega^\pr}{4\pi}\int_{\eta_z}^{\eta\o}\t{d}\eta\, \Psi_{k^\pr}(\eta)e^{ik^\pr(\eta\o-\eta)\cos\theta^\pr} \right ]\nex
    &=2\int_0^\infty \frac{\t{d}k}{k}\, P_\Psi(k,\eta\o)\frac{\sin(kr_z)}{kr_z}\frac{\t{SinInt}(kr_z)}{kr_z}\, , 
\end{align}
where we have introduced 
\begin{align}
    \t{SinInt}(x)\equiv \int_0^x \frac{\t{d}y}{y}\, \sin(y)\, , 
\end{align}
and we have used the time-independence of perturbations in CDM, $\Psi_k(\eta_z)\equiv \Psi_k(\eta\o)$. Regarding terms involving the peculiar velocity, one can proceed in a similar way and find, for example, that
\begin{align}
\overline{\left \langle v_{||z}\frac{D^2Q_z}{r_z}\right \rangle}
&= 2\int \frac{\t{d}^3 k \, \t{d}^3k^\pr}{(2\pi)^3}\, \overline{E(\mathbf{k})E(\mathbf{k}^\pr)} \int \frac{\t{d}\Omega}{4\pi}\int_{\eta_\t{in}}^{\eta_z} \t{d}\eta\, \frac{a(\eta)}{a(\eta_z)}ik\cos\theta  \Psi_k(\eta)e^{ikr_z\cos\theta} \nex
& \quad \times \int_{\eta_z}^{\eta\o}\t{d}\eta^\pr \, k^\pr(\eta\o-\eta^\pr)\left [2i \cos\theta + k^\pr (\eta\o-\eta^\pr)\sin^2\theta \right ] \Psi_{k^\pr}(\eta^\pr)e^{ik^\pr (\eta\o-\eta^\pr)\cos\theta}\nex
& = \frac{4f_z}{r_z} \int_0^\infty \frac{\t{d}k}{k} P_\Psi (k,\eta\o) \left [1+\frac{k^2r^2_z}{3}-\cos(kr_z)-kr_z\t{SinInt}(kr_z) \right ]\, ,\label{eq:Cij-example}
\end{align}
where we have defined
\begin{align}
    f_\alpha \equiv \int_{\eta_\t{in}}^{\eta_\alpha}\t{d}\eta\, \frac{a(\eta)}{a(\eta_\alpha)}=\frac{\eta^3_\alpha-\eta^3_\t{in}}{3\eta^2_\alpha}\simeq \frac{\eta_\alpha}{3} \qquad , \qquad \alpha=\t{o},z\, , \label{eq:f-def}
\end{align}
having used that the perturbations were negligible at $\eta_\t{in}\ll \eta_\alpha$. Meanwhile, we notice that $\overline{\left \langle v_{||z}\right \rangle \left \langle D^2Q_z/r_z\right \rangle}=0$, because the angular integral, involved in the light-cone averaging, of the angular Laplacian of any function vanishes identically before taking the ensemble average.

In the more general scenario of a $\Lambda$CDM universe, since the  gravitational potential is time dependent (see Eq.~\eqref{eq:psi-g-evol}), the time dependence cannot be factorized from the momentum dependence, and the spectral coefficients can only be computed numerically. However, compact analytical expressions can still be obtained also in the $\Lambda$CDM case with the following approximation: each potential $\Psi_k(\eta, \eta\o-\eta)$ appearing inside an integral performed along the path $\eta\o-\eta$ (such as the one defining $Q$, and its radial and angular derivatives) is replaced with $\Psi_k(\eta_z, \eta\o-\eta)$, because 
the leading contributions to the time integral originate from a range of values of $\eta$ near $\eta_z$ \cite{Ben-Dayan:2013nkf}. With this proviso, the spectral coefficients in $\Lambda$CDM have the same expressions as those valid in CDM, but we have to add a factor $g(\eta_\alpha)/g(\eta\o)$ whenever a potential is present, and the function $f_\alpha$ defined in Eq.~\eqref{eq:f-def} must be promoted to the more general definition
\begin{align}
    \tilde{f}_\alpha \equiv  \int_{\eta_\t{in}}^{\eta_\alpha}\t{d}\eta\, \frac{a(\eta)}{a(\eta_\alpha)}\frac{g(\eta)}{g(\eta\o)} \, , \label{eq:ftilde-def}
\end{align}
whose values can be easily tabulated numerically. Furthermore, in $\Lambda$CDM, the  value of the power spectrum at a generic time $\eta$, $P_\Psi (k, \eta)$, is obtained from the primordial one $P_\Psi(k)$ (that will be provided in the next section) by accounting for the time evolution of the gravitational potential:
\begin{align}
    P_\Psi(k, \eta)= P_\Psi(k) \left (\frac{g(\eta)}{g_\infty} \right )^2 \, .\label{eq:P-psi-evolv} 
\end{align}

\paragraph{Leading spectral coefficients.} Among the hundreds of spectral coefficients generated by the analytical terms of Eq.~\eqref{eq:E2eff-compact} (see Appendix~\ref{app:E2full}), we identify as \quotes{leading} those containing the largest powers of the wavenumber $k$ in the sub-Hubble regime ($k \gg \Hcal$). For the area expansion rate, these are the coefficients scaling as $k^2$, as illustrated by the second term in the square brackets of Eq.~\eqref{eq:Cij-example}. A large fraction of these contributions originates from terms involving radial derivatives of the gravitational potentials and peculiar velocities, which generate powers of the radial wavenumber in Fourier space. Furthermore, terms involving only angular derivatives can also yield a $k^2$-enhanced spectral coefficient after expressing the velocity and metric fluctuations in Fourier space and performing the angular and ensemble averages. This also applies to  genuine second-order perturbations. In particular, as discussed in \cite{Ben-Dayan:2013nkf}, their leading spectral coefficients originate from the averages of the quantities $\mc{O}^{ij}_3\pa_i \Psi\o \, \pa_j \Psi\o$ and $\mc{O}^{ij}_4\pa_i \Psi\o \, \pa_j \Psi\o$, whereas the term $\mc{O}^{ij}\pa_i \Psi\o \, \pa_j \Psi\o$ is sub-leading, since $\pa_k \Psi_k \sim \Psi_k/k$, see Eqs.~\eqref{eq:average-Oij}. We highlight that all the $k^2$-enhanced spectral coefficients originate from the second-order kernel $\mc{K}^{(2)}(z)$, whose full expression is reported in Eq.~\eqref{eq:K2-expanded}, while the terms arising from the product of $\mc{K}^{(1)}(z)$ with $\mc{I}^{(1)}(z)$ as in Eq.~\eqref{eq:intI1-computed} all give sub-leading coefficients. This discussion concerns only the momentum dependence of the coefficients; as we will show in the next section,  terms that are in principle sub-leading will play a significant role at low redshifts, because of  geometric pre-factors going as $1/r_z$, which become large as $z\to 0$.

The list of the $k^2$-enhanced spectral coefficients is reported in Appendix~\ref{app:Ci-leading}, and will be used in the next section to obtain the  numerical evaluations of the backreaction effects on the area expansion rate.


\section{Numerical Results and Discussions}
\label{sec:numerics}
We now evaluate the backreaction on the area expansion rate starting from the expression in terms of the spectral coefficients $C_{ij}$ and $C^{(\mc{K}, \mc{I})}_i$, for a realistic spectrum of perturbations of primordial origin.  Given the background area expansion rate $E_{\text{eff}}^{(0)}(z)$ as a reference, we quantify the backreaction through the fractional correction defined as
\begin{equation}  f_E(z)\equiv\frac{\mathbf E^{(2)}_{\rm eff}(z)}{ E^{(0)}_{\rm eff}(z)}\,. \label{eq:fE-def}
\end{equation}
We first specify the input and details shared by each case of study, then present the results for both a CDM-dominated universe and  for $\Lambda$CDM. On general grounds, we expect the backreaction to be smaller in $\Lambda$CDM, as found for the flux and luminosity-redshift relation \cite{Ben-Dayan:2013nkf}, because, for the same primordial amplitude, the smaller equality scale and the late-time decay of the potentials reduce the power on the scales that dominate the effect.

\subsection{Power spectrum and cutoff sensitivity}
\label{subsec:numerics-setup}

Following \cite{Ben-Dayan:2013nkf}, we write the primordial power spectrum of the Bardeen potential as 
\begin{equation}
    P_{\Psi}(k) = \left ( \frac{3}{5} \right)^2 \, \Delta_{\mathcal{R}}^2 T^2(k) \qquad , \qquad \Delta_{\mathcal{R}}^2 = A_\mathcal{R} \, \left ( \frac{k}{k_0} \right)^{n_\mathcal{R} - 1}\,, \label{eq:Power_spectrum}
\end{equation}
where \(\Delta_{\mathcal{R}}^2\) is the primordial power spectrum of curvature perturbations outside the horizon and the transfer function $ T(k)$ accounts for the sub-horizon evolution of the modes re-entering during the radiation-dominated era. This coincides with the total power spectrum to be inserted in Eq.~\eqref{eq:spectral_decomp} only for a CDM universe, whereas in $\Lambda$CDM we have to insert the time dependence of the power spectrum by using  Eq.~\eqref{eq:P-psi-evolv}.

The values of the cosmological parameters characterizing the primordial power spectrum, namely the amplitude of scalar modes $A_\mc{R}$, the spectral index $n_\mc{R}$ and the pivot scale $k_0$, are taken from the Planck collaboration \cite{Planck:2018vyg}. For the background cosmological parameters, we adopt the constraints obtained from  DESI DR2 BAO measurements \cite{DESI2025DR2II}. These values are reported in Table~\ref{tab:cosmopar}.
\begin{table}
\[
\begin{array}{cc}
\toprule
    \text{Parameter} & \text{Value}  \\
 \midrule   
     A_\mathcal{R} & 2.1 \cdot 10^{-9}\\
     n_\mathcal{R}& 0.965\\
     h & 0.685 \\
     \Omega_\text{b}h^2& 0.023\\
      \Omega_\text{m}h^2&0.139 \\
      k_0 & 0.05 \, \t{Mpc}^{-1}\\
\bottomrule
\end{array}
\]
\vspace{-10pt}
    \caption{Cosmological parameters \cite{Planck:2018vyg,DESI2025DR2II}  used to obtain the  numerical plots in $\Lambda$CDM. For the CDM case, we have $\Omega_{\t{m}0}=1$ and we neglect baryons ($\Omega_{\t{b}}=0$).}
    \label{tab:cosmopar}
\end{table}

Furthermore, we use the results of~\cite{Eisenstein:1997ik} for the behavior of $T(k)$,
\begin{align}
    T (q) = \frac{L(q)}{L(q) + q^2\, C(q)}\quad , \quad L(q) = \log(2e + 1.8 \, q)\quad , \quad  C(q) = 14.2 + \frac{731}{1 + 62.5 \,q}\, , \label{eq:transfer-functions}
\end{align}
where $q=k/(h \Gamma)\, \t{Mpc}$ depends on the energy budget considered as
\begin{align}
\Gamma &\equiv\Omega_{\t{m}0} h \left ( \alpha_\Gamma +\frac{1-\alpha_\Gamma}{1+\left (0.43ks \right)^4}\right )\, , \nex
 \alpha_\Gamma &\equiv 1-0.328\log \left(431\Omega_{\t{m}0}h^2\right)\frac{\Omega_{\t{b}0}}{\Omega_{\t{m}0}}+0.38\log \left (22.3 \Omega_{\t{m}0}h^2\right)\left ( \frac{\Omega_{\t{b}0}}{\Omega_{\t{m}0}}\right)^2 \, , \nex
   s &\equiv \frac{44.5\log\left(9.83\Omega_{\t{m}0}^{-1} h^{-2}\right)}{\sqrt{1+10\left(\Omega_{\t{b}0}h^2\right)^{3/4}}} \,\t{Mpc}\, , 
   \label{eq:transfer-parameters}
\end{align}
with $s$ the sound horizon and $\Gamma$  the $k$-dependent effective shape parameter.
In the simplest case of a CDM universe, we just have 
\begin{align}
    q=\frac{k}{13.41 k_\t{eq}} \qquad , \qquad k_\t{eq}\approx 0.07\, \Omega_{\t{m}0} h^2 \, \t{Mpc}^{-1}\, , 
\end{align}
with $k_{\t{eq}}$  the scale corresponding to matter-radiation equality. The transfer function $T(k)$ tends to unity for $k\lesssim10^{-3}\,{\rm Mpc}^{-1}$, and falls off as $k^{-2}\log k$ for $k\gtrsim2.5\,{\rm Mpc}^{-1}$, which is already deep inside the non-linear regime, approximately starting at \( k_\t{NL} \gtrsim 0.1 \, h \, \mathrm{Mpc}^{-1}\). 
Since the transition to the non-linear regime depends on redshift, its corresponding redshift scale can be estimated as
\begin{align}
z_{\rm NL}\simeq r_z H_0\simeq \frac{H_0}{k_{\rm NL}}\simeq 3\cdot 10^{-3}. \label{eq:zNL}
\end{align}
Accordingly, we restrict our numerical evaluations to the redshift interval $z_{\rm NL}\leqslant z\leqslant 1$. The lower boundary ensures that we remain outside the regime where non-linear structure formation becomes relevant, while the upper boundary is adopted as a practical choice for the numerical analysis, thus ensuring that the background term in the denominator of $f_E(z)$ does not vanish.

The $k$-integrals of the spectral coefficients as defined in Eqs.~\eqref{eq:BiBj} require infrared and ultraviolet cutoffs. In the infrared, $kr_z\ll1$, all spectral coefficients $C_{ij}$ and $C^{(\mc{K})}_iC^{(\mc{I})}_j$ are at most $\mathcal O(1)$, and most of them vanish as $\mathcal O\left(k^2r_z^2\right)$: no term diverges, and in fact the contribution is sub-leading. We are therefore justified in working on sub-horizon scales, and set the infrared cutoff to be the size of the present horizon, $k_{\rm IR}=\Hcal_0$. In the ultraviolet, $kr_z\gg1$, the sum of all the spectral coefficients grows at most as $(kr_z)^2$. Combined with the $k^{-4}\log^2k$ fall-off of $T^2(k)$, this makes all integrals convergent, a  result that is worth emphasizing and in line with the luminosity flux \cite{Ben-Dayan:2012uam,Ben-Dayan:2013nkf}. 

Let us now investigate the backreaction on the area expansion rate by taking into consideration its dependence on the ultraviolet cutoff. To mitigate the sensitivity of the numerical results to the sharp UV cutoff, we introduce a smooth cosine-tapered window function in the integrand of Eq.~\eqref{eq:spectral_decomp}: by picking a small parameter $\epsilon$ and defining $k_\epsilon\equiv (1-\epsilon)k_\t{UV}$, we take
\begin{align}
    W(k; \epsilon) \equiv 
    \begin{cases}
        1 & \t{for}\,  k \leqslant k_\epsilon \, , \\[1ex]
        \frac{1}{2}\left[1+\cos\left(\pi\frac{k-k_{\epsilon}}{k_{\rm UV}-k_{\epsilon}}\right)\right] 
& \t{for}\, k_{\epsilon}<k<k_{\rm UV}\, , \\[1ex]
0 & \t{for}\, k\geqslant k_{\rm UV}.
    \end{cases}
\end{align}
Here, we set $\ka=0.15$. This prescription smoothly suppresses modes approaching the UV cutoff and avoids an abrupt truncation of the integrand.

\begin{figure}
\centering
{\includegraphics[width=.8\textwidth]{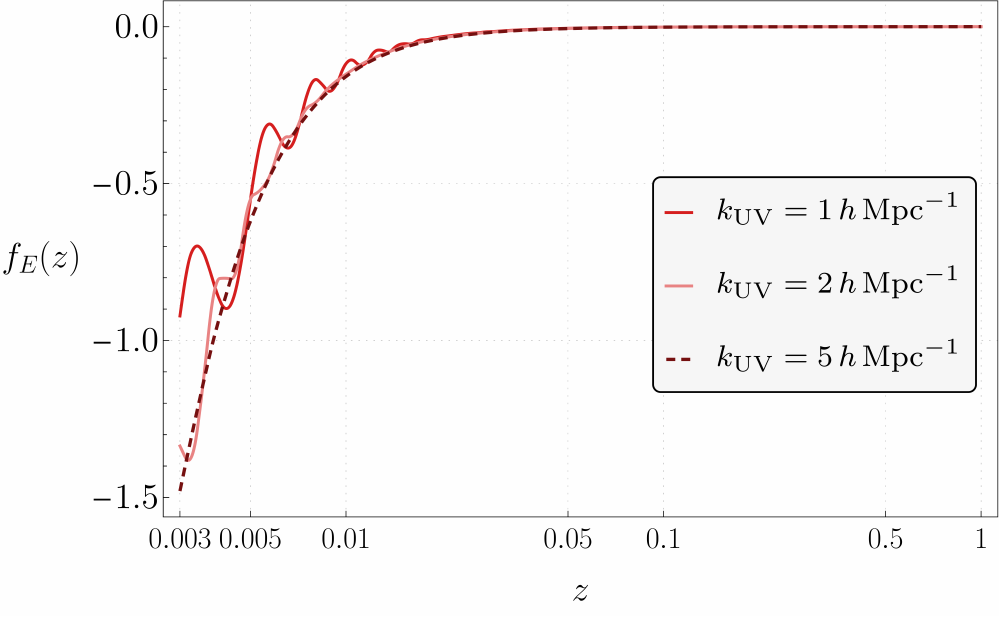}}
\caption{Full fractional correction of the area expansion rate (with logarithmic redshift axis) in the CDM model for three different values of the UV cutoff.}
\label{fig:fE-CDM-kUV}
\end{figure}

\begin{figure}
\centering
{\includegraphics[width=.8\textwidth]{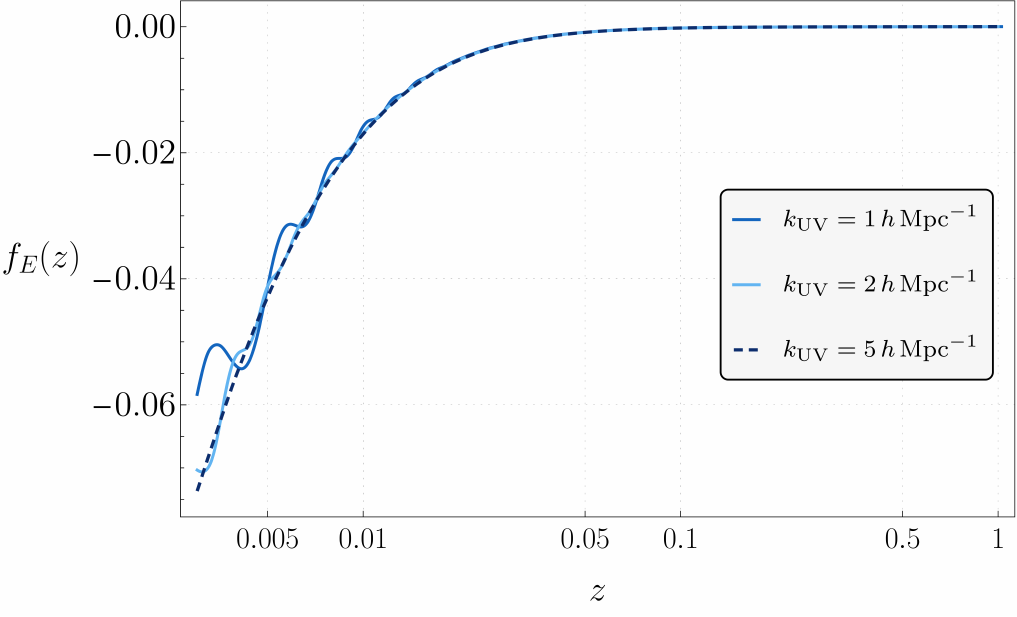}}
\caption{Full fractional correction  of the area expansion rate (with logarithmic redshift axis) in the $\Lambda$CDM model for three different values of the UV cutoff. }
\label{fig:fE-LambdaCDM-kUV}
\end{figure}

We evaluate the fractional correction for the choices $k_{\rm UV}=\{1h,2h,5h\}\,{\rm Mpc}^{-1}$. The results are reported in Figs.~\ref{fig:fE-CDM-kUV} and~\ref{fig:fE-LambdaCDM-kUV} for the CDM and $\Lambda$CDM cases, respectively. As it is clear from the plots, the dependence on the cutoff turns out to be very mild, essentially negligible. In particular, let us remark that all the spectral coefficients  that would in principle rescale with $k^4$ or $k^3 \, \t{SinInt}(kr_z)$ -- and would therefore introduce a hard dependence on $k_\t{UV}$ -- cancel out in taking the sum as in Eq.~\eqref{eq:spectral_decomp}.  Their exact cancellation confirms the predictions of \cite{Ben-Dayan:2012uam,Ben-Dayan:2013nkf} that any well-defined cosmological observable admits a well-behaved spectral decomposition in the UV regime.

From  Figs.~\ref{fig:fE-CDM-kUV} and~\ref{fig:fE-LambdaCDM-kUV}, we also notice that, by decreasing the value of $k_\t{UV}$, some residual oscillatory features appear in the numerical results for $z\lesssim 2 \cdot 10^{-2}$. These arise from the incomplete cancellation of oscillating contributions to the $k$-integrals, involving terms such as $\sin(kr_z)$ and $\cos(kr_z)$. Indeed, at low redshift, we can approximate $r_z \simeq z/H_0$, and then obtain an estimate for the period of oscillations, $\Delta z\simeq 2\pi H_0/k_{\t{UV}}$.  As $k_{\rm UV}$ decreases, the characteristic oscillation scale in redshift increases, making these features more pronounced. For example, for $k_\t{UV}=1h \, \t{Mpc}^{-1}$, we have $\Delta z \simeq 2.3 \cdot 10^{-3}$, comparable to the spacing of the peaks in Fig.~\ref{fig:fE-LambdaCDM-kUV} ($z_\t{peaks} \simeq 0.0042,0.0065,0.0089,0.0120$).
We therefore restrict our analysis to sufficiently large UV cutoffs, for which these residual oscillations are effectively suppressed.

\subsection{Fractional correction and  dispersion of the area expansion rate}
\label{subsec:numerics-CDM-LCDM}
We now focus in more detail on the redshift dependence and the overall amplitude of the fractional correction, as defined in Eq.~\eqref{eq:fE-def}, as well as on the standard deviation of $E_\t{eff}(z)$. 
For a generic light-cone  observable $S$, as is the case for $E_\t{eff}$, this is defined as
\begin{align}
    \sigma_S \equiv \sqrt{\overline{ \left \langle S \right \rangle^2 }-\left (\overline{ \left \langle S \right \rangle } \right )^2} \, . 
\end{align}
In particular, since $E^{(1)}_{\rm eff}$ has vanishing ensemble average, at leading order the variance of the area expansion rate relative to its background is 
\begin{equation}
\sigma_{E}^2(z)=\frac{\overline{\left(E^{(1)}_\t{eff}\right)^2}}{\left| E^{(0)}_{\rm eff}(z)\right|^2}\,.
  \label{eq:sigma-fE}
\end{equation}
Its spectral decomposition then reads
\begin{align}
    \sigma_E(z) &= \frac{1}{\left | \Xi_z \right |} \left [\int_{k_{\t{IR}}}^{k_\t{UV}} \frac{\t{d}k}{k}\, P_\Psi(k,\eta\o) W(k;\ka) \sum_{i,j \in \mc{K}^{(1)}}C^{(\mc{K})}_i (k,z)C^{(\mc{K})}_j (k,z) \right ]^{1/2}\, , 
\end{align}
where $C^{(\mc{K})}_i (k,z)$ are the same coefficients that  enter the second sum  in Eq.~\eqref{eq:spectral_decomp}.

\begin{figure}
\centering
{\includegraphics[width=.8\textwidth]{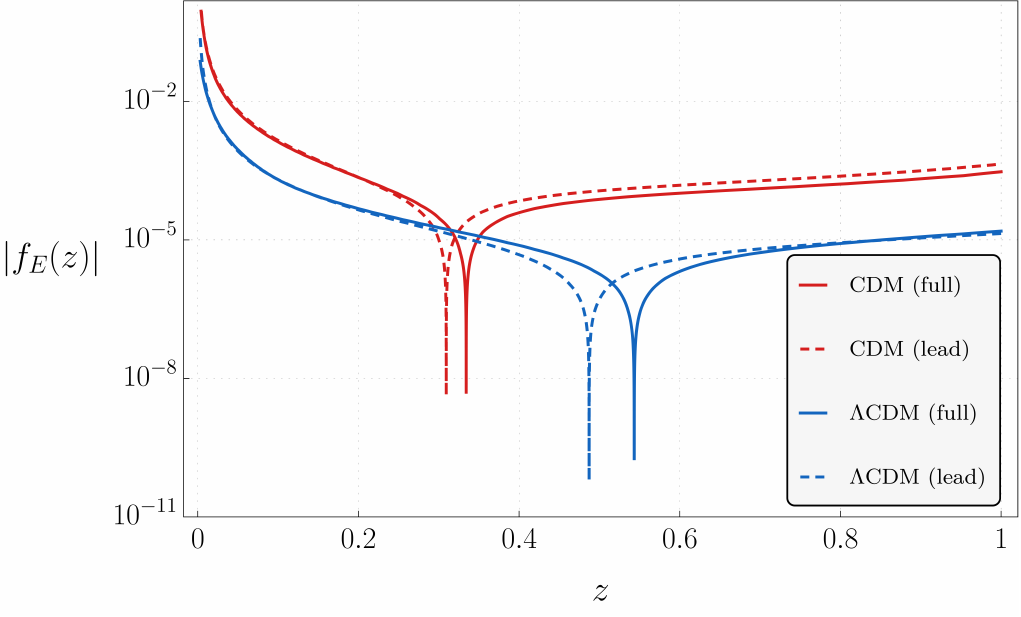}}
\caption{Absolute value of the fractional correction $f_E(z)$, for the leading  contributions only (dashed) and for all contributions (solid).}
\label{fig:fE-tot}
\end{figure}

In Fig.~\ref{fig:fE-tot}, we report  the absolute value of the fractional correction using a logarithmic scale, where the red curves refer to the CDM case, and the blue ones to the $\Lambda$CDM case. The dashed lines are obtained by considering only the leading, $k^2$-enhanced spectral coefficients reported in Table~\ref{tab:leadingk2}, whereas the solid lines correspond to the full expression. For the CDM case, we set $\Omega_{\t{m}0}=1$ and neglect baryons in the transfer function, while in the $\Lambda$CDM case we use the general results of Eqs.~\eqref{eq:transfer-parameters}. In both cases, the UV cutoff is set to $k_\t{UV}=5 h \, \t{Mpc}^{-1}\simeq3.4\,{\rm Mpc}^{-1}$. 

Let us first compare  the full fractional correction with the one obtained by retaining only the leading coefficients of Table~\ref{tab:leadingk2}. In $\Lambda$CDM, for $0.01\lesssim z\lesssim 0.45$ and $0.6\lesssim z\lesssim 1$, the two differ by approximately a factor 2, 
but, at lower redshifts, the geometric pre-factors mentioned at the end of Sec.~\ref{sec:LC-ensemble-averages} matter more. Indeed, in the regime $z < 0.01$, where peculiar velocities dominate, the difference grows up to a factor 5. 
Consequently, although the leading spectral coefficients capture the dominant contribution over a broad redshift range, sub-leading terms become  relevant at low redshifts and are needed to accurately describe the full correction. 
\begin{figure}
\centering
{\includegraphics[width=.51\textwidth]{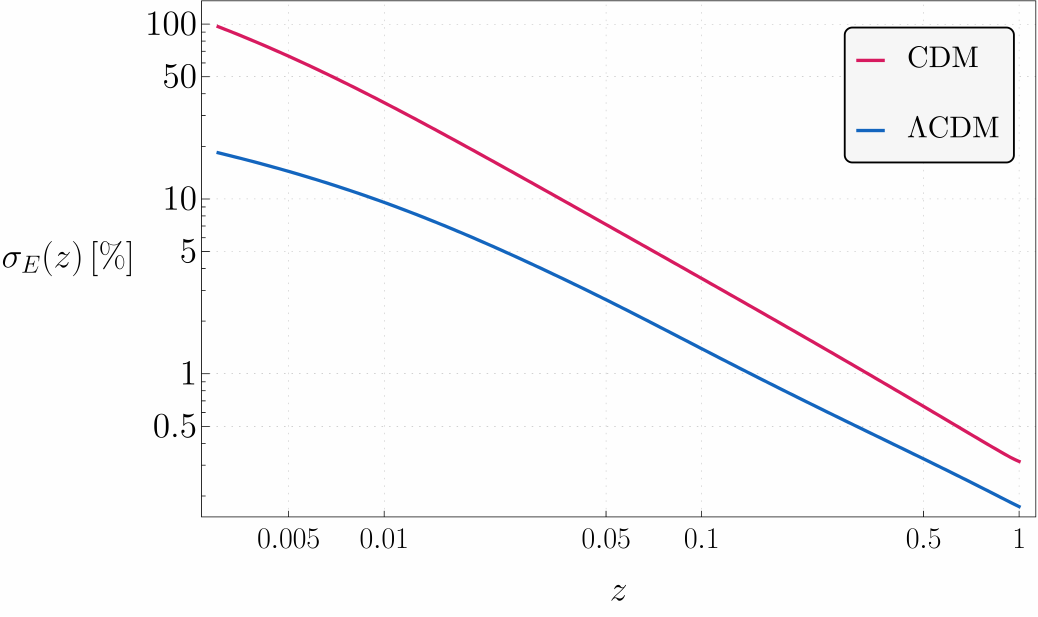}} \hfill 
\includegraphics[width=.47\textwidth]{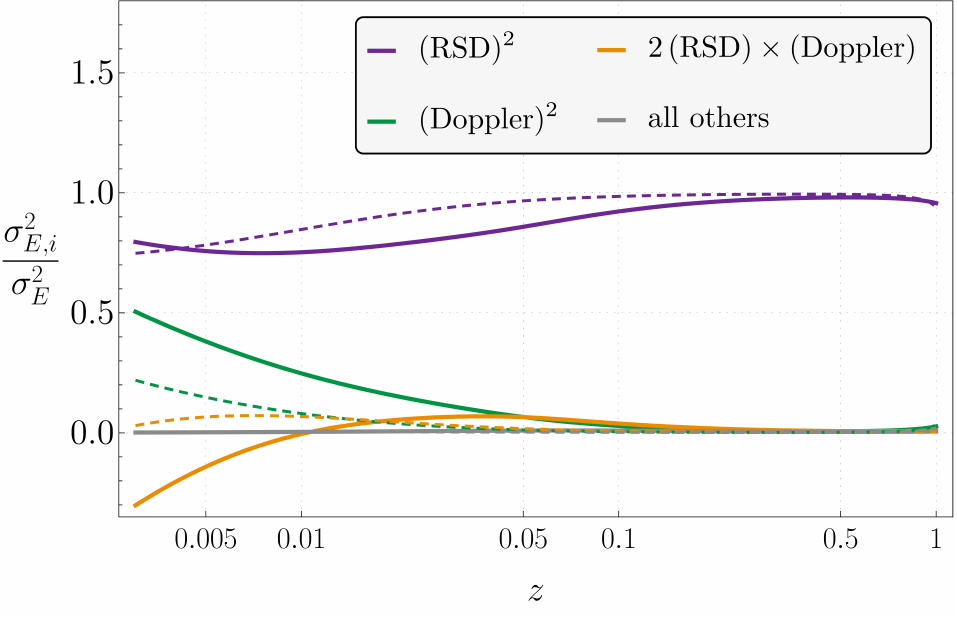}
\caption{\textit{Left:} relative standard deviation (with logarithmic redshift axis) of the area expansion rate. \textit{Right:}  fractional contributions  to $\sigma_E^2(z)$ from the RSD auto-term, the Doppler group (collecting $v_{||z}$ and $\partial_r\Psi_z$ terms), their cross-term, and all remaining terms, in $\Lambda$CDM (solid) and CDM (dashed). }
\label{fig:fE-sigma-tot}
\end{figure}

Furthermore, in Fig.~\ref{fig:fE-sigma-tot} we show the relative standard deviation $\sigma_E(z)$ of the area expansion rate  as defined in Eq.~\eqref{eq:sigma-fE} (left panel) together with the fractional single contributions to the variance $\sigma_E^2(z)$  (right panel). From the left panel we see that, in $\Lambda$CDM, the standard deviation increases from $0.17\%$ at $z=1$ to $1.4\%$ at $z=0.1$, and then grows  from $9.6\%$ at $z=0.01$ reaching a value of $18\%$ at $z=0.003$. In CDM,  it is about $2$ to $5$ times larger (reaching $97\%$ at $z=0.003$). Comparing our $\sigma_E(z)$ with the distance-modulus dispersion analyzed in  \cite{Ben-Dayan:2013nkf}, we notice that, for $z\gtrsim 0.1$, the dispersion of the distance modulus is at least 3 times bigger than $\sigma_E(z)$. This is because $\sigma_\mu(z)$ contains a lensing contribution that grows with increasing redshift, whereas the lensing term of Eq.~\eqref{eq:E1-eff-final} averages to zero in computing the  sky-averaged $E^{(1)}_\t{eff}(z)$. Meanwhile, at 
low redshift, $z \lesssim 10^{-2}$, while $\sigma_\mu(z)$ is dominated by the   Doppler term $v_{||z}$, $\sigma_E(z)$ is dominated by the RSD term $\pa_r v_{||z}$, which originates from $ E_\t{eff}=\langle \pa_z \log d_\t{A}\rangle$, and hence $\sigma^2_E = (E_\t{eff}^{(0)})^{-2} \overline{\langle (d^{(0)}_\t{A})^{-1}\pa_z d_\t{A}^{(1)}\rangle^2}$, and scales as $1/z$. More in general, as shown in the right panel of Fig.~\ref{fig:fE-sigma-tot}, the RSD auto-term $-\Xi_z \pa_r v_{||z}$ of Eq.~\eqref{eq:E1-eff-final} actually dominates at all redshifts, accounting for $(75\div 99)\%$ of the variance. This is because the spectral coefficient associated with the RSD term, in the limit $\ell \equiv k r_z\ll1$, is
\begin{align}
    C^{(\t{RSD})} = \frac{ \tilde{f}_z}{\Hcal_z r^2_z}\frac{(\ell^2 -2)\sin (\ell)+2\ell \cos (\ell)}{\ell} \simeq \frac{ \tilde{f}_z}{\Hcal_z }\frac{k^2}{3} \, ,  
\end{align}
and this is the only leading coefficient of $\sigma^2_E(z)$ having a $k^2$-enhanced momentum dependence. At low redshift, the second most important contribution comes from the Doppler and local potential group (reaching $\simeq 50\%$ of $\sigma_E^2(z)$ at $z = 0.003$ in $\Lambda\mathrm{CDM}$, partially compensated by a negative cross-term with RSD), whereas all remaining terms (source potentials, line-of-sight integrals, and the observer monopoles $\Psi\o$ and $P\o$) contribute less than $1.5\%$ over the whole range of redshifts considered.

We close this subsection by giving more comments on the overall magnitude of the backreaction in CDM and $\Lambda$CDM, and its evolution in redshift. From Fig.~\ref{fig:fE-tot}, we notice that, in CDM, the fractional correction changes sign at $z\simeq 0.31$ when only the leading terms are kept, and at $z\simeq 0.33$ when all spectral coefficients are included. The former value can be understood analytically, since for the leading terms the redshift dependence factors out of the momentum integral as
\begin{align}
  f_E(z)&\simeq F_{\rm CDM}(z)\int_{k_\t{IR}}^{k_\t{UV}}\frac{\text{d}k}{k}\left(\frac{k}{\mathcal H_0}\right)^2P_\Psi(k, \eta\o)\,,\nex
  \qquad
  F_{\rm CDM}(z)&=\frac{139-137\sqrt{1+z}+z\left(109-4z-44\sqrt{1+z}\right)}
{27(1+z)\left(\sqrt{1+z}-1\right)^2\left(2\sqrt{1+z}-3\right)}\, ,
  \label{eq:FCDM}
\end{align}
where the function $F_{\rm CDM}(z)$ changes sign at $z\simeq0.31$.

\begin{figure}
\centering
{\includegraphics[width=.8\textwidth]{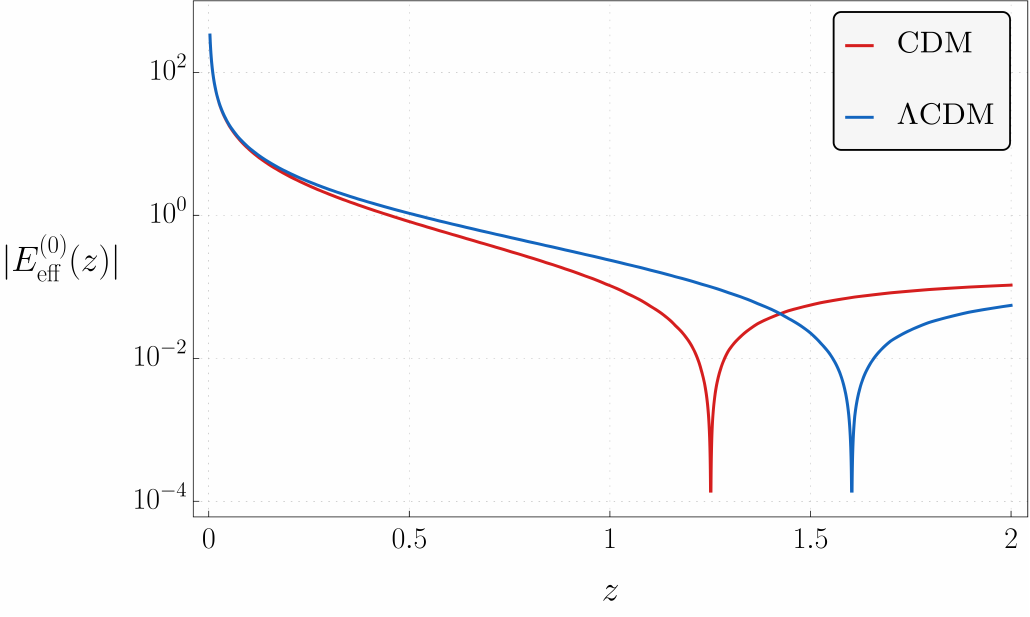}}
\caption{Absolute value of the background area expansion rate in CDM and $\Lambda$CDM. It vanishes at $z\simeq 1.2$ and $z\simeq 1.6$, respectively.}
\label{fig:Eeff-bkg}
\end{figure}

In $\Lambda$CDM, the full fractional correction $f_E(z)$ is reduced w.r.t.~CDM, by a factor of approximately 6 at $z\gtrsim 0.1$ and by up to an order of magnitude at low redshift, $z \lesssim 0.01$. In this regime, where peculiar velocities dominate, this suppression is mainly due to the smaller equality scale, $k_{\rm eq}\propto\Omega_{\rm m0}h^2$. Since the transfer function damps the modes with $k\gtrsim k_{\rm eq}$, which re-entered the horizon during radiation domination, a smaller $k_{\rm eq}$ removes power from the scales that source the velocity field. The late-time decay of the potentials, encoded in $g(\eta)$, further contributes to the suppression. These two effects enter through the momentum integral, as the factorization of Eq.~\eqref{eq:FCDM} still holds for the leading terms in $\Lambda$CDM, with a function $F_{\Lambda\rm CDM}(z)$ that has to be evaluated numerically. Therefore, while $E^{(0)}_{\rm eff}$ is controlled by the balance between the expansion history and the geometry of the past light-cone (see Fig.~\ref{fig:Eeff-bkg}), $f_E$ is in addition sensitive to the growth of perturbations and to the shape of the power spectrum in each model.

\subsection{Impact of backreaction on $H_0$}
In this final subsection, following \cite{Ben-Dayan:2014swa,Fanizza:2021tuh}, we  estimate the error one would make in measuring the Hubble parameter $H_0$ by neglecting  backreaction effects on the area expansion rate, assuming that this observable could be measured. Then, we compare the result with that obtained if one neglects  backreaction effects on the observed luminosity flux.  

\paragraph{Setup.} Let us first relate the area of the screen space given by Eq.~\eqref{eq:I_GLC} to the observed luminosity flux. We have that \cite{Ben-Dayan:2013nkf}
\begin{align}
    A(z)\equiv I(1,z)= \int_\Sigma \t{d}^2 \theta\, \sqrt{|\ga|} = \int \t{d}\Omega \, d^2_\t{A}(z, \hat{\mathbf{n}}) \, , \label{eq:A(z)-dA}
\end{align}
where $d_\t{A}(z, \hat{\mathbf{n}})$ is the angular-diameter distance in the observed direction $ \hat{\mathbf{n}}$. The area is then fixed by the light-cone averaged flux of standard candles at redshift $z$, using
$d_\t{L}=(1+z)^2d_\t{A}$, as follows \cite{Ben-Dayan:2013nkf}
\begin{align}
  A(z)=\frac{4\pi}{(1+z)^4\,\left \langle d_\t{L}^{-2}(z)\right\rangle}\,.
  \label{eq:area-flux}
\end{align}
Since the denominator of $A(z)$ contains the observed flux, $\Phi_\t{L}\propto d^{-2}_\t{L}$,
the area is  directly accessible to observations, and computable once a cosmological solution is given as input. In a flat
FLRW universe, upon writing the background angular distance as $\bar{d}_\t{A}(z)\equiv \mathfrak{D}(z)/H_0$, we have
\begin{align}
  A^{(0)}(z)=4\pi\,\frac{\mathfrak{D}^2(z)}{H^2_0}\qquad , \qquad 
  \mathfrak D(z)=\frac{1}{1+z}\int_0^z\frac{\text{d}y}{\sqrt{\Omega_{\t{m}0}(1+y)^3+1-\Omega_{\t{m}0}}}\,,
  \label{eq:area-A-da}
\end{align}
so that an observer who measures the area $A(z)$ at redshift $z$ and
interprets it within FLRW infers
\begin{equation}
  \hat H_0(z)\equiv\sqrt{\frac{4\pi}{A(z)}}\;\mathfrak D(z)\,, 
  \label{eq:H0-estimator}
\end{equation}
which is a flux-based estimator of $H_0$.
For such an observer, the value of $H_0$ is entirely encoded in the
amplitude of $A$. At low redshifts, Eq.~\eqref{eq:H0-estimator} reduces to reading off the value of $H_0$ from the intercept of the Hubble diagram at fixed deceleration parameter, 
\begin{align}
    \hat{H}_0(z)\simeq \sqrt{\frac{4\pi}{A(z)}}\, z \left ( 1-\frac{3+q_0}{2}z+\mathcal{O}(z^2)\right ) \qquad ,  \qquad q_0\equiv -\frac{\ddot{a}_0}{a_0 H^2_0}=\frac{3}{2}\Omega_{\t{m}0}-1 \, , 
\end{align}
hence the inferred value of $H_0$ follows directly from the area of the screen space. 

On the contrary, since the area expansion rate is the logarithmic derivative of the area, (see Eq.~\eqref{eq:Eeff-int-dA}), it follows that the normalization of the area -- and with it $H_0$ -- drops out. The background quantity
\begin{align}
E^{(0)}_{\rm eff}=\partial_z\log\mathfrak D =-\frac{1}{1+z}\left ( 1-\frac{1}{\Hcal(z)r(z)}\right )
\end{align}
depends only on the shape of the expansion history. Therefore, we are prevented from inferring the value of $H_0$ from  $\mathbf E_{\rm eff}$ alone. The value of $H_0$ that one would infer by neglecting backreaction effects is controlled by the magnitude of the area, \textit{i.e.}~by distance-type observables, as in~\cite{Wojtak:2013gda,Ben-Dayan:2014swa,Fleury:2016fda,Camarena:2018nbr}, and is quantified by the bias of the estimator~\eqref{eq:H0-estimator}.

\paragraph{Bias from backreaction effects: analytical results.}
The bias of the estimator $\hat{H}_0(z)$ is the systematic error associated with $\hat{H}_0(z)$ in the statistical sense, resulting from ignoring backreaction effects on the area of the screen space. It measures the mean  offset  over realizations of the
inhomogeneities, between the Hubble constant inferred by treating the
averaged screen space as an FLRW sphere and the expansion rate $H_0$ of
the background model. 
Since $\hat{H}_0(z)/H_0=\sqrt{A^{(0)}(z)/A(z)}$, following the notation of Eq.~\eqref{eq:Iint-exp}, we define
\begin{align}
F_A(z)\equiv\overline{\log \frac{A(z)}{A^{(0)}(z)}}=\overline{\left\langle\mathcal I^{(2)}(z)\right\rangle}-\frac12\,\overline{\left\langle\mathcal I^{(1)}(z)\right \rangle^2}\, ,  \label{eq:F_A-def}
\end{align}
and the bias as
\begin{align}
b_H(z)\equiv\overline{\log\frac{\hat H_0(z)}{H_0}}=-\frac12\,F_A(z)\,.
  \label{eq:bHdef}
\end{align}
Hereafter, we quantify the bias in the inferred value of $H_0$ in terms of its mean logarithmic shift as defined above, rather than the conventional definition of the bias  $\overline{\hat{H}_0(z)/H_0}-1$. This choice is particularly natural in our framework, since $\hat{H}_0(z)$ is determined by the inverse square root of the screen-space area (see Eq.~\eqref{eq:H0-estimator}), and the area expansion rate is its logarithmic derivative. In particular, the logarithmic shift is directly related to the backreaction correction to the area expansion rate, as we will show below. We stress that the standard  and logarithmic definitions of the bias characterize different statistical properties of $\hat{H}_0(z)$ and, in general, are not equivalent. The former involves the ensemble average of the estimator, whereas the latter involves the ensemble average of its logarithm. We adopt the latter in the remaining of this section, in order to establish a consistent comparison between the two independent approaches considered below.

The above Eq.~\eqref{eq:bHdef} is crucial in connecting the area expansion rate with the inferred
Hubble parameter. Since the ensemble average commutes with the derivative w.r.t.~the
observed redshift, the backreaction on the area expansion rate is exactly the derivative of
$F_A$, and as such it connects to the bias as
\begin{equation}
 \mathbf E_{\rm eff}(z)- E^{(0)}_{\rm eff}(z)=\frac12\,\frac{\text{d}F_A}{\text{d}z}=-\frac{\text{d}b_H}{\text{d}z}\,.
  \label{eq:dbH}
\end{equation}
In other words, the backreaction on the area expansion rate determines how the inferred Hubble constant changes with the redshift at which it is measured. Integrating Eq.~\eqref{eq:dbH} from $z$ up to a reference redshift $z_\t{ref}$ gives
\begin{align}
\Delta_H(z,z_\t{ref})\equiv 
\int_{z}^{z_{\rm ref}}\text{d}y\, \left ( \mathbf E_{\rm eff}(y)- E^{(0)}_{\rm eff}(y) \right)=b_H(z)-b_H(z_\t{ref})\,.
\label{eq:DeltaH}
\end{align}
At the leading second perturbative order, using Eq.~\eqref{eq:bHdef}, we then have
\begin{align}
\Delta_H(z,z_\t{ref})\equiv\overline{\log \frac{\hat{H}_0(z)}{\hat{H}_0(z_\t{ref})}}\, . \label{eq:DeltaH-2}
\end{align}
Since it is a ratio of the estimator $\hat H_0(z)$ evaluated at two different redshifts, $\Delta_H(z,z_\t{ref})$ is fully determined by the difference $\mathbf E_{\rm eff}- E^{(0)}_{\rm eff}$, with no reference to the true value of $H_0$ or to the normalization of the area. Thus, $\Delta_H(z,z_\t{ref})$ quantifies how the backreaction-induced shift in the value of $H_0$ varies with redshift, relative to its value at the reference redshift $z_\t{ref}$.

Let us now  estimate the bias on $H_0$ considering   backreaction effects on the luminosity flux. We will  use the complete second-order expression of the angular-diameter distance $d_\t{A}(z)$ from \cite{Bechaz:2025ojy} including observer terms.

Since the first-order Gaussian perturbations to the angular distance have vanishing
stochastic average, and using
\begin{align}
    \overline{\left \langle \mc{I}^{(2)}(z)\right \rangle} = 2 \, \overline{\left \langle d^{(2)}_\t{A}(z)\right \rangle}+\overline{\left \langle \left(d^{(1)}_\t{A}(z)\right)^2\right \rangle} \qquad , \qquad \overline{\left \langle \mc{I}^{(1)}(z)\right \rangle^2}=4 \, \overline{\left \langle d^{(1)}_\t{A}(z)\right \rangle^2}\, , 
\end{align}
from Eq.~\eqref{eq:F_A-def}  it follows that
\begin{align}
    F_A(z)&= 2\, \overline{\left \langle d^{(2)}_\t{A}(z)\right \rangle} +\overline{\left \langle \left(d^{(1)}_\t{A}(z)\right)^2\right \rangle} -2\, \overline{\left \langle d^{(1)}_\t{A}(z) \right \rangle^2}\, , \label{eq:FA-computed}
\end{align}
where  the second term is the ensemble average of the variance of the perturbations to the angular distance along a given direction in the sky, while the third term is the ensemble average of the variance of the sky-averaged perturbation, thus a monopole contribution. 
From Eq.~\eqref{eq:FA-computed} we then find
\begin{align}
    b_H(z)=-\overline{\left \langle d^{(2)}_\t{A}(z)\right \rangle} -\frac{1}{2}\, \overline{\left \langle \left(d^{(1)}_\t{A}(z)\right)^2\right \rangle} + \overline{\left \langle d^{(1)}_\t{A}(z) \right \rangle^2} \, . \label{eq:bH-dA}
\end{align}
So the next task is to explicitly compute the bias as given in the above equations, using the techniques of the previous section. 

Following \cite{Ben-Dayan:2014swa}, we take from the angular distance the terms with peculiar radial velocities, which are the dominant terms at low redshift (while gravitational potentials and lensing terms are sub-dominant). We have \cite{Bechaz:2025ojy}
\begin{align}
    d^{(1)}_\t{A}(z) &\supset -\Xi_z v_{||z}-\frac{1}{\Hcal_zr_z}v_{||\t{o}} \, , \nex
    d^{(2)}_\t{A}(z)&\supset -\Xi_z\left [v^{(2)}_{||z}+\frac{v_{||z}-v_{||\t{o}}}{\Hcal_z}\pa_r v_{||z}\right]-\frac{1}{\Hcal_z r_z}v^{(2)}_{||\t{o}}-\frac{1}{2}v^2_{||z}+\frac{\Hcal^\pr_z}{2\Hcal^3_zr_z}\left( v_{||z}-v_{||\t{o}}\right)^2\nex
    & \quad +\left ( 1-\frac{2}{\Hcal_zr_z}\right)v_{||\t{o}}v_{||z}+\frac{1}{2}v^2_{||\t{o}}\, . \label{eq:dA-radial}
\end{align}
Since, in taking the light-cone average, the observer term $v_{||\t{o}}$ has no monopole contribution, we find
\begin{align}
    \overline{\left \langle d^{(1)}_\t{A}(z) \right \rangle^2} &=\Xi^2_z \overline{\left \langle v_{||z}\right \rangle_0^2} = \Xi^2_z \frac{\tilde{f}_z^2}{r_z^2} \int \frac{\t{d}k}{k}\, P_\Psi(k,\eta\o) \left [\frac{\ell \cos(\ell)-\sin(\ell)}{\ell} \right]^2\, ,  
\end{align}
where $\ell =kr_z$.
Regarding $\overline{\left \langle \left(d^{(1)}_\t{A}(z)\right)^2\right \rangle}$, we compute
\begin{align}
  \overline{\left \langle v_{||\t{o},z}^2\right \rangle}&= \frac{\tilde{f}^2_{\t{o},z}}{3} \int \frac{\t{d}k}{k} \left [k^2 P_\Psi(k,\eta\o) \right ]\, , \nex
    \overline{\left \langle v_{||\t{o}} v_{||z}\right \rangle}&=\frac{\tilde{f}_\t{o}\tilde{f}_z}{r^2_z}\int \frac{\t{d}k}{k} \, P_\Psi(k,\eta\o)\frac{2\ell \cos(\ell)+(\ell^2-2)\sin(\ell)}{\ell} \, , \label{eq:average-vv2}
\end{align}
hence
\begin{align}
    \overline{\left \langle \left(d^{(1)}_\t{A}(z)\right)^2\right \rangle} &= \frac{2\Xi_z}{\Hcal_zr_z} \overline{\left \langle v_{||\t{o}} v_{||z}\right \rangle} + \Xi^2_z \overline{\left \langle v_{||z}^2\right \rangle}+\frac{1}{\Hcal^2_zr^2_z}\overline{\left \langle v_{||\t{o}}^2\right \rangle}\, . 
\end{align}
Finally, as for the stochastic average of the second-order fluctuations of the angular distance of Eqs.~\eqref{eq:dA-radial}, the terms $v^{(2)}_{||\t{o},z}$ and $v_{||z}\pa_r v_{||z}$ give zero contribution, hence we are left with 
\begin{align}
    \overline{\left \langle d^{(2)}_\t{A}(z)\right \rangle}&= \frac{\Xi_z}{\Hcal_z}\overline{\left \langle v_{||\t{o}}\pa_r v_{||z}\right \rangle} +\frac{1}{2}\left (\frac{\Hcal^\pr_z}{\Hcal^3_zr_z}-1 \right )\overline{\left \langle v^2_{||z}\right \rangle}+\frac{1}{2}\left (\frac{\Hcal^\pr_z}{\Hcal^3_zr_z}+1 \right )\overline{\left \langle v^2_{||\t{o}}\right \rangle}\nex
    & \quad +\left (1-\frac{2}{\Hcal_zr_z} -\frac{\Hcal^\pr_z}{\Hcal^3_zr_z}\right )\overline{\left \langle v_{||\t{o}}v_{||z}\right \rangle}\, , \label{eq:da2-average}
\end{align}
where 
\begin{align}
\overline{\left \langle v_{||\t{o}}\pa_rv_{||z}\right \rangle } =\frac{\tilde{f}_\t{o}\tilde{f}_z}{r^3_z} \int \frac{\t{d}k}{k}\, P_\Psi(k,\eta\o) \frac{\ell(\ell^2-6)\cos (\ell)-3(\ell^2-2)\sin(\ell)}{\ell} \, ,
\end{align}
with the average of $v^2_{||\t{o},z}$ and $v_{||\t{o}}v_{||z}$ being given in Eqs.~\eqref{eq:average-vv2}.

\paragraph{Discussion and comparison between the methods.}
\begin{figure}
\centering
{\includegraphics[width=.8\textwidth]{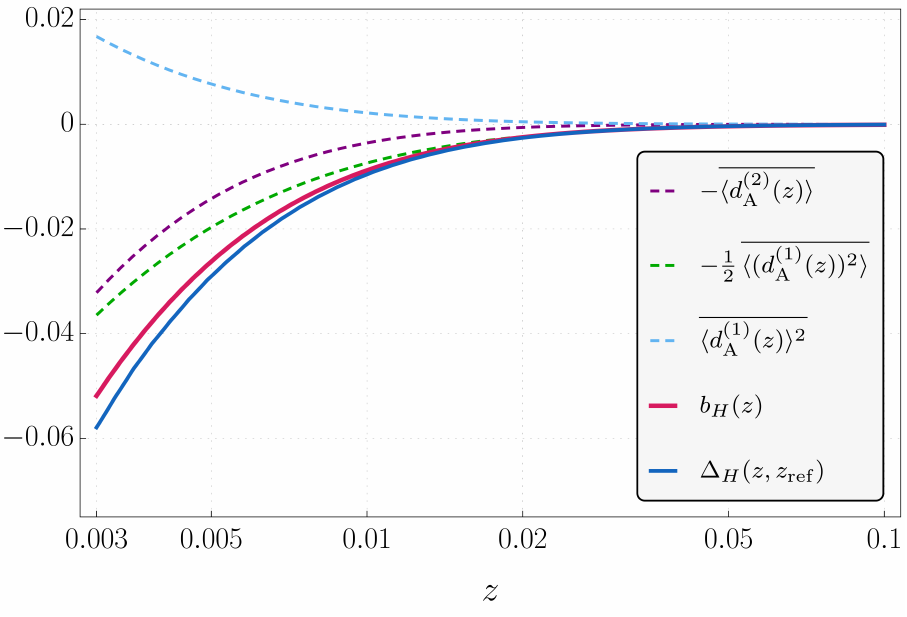}}
\caption{Plots (with logarithmic redshift axis) of the curves $\Delta_H(z,z_\t{ref})$ (setting $z_\t{ref}=2)$, $b_H(z)$ and the three contributions to the latter.}
\label{fig:bias-Eeff}
\end{figure}
Fig.~\ref{fig:bias-Eeff} (thick blue curve) shows the value of $\Delta_H(z, z_\t{ref})$,  as given in Eq.~\eqref{eq:DeltaH}, namely the error associated with the inference of the Hubble parameter $H_0$ we would make by neglecting  backreaction effects on the area expansion rate. Regarding the reference redshift $z_\t{ref}$, we can choose, for example, $z_\t{ref}=2$. We have checked that $\Delta _H(z, z_\t{ref})$ changes
by less than $1 \%$ when $z_{\rm ref}$ is increased further, since the
backreaction on the area expansion rate becomes negligible at high
redshift (see Figs.~\ref{fig:fE-LambdaCDM-kUV}-\ref{fig:fE-sigma-tot}).  
From Fig.~\ref{fig:bias-Eeff}, we see that neglecting the backreaction effects on the evolution of the celestial sphere  leads to an overestimate of its area at low redshift relative to its corresponding FLRW prediction  and,  consequently, to an underestimate of the inferred value of $H_0$ relative to that obtained at a fixed reference redshift (\textit{i.e.}~a negative bias).

At redshift $z\simeq 0.01$, this effect amounts to a correction of approximately $0.9\%$  in the inferred value of $H_0$, giving a bias on $H_0$ of $\Delta H_0 \simeq 0.62 \, \t{km}\, \t{Mpc}^{-1}\, \t{s}^{-1}$. The bias then grows up to about $5\%$ at redshift $z\simeq 0.003$, which almost lies in a regime where non-perturbative effects become important. Let us stress, however, that the goal of the present work is not to quote a precise numerical value for the bias at a given redshift, for which finite-sampling effects would be required. It is rather to track the scaling of the bias with the redshift, and show that backreaction effects are non-negligible in the connection between the area expansion rate of the Universe and the inference of $H_0$.

In Fig.~\ref{fig:bias-Eeff} we also report the numerical evaluation of the bias $b_H(z)$, given  in Eq.~\eqref{eq:bH-dA}, that we would have by neglecting  backreaction effects on the luminosity flux. The thick red line shows the total bias $b_H(z)$, while the dashed curves represent its three different terms provided in Eq.~\eqref{eq:bH-dA}. From the plot, we notice that the total bias receives comparable contributions from the dispersion term
$- \overline{\langle  (d^{(1)}_\t{A})^2\rangle}/2$ and from the mean second-order correction $-\overline{\langle d^{(2)}_\t{A}}\rangle$,
partially compensated by the monopole term $\overline{\langle d^{(1)}_\t{A}\rangle^2}$. Thus, the second-order term is not negligible, and at very low redshifts it is almost entirely sourced by the contribution containing $\overline{\langle v_{||\t{o
}}\partial_r v_{||z}\rangle }$, as in Eq.~\eqref{eq:da2-average}.

By comparing the red and blue curves of Fig.~\ref{fig:bias-Eeff}, the two estimates of the bias on $H_0$ agree within $10\%$ for $z\lesssim 0.02$ ($3\%$ at $z=0.023$), and within
$1\%$ at $z=0.05$. At higher redshifts ($0.05 \lesssim z \lesssim 0.15$), the two estimates agree within an error of approximately $(20 \div 40)\%$, because in
Eq.~\eqref{eq:dA-radial} we have only retained  the radial-velocity terms, which dominate only at low redshift, and thus this approximation becomes less accurate as $z$ increases.

In summary, the good agreement between the blue and red curves of Fig.~\ref{fig:bias-Eeff}  provides a non-trivial consistency check of the procedure adopted to estimate the bias on the inference of $H_0$ from backreaction effects on the area expansion rate. 

As highlighted above, our results  further shows the potential relevance of backreaction  effects for late-time cosmological dynamics and the correct interpretation of  LSS observations. 
On the other hand, our approach is not valid for redshift values $z \lesssim 10^{-3}$ because the backreaction effect would become non-perturbative (see Eq.~\eqref{eq:zNL}). Addressing this would require grounding on non-perturbative approaches, such as the one discussed in \cite{Carfora:2024cps,Carfora:2025vjj}, and is thus left for future research.

\section{Summary and Conclusions}
\label{sec:conclusions}
In this paper, we have studied backreaction effects of cosmological inhomogeneities on the area expansion rate $E_\t{eff}(z)$, defined through an effective scale factor given by the area of the celestial two-sphere at constant observed redshift averaged over  the past light-cone of the observer.

Since light signals propagate along the past light-cone of an observer, and are labeled by
the redshift they measure, a physically motivated  averaging procedure relies on foliating the space-time in terms of null cones and constant-redshift surfaces, rather than constant-time spacelike hypersurfaces \cite{Gasperini:2011us,Buchert:2022zaa}. This has been achieved using the Geodesic Light-Cone (GLC) gauge, where the light-cone and the angles on the 2-sphere are fixed to be the background ones. In this gauge we have derived  exact, non-perturbative equations for the dynamical evolution of the observed celestial sphere. We found that its area is directly related to the angular distance-redshift relation through $E_\t{eff}(z)=\langle \pa_z \log [d_\t{A}(z)]\rangle$. Therefore, our results are closely connected to previous studies of backreaction effects on the luminosity flux \cite{Ben-Dayan:2012uam,Ben-Dayan:2013nkf,Ben-Dayan:2014swa}. However, the present approach provides additional information: rather than focusing only on the correction to a distance-type observable, it describes the dynamical evolution of the celestial sphere through the effective area expansion rate $E_\t{eff}(z)$. This allows us to characterize how backreaction effects evolve along the observed past light-cone, providing an effective dynamical description of the impact of inhomogeneities on the time-evolution of the distance-redshift relation.

Then, with the light-cone perturbation theory developed in \cite{Fanizza:2020xtv,Fanizza:2023ixk,Bechaz:2025ojy}, we have computed  first- and second-order relativistic effects on $E_\t{eff}$ in terms of the gravitational Bardeen potentials. The result includes all source, path and observer contributions, and the
residual gauge freedom around the observer's world-line is fixed so that the angles coincide with the observed
ones. As a non-trivial consistency check, the terms depending on the source velocity potential cancel
out in the light-cone average.

For a Gaussian stochastic background of primordial fluctuations, the
first-order correction averages to zero and the backreaction only arises as a  second-order perturbative effect. We have thus decomposed the expansion rate averaged over the observed past light-cone in terms of  spectral coefficients, which encode the redshift and momentum dependence of the ensemble averages of the fluctuations contributing to this observable. We have found that backreaction is free of infrared and ultraviolet divergences, and its dependence on the ultraviolet cutoff
is essentially negligible, as shown in Figs.~\ref{fig:fE-CDM-kUV} and \ref{fig:fE-LambdaCDM-kUV}, and in line with the luminosity flux \cite{Ben-Dayan:2012uam,Ben-Dayan:2013nkf}. This outcome supports  the
expectation that well-defined light-cone observables have an ultraviolet-safe
spectral decomposition. 

The fractional correction $f_E(z)$ of the area expansion rate relative to its background is negative at low redshifts, and grows in magnitude towards the observer's position, see Fig.~\ref{fig:fE-tot}. In $\Lambda$CDM, it reaches approximately $-7 \%$ at $z \simeq 3 \cdot 10^{-3}$. It then decays rapidly and changes sign at  $z\simeq 0.54$ ($z\simeq 0.33$ in CDM). Beyond that, in $\Lambda$CDM it stays at the level of $\lesssim 10^{-4}$. The overall effect of the backreaction is suppressed in $\Lambda$CDM w.r.t.~CDM, by a factor of about six at high redshift and up to an order of magnitude at low redshift,
because of the late-time decay of the gravitational potentials. The
$k^2$-enhanced coefficients capture the overall trend, as shown in Fig.~\ref{fig:fE-tot}. However, in $\Lambda$CDM they differ from
the full result by up to a factor five at low redshift, where
projection and line-of-sight terms that are sub-leading in momentum space become
important. Furthermore, the dispersion $\sigma_E(z)$ of the sky-averaged $E_\t{eff}(z)$ is dominated by the redshift-space distortion term, which accounts for $(75\div99)\%$ of $\sigma_E^2(z)$. The dispersion scales roughly as $1/z$ at low redshift and exceeds the mean fractional correction. In $\Lambda$CDM, it reaches $\simeq 18\%$ at $z = 0.003$, see Fig.~\ref{fig:fE-sigma-tot}.

Finally, we have discussed the impact that backreaction effects on the expansion rate can have on measurements of the Hubble parameter $H_0$. Since
$E_\t{eff}$ only depends on the shape of the expansion history, $H_0$ cannot be
inferred from the area expansion rate alone, but only from the normalization of the area. The backreaction of cosmological inhomogeneities and anisotropies on
$E_\t{eff}$ nevertheless determines the redshift dependence of the inferred value of $H_0$, once this normalization is fixed at a reference redshift. From Fig.~\ref{fig:bias-Eeff}, we have found that neglecting the backreaction leads to an overestimate of the area of the celestial sphere and, consequently, to an underestimate of $H_0$ by approximately $1\%$ at $z\simeq 0.01$ and $(3 \div 5) \%$ at $z= 0.003$. 
An independent estimate based on the angular-diameter distance and the corresponding observed flux (see also \cite{Ben-Dayan:2014swa}) up to second order yields consistent results  with a difference of up to  $10 \%$ for $z \lesssim 5 \cdot 10^{-2}$. These findings confirm  backreaction  as a potentially relevant systematic effect (with a definite sign at late times) on the inference of $H_0$ \cite{Fanizza:2021tuh},  which will need to be  included in accurate predictions for cosmological observables, as observational data approach percent-level precision.

An extension of the current work will be to account for the finite number and actual spatial and redshift distribution of the observed sources. Indeed, the present results describe the idealized limit of an infinitely dense sampling of the celestial sphere, whereas realistic observational measurements are based on discrete source populations, and thus subject to additional statistical effects. Incorporating such effects will be important to establish the impact of backreaction on more realistic estimates of cosmological parameters.

This issue becomes significantly relevant in light of the increasing precision of current and forthcoming cosmological observations.
In particular, the recent DESI DR2 BAO measurements provide increasingly stringent constraints on the distance-redshift relation and the expansion history of the Universe \cite{DESI2025DR2II}. Since the effective area expansion rate studied in this manuscript encodes the redshift evolution of the angularly averaged distance observable, our formalism offers a complementary theoretical framework for investigating the impact of cosmological inhomogeneities on the interpretation of such measurements. In the spirit of \cite{Cadoni:2026cyh}, a natural direction for future work is therefore to explore how the backreaction corrections derived here can be incorporated into the analysis of BAO and other distance indicators, such as Type Ia supernovae, and whether they can contribute to the systematic uncertainties in the reconstruction of the late-time expansion history and the inference of $H_0$. Other possible developments of the present work include the explicit evaluation of the area acceleration law, and  a comparison with non-perturbative approaches \cite{Carfora:2024cps,Carfora:2025vjj}, which may be necessary to describe the very-low-redshift regime where perturbation theory eventually breaks down. Moreover, since our general formalism allows for $\Psi\neq\Phi$,
the  analysis carried out in this manuscript can be extended to models with anisotropic stress beyond  General Relativity.

\section*{Acknowledgements}
We are grateful to Matheus R. Medeiros Silva for several discussions and comments during the initial stage of this work. PB is also grateful to Yoann Launay for useful discussions about the light-cone averaging. PB and GM are supported in part by the Istituto Nazionale di Fisica Nucleare (INFN) through the Commissione Scientifica Nazionale 4 (CSN4),  under the Iniziativa Specifica (IS) Theoretical Astroparticle Physics (TAsP) and the IS Quantum Fields in Gravity, Cosmology and Black Holes (FLAG). 
The research of FF is supported by a research grant (VIL60819) from VILLUM FONDEN. The Center of Gravity is a Center of Excellence funded by the Danish National Research Foundation under grant No.~184. This project has received funding from the European Union's Horizon 2020 research and innovation programme under the Marie Sklodowska-Curie grant agreement No.~101299389 and No.~101131233. This work is supported by Simons Foundation International \cite{sfi} and the Simons Foundation \cite{sf} through Simons Foundation grant SFI-MPS-BH-00012593-11. FF is grateful to Perimeter Institute for Theoretical Physics and Harvard University for their hospitality during the completion of this work. Research at Perimeter Institute is supported in part by the Government of Canada through the Department of Innovation, Science and Economic Development Canada and by the Province of Ontario through the Ministry of Colleges and Universities. \\

$\!\!\!\!\!\!\!\!\!\!\!\!\!${\bf AI disclosure.} We used ChatGPT 6.2 and Claude Opus 5.5 for assistance with code generation and some analytical calculations. We cross-checked and validated all contributions by AI and take full responsibility for the entire content of the paper.

\appendix

\section{Full Second-Order Kernel of the Area Expansion Rate}
\label{app:E2full}
In what follows, we report the complete expression of the second-order kernel $\mc{K}^{(2)}(z)$, obtained by replacing the light-cone gauge-invariant variables of Eqs.~\eqref{eq:gauge-inv-quantities-1st-order}-\eqref{eq:glc-gauge-inv-2nd-order} and the gauge modes of Eqs.~\eqref{eq:gauge-modes-NG-1st}-\eqref{eq:gauge-modes-NG-2nd} into the compact formula \eqref{eq:K2-def}. For brevity of notation, we define the  first-order orthogonal velocity and the second-order peculiar velocity
as 
\cite{Marozzi:2014kua}
\begin{align}
    v_{a\perp \alpha} &\equiv \pa_a P_\alpha \, , \nex
    v^{(2)}_{||\alpha} &\equiv \Psi_\alpha v_{|| \alpha} +\frac{1}{2a(\eta_\alpha)}\int_{\eta_{\t{in}}}^{\eta_\alpha} \t{d}\eta \,  a(\eta) \pa_r \big [2\Phi^{(2)}-\Phi^2 + (\pa_r P)^2 + \bar{\ga}^{ab}\pa_a P \pa_b P \big ]
\end{align}
for $\alpha = \t{o}, z$, as well as the auxiliary variables
\begin{align}
    \Delta_\U &\equiv \U_\t{o}^{(1)}-\U_z^{(1)} = \Phi_\t{o}-\Phi_z+v_{||\t{o}}-v_{||z}-\Hcal \o P\o -\int_{\eta_z}^{\eta_\t{o}}\t{d}\eta \, \pa_\eta \left ( \Psi + \Phi\right) \, , \nex
    W_z&\equiv \pa_w \xi^w_{(1)z}=-\int_{\eta_z}^{\eta_\t{o}}\t{d}\eta\,  \pa_\eta \left ( \Psi + \Phi \right) +\Psi\o- \Psi_z +\Phi\o - \Phi_z + v_{||\t{o}}\, . 
\end{align}
We will also need
\begin{align}
    \pa_r W_z &= \pa^2_w \xi^w_{(1)z} = -\int_{\eta_z}^{\eta_\t{o}}\t{d}\eta\, \pa^2_\eta \left ( \Psi + \Phi \right) +\left[\pa_\eta \left (\Psi + \Phi \right)\right]^\t{o}_z + \left[\pa_r \left (\Psi + \Phi \right)\right]^\t{o}_z+\pa_r v_{||\t{o}}  \, , \nex
    \U^{(2)}\o &=-\Psi^{(2)}\o -\frac{\Hcal\o}{2a\o} \int_{\eta_\t{in}}^{\eta_\t{o}}\t{d}\eta \, a\left (2\Phi^{(2)}-\Phi^2 +v^2_{||} \right ) +\frac{\Hcal\o}{2a\o}v_{||\t{o}}\int_{\eta_\t{in}}^{\eta_\t{o}}\t{d}\eta \, av_{||} \nex
    & \quad + \Hcal\o P\o \left ( \Psi\o + \Phi \o\right) + \Hcal \o P\o v_{||\t{o}} -\frac{1}{2}v^2_{||\t{o}} + P\o \pa_\eta \Psi \o +\frac{\Hcal^\pr\o}{2}P\o^2 -\frac{1}{2}\Psi^2\o \, . 
\end{align}
With this proviso, the second-order kernel has the expression 
\begin{align}
   a_z\mc{K}^{(2)}(z)&= \frac{1}{r_z}\left ( \Phi_z v_{||z}-\frac{1}{2}\Phi^2_z-\Phi_z \Psi_z \right) -\left (1-\frac{2}{\Hcal_zr_z} \right )\Phi_z \pa_r v_{||z}-\Phi_z \pa_r \Psi_z+\frac{1}{\Hcal_zr_z}\Phi_z \pa_\eta \Psi_z \nex
   & \quad -\frac{1}{r^2_z}\left (v_{||\t{o}}-\int_{\eta_z}^{\eta_\t{o}}\t{d}\eta\, \left ( \Psi + \Phi\right) \right )\left (\Phi_z +3 \Psi_z \right )-\frac{\Hcal^2_z r_z-\Hcal_z+\Hcal^\pr_zr_z}{2\Hcal^2_z r^2_z}\Psi^2_z \nex
   & \quad +\frac{1}{\Hcal_zr_z}\left ( \frac{2\Hcal^2_z-\Hcal^\pr_z}{\Hcal_z}\Phi_z + \frac{2\Hcal_zr_z-1}{r_z}\Psi_z\right )\Delta_\U+ \left ( \Hcal_z v_{||z}+\frac{1}{\Hcal_zr_z}\pa_r v_{||z}\right )\Psi_z\nex
   & \quad +\left ( \frac{1}{\Hcal_zr_z}\pa_\eta \Psi_z -\pa_r \Psi_z\right ) \Psi_z+\frac{\Hcal^\pr_zr_z-\Hcal_z}{\Hcal^2_zr^2_z} \Psi_z W_z-\left (\Hcal_z \Xi_z+\frac{\Hcal_z-\Hcal^\pr_zr_z}{2\Hcal^2_zr^2_z} \right )v^2_{||z}\nex
   & \quad-\Xi_z\pa_r v_{||z} \left (v_{||z}+\frac{1}{\Hcal_z} \pa_r v_{||z}\right )+ \frac{1}{\Hcal_zr_z}v_{||z}\left [\left ( 1-2\Hcal_zr_z\right)\pa_r \Psi_z+\pa_\eta \Psi_z \right ]\nex 
   & \quad +\frac{1}{r^2_z}v_{||z}\bigg [\left ( 2\Hcal_z r_z -1\right)\left (P\o-\int_{\eta_z}^{\eta_\t{o}}\t{d}\eta \, \left ( \Psi + \Phi\right ) \right) \nex
   & \quad +\frac{\Hcal_z-\Hcal^\pr_zr_z}{\Hcal^2_z}W_z-\frac{1}{2}\int_{\eta_z}^{\eta_\t{o}}\t{d}\eta \, D^2\left ( \Psi + \Phi\right )\bigg ]\nex
   & \quad -\frac{\Hcal^3_zr^2_z-3\Hcal^2_zr_z +\Hcal_z +\Hcal^\pr_zr_z}{\Hcal^2_zr^2_z}\Delta_\U v_{||z} +\frac{1}{\Hcal_z}\pa_r v_{||z}\bigg [\frac{2-\Hcal_zr_z}{\Hcal_zr_z}\pa_\eta \Psi_z-\pa_r \Psi_z \nex
   & \quad +\frac{\Hcal^3_zr_z+\Hcal^2_z -\Hcal^\pr_z}{\Hcal_zr_z}\left (P\o-\int_{\eta_z}^{\eta_\t{o}}\t{d}\eta \, \left ( \Psi + \Phi\right ) \right )\nex
   & \quad -\frac{1}{2r^2_z}\int_{\eta_z}^{\eta_\t{o}}\t{d}\eta \, D^2\left ( \Psi + \Phi\right )+\frac{2\Hcal^2_z + \Hcal^\pr_z \Hcal_z r_z -3 \Hcal^\pr_z}{\Hcal^2_zr_z}\Delta_\U\bigg ]\nex
   & \quad + \Xi_z \pa^2_r v_{||z}\left (P\o -\int_{\eta_z}^{\eta_\t{o}}\t{d}\eta \, \left ( \Psi + \Phi\right )+\frac{1}{\Hcal_z}\Delta_\U\right )\nex
   & \quad +\frac{1}{r_z}\left (P\o -\int_{\eta_z}^{\eta_\t{o}}\t{d}\eta \, \left ( \Psi + \Phi\right )\right )\left [\left (\Xi_z +\frac{\Hcal^\pr_z}{\Hcal^2_z} \right )\pa_r \Psi_z -\pa_r \Phi_z\right ]-\frac{1}{\Hcal_z}\pa_\eta \Psi_z \pa_r \Psi_z\nex
   & \quad -\Delta_\U \left (\pa_r \Phi_z+\frac{2\Hcal^2_zr_z-\Hcal_z -\Hcal^\pr_zr_z}{\Hcal^2_zr_z} \right )+\frac{1}{\Hcal_z}\Delta_\U \left (\pa^2_r \Psi_z-\Xi_z \pa^2_r \Phi_z \right )\nex
   & \quad + \left (P\o -\int_{\eta_z}^{\eta_\t{o}}\t{d}\eta \, \left ( \Psi + \Phi\right ) \right )\left (\pa^2_r \Psi_z-\frac{1}{\Hcal_z r^2_z}\pa_\eta \Phi_z-\frac{1}{\Hcal_zr_z}\pa_\eta \pa_r \Psi_z \right )\nex
   & \quad +\frac{1}{\Hcal_zr_z}\Delta_\U \left (\pa_\eta \Phi_z+3\frac{\Hcal^2_z-\Hcal^\pr_z}{\Hcal^2_z} \pa_\eta \Psi_z+\frac{1}{\Hcal_z}\pa^2_\eta \Psi_z-\frac{1+\Hcal_zr_z}{\Hcal_z}\pa_\eta \pa_r \Psi_z\right )\nex
   & \quad +\frac{1}{\Hcal^2_zr_z}\left (\pa_\eta \Psi_z \right )^2-\frac{1}{2\Hcal_zr^2_z}\pa_\eta \Psi_z \int_{\eta_z}^{\eta_\t{o}}\t{d}\eta\, D^2 \left ( \Psi + \Phi \right)\nex
   & \quad +\frac{1}{r^2_z}\left (P\o-\int_{\eta_z}^{\eta_\t{o}}\t{d}\eta\,  \left ( \Psi + \Phi \right) \right )\left ( \frac{\Hcal^\pr_zr_z-\Hcal_z}{\Hcal^2_z}\pa_r W_z - W_z\right )\nex
   & \quad +\frac{1}{\Hcal^2_zr^2_z}\Delta_\U \left [\left (2\Hcal^2_z \Xi_z + \Hcal^\pr_z \right)\left (P\o-\int_{\eta_z}^{\eta_\t{o}}\t{d}\eta\,  \left ( \Psi + \Phi \right) \right )+\left (\Hcal_z - \Hcal^\pr_zr_z \right )W_z \right ]\nex
   & \quad +\frac{\Hcal^\pr_zr_z-\Hcal_z}{\Hcal^2_zr^2_z}W^2_z -\frac{1}{\Hcal_zr^2_z}\left (\Psi\o +\Hcal \o P\o \right )\bigg (\frac{\Hcal^\pr_z r_z-\Hcal_z}{r_z\Hcal_z}\int_{\eta_z}^{\eta_\t{o}}\t{d}\eta\, \frac{\eta-\eta_z}{\eta_\t{o}-\eta}D^2 \left (\Psi + \Phi \right ) \nex
   & \quad -\Hcal_z \Xi_z \int_{\eta_z}^{\eta_\t{o}}\t{d}\eta\,  D^2\left ( \Psi + \Phi \right)\bigg )-\frac{1}{r^3_z}\left (P\o -\int_{\eta_z}^{\eta_\t{o}}\t{d}\eta\,  \left ( \Psi + \Phi \right)\right )^2\nex
   & \quad +\frac{1}{2\Hcal_zr^2_z}\Delta_\U \left [D^2 \left (\Psi_z + \Phi_z \right )+\frac{\Hcal^\pr_zr_z-2\Hcal_z}{\Hcal_zr_z}\int_{\eta_z}^{\eta_\t{o}}\t{d}\eta\,  D^2\left ( \Psi + \Phi \right)\right ]\nex
   & \quad +\frac{3r_z \left ( \Hcal^3_z+\left(\Hcal^\pr_z\right)^2r_z -\Hcal^\pr_z\Hcal^2_zr_z\right )-2\Hcal^2_z + \Hcal^\pr_z \Hcal_zr_z-\Hcal^{\pr\pr}_z \Hcal_zr^2_z}{2\Hcal^4_zr^3_z}\Delta_\U^2\nex
   & \quad +\frac{\Hcal_z-\Hcal^\pr_zr_z}{\Hcal^2_zr_z^2}\U^{(2)}\o -\left (\Hcal_z \Xi_z +\frac{\Hcal_z - \Hcal^\pr_zr_z}{\Hcal^2_zr^2_z} \right )\left (v^{(2)}_{||z}-\Psi_z v_{||z} \right )\nex
   & \quad -\Xi_z \left  (\pa_r  v^{(2)}_{||z} - \Psi_z v_{||z}-v_{||z}\pa_r \Psi_z\right )+\frac{1}{2r^2_z}\bigg [\frac{1}{a\o}\int_{\eta_\t{in}}^{\eta_\t{o}}\t{d}\eta\, a \left (2\Phi^{(2)}-\Phi^2 + v^2_{||} \right )\nex
   & \quad +2 P\o \Psi\o + \Hcal\o P\o^2-\int_{\eta_z}^{\eta_\t{o}}\t{d}\eta \, \bigg (2\left ( \Psi^{(2)}+\Phi^{(2)}\right)-\Phi^2 + 2 \Psi \Phi + 3 \Psi^2\nex
   & \quad +2\left (\Psi + \Phi \right ) W(\eta) +\frac{q^{ab}}{r^2}\left (\int_{\eta_z}^{\eta_\t{o}}\t{d}\eta^\pr \, D_a \left (\Psi + \Phi \right ) \right)\left (\int_{\eta_z}^{\eta_\t{o}}\t{d}\eta^{\pr\pr} \, D_b \left (\Psi + \Phi \right ) \right)\bigg)\bigg ]\nex
   & \quad +\frac{\Hcal^\pr_z r_z -\Hcal_z}{2\Hcal_z^2r^2_z}\bigg [\int_{\eta_z}^{\eta_\t{o}}\t{d}\eta \, \pa_\eta \bigg (2\left ( \Psi^{(2)}+\Phi^{(2)}\right)-\Phi^2 + 2 \Psi \Phi + 3 \Psi^2+2\left (\Psi + \Phi \right ) W(\eta)\nex
   & \quad +\frac{q^{ab}}{r^2}\left (\int_{\eta}^{\eta_\t{o}}\t{d}\eta^\pr \, D_a \left (\Psi + \Phi \right ) \right)\left (\int_{\eta}^{\eta_\t{o}}\t{d}\eta^{\pr\pr} \, D_b \left (\Psi + \Phi \right ) \right)\bigg) - 2\left [\Psi^{(2)} - \Phi^{(2)} \right]^\t{o}_z\nex
   & \quad - \Phi\o^2-5 \Psi\o^2 -6 \Psi\o \Phi\o -2\left ( \Psi\o + \Phi \o \right) v_{||\t{o}}- \Phi^2_z + 2 \Psi_z \Phi_z + 3 \Psi^2_z + 2 \left (\Psi_z + \Phi_z\right )W_z\nex
   & \quad+ \frac{q^{ab}}{r^2}\left (\int_{\eta_z}^{\eta_\t{o}}\t{d}\eta^\pr \, D_a \left (\Psi + \Phi \right ) \right)\left (\int_{\eta_z}^{\eta_\t{o}}\t{d}\eta^{\pr\pr} \, D_b \left (\Psi + \Phi \right ) \right) \bigg ]+\frac{1}{r_z}\left ( \Phi^{(2)}_z+\frac{1}{\Hcal_z}\pa_\eta \Psi^{(2)}_z\right )\nex
    & \quad +\frac{\Hcal^2_zr_z+\Hcal_z-\Hcal^\pr_zr_z}{\Hcal^2_zr^2_z}\Psi^{(2)}_z-\pa_r \Psi^{(2)}_z +\frac{2\Hcal^3_zr^2_z -6 \Hcal^2_zr_z +5\Hcal_z-\Hcal^\pr_zr_z}{2\Hcal^2_zr^4_z}q^{ab}v_{a\perp z}v_{b\perp z}\nex
    & \quad +\frac{\Hcal_z - \Hcal^\pr_zr_z}{2\Hcal^2_zr^4_z}q^{ab}\left (\int_{\eta_z}^{\eta_\t{o}}\t{d}\eta\, D_a\left ( \Psi + \Phi \right) \right )\left (\int_{\eta_z}^{\eta_\t{o}}\t{d}\eta^\pr\, D_b\left ( \Psi + \Phi \right) \right )\nex
    & \quad -\frac{\Hcal^3_zr^2_z -3\Hcal^2_zr_z+3\Hcal_z -\Hcal^\pr_zr_z}{\Hcal^2_zr^4_z}q^{ab}v_{a\perp z}\int_{\eta_z}^{\eta_\t{o}}\t{d}\eta\, D_b \left ( \Psi + \Phi\right)\nex
    & \quad +\frac{\Hcal_zr_z-1}{\Hcal_zr^3_z}q^{ab }\bigg [2v_{a\perp z}\pa_r v_{b\perp z}+\pa_r v_{a\perp z}\int_{\eta_z}^{\eta_\t{o}}\t{d}\eta\, D_b \left ( \Psi + \Phi\right) + v_{a\perp z}D_b \Psi_z \nex
    & \quad +D_a W_z \int_{\eta_z}^{\eta_\t{o}}\t{d}\eta\, D_b \left ( \Psi + \Phi \right)\bigg ]+\frac{1}{2r^2_z}q^{ab}D_a \Phi_z\int_{\eta_z}^{\eta_\t{o}}\t{d}\eta\, D_b \left ( \Psi + \Phi \right)\nex
    & \quad +\frac{3\Hcal_zr_z-2}{2\Hcal_zr^3_z}q^{ab}D_a \Psi_z \int_{\eta_z}^{\eta_\t{o}}\t{d}\eta\, D_b \left ( \Psi + \Phi \right)\, . \label{eq:K2-expanded}
\end{align}

\section{Leading Spectral Coefficients}
\label{app:Ci-leading}
In this appendix, we report the list of the leading spectral coefficients, namely those whose momentum dependence scales with $k^2$, as explained in Subsec.~\ref{subsec:spectral-coeff}. In Table~\ref{tab:leadingk2}, each coefficient is reported together with the analytical term from which it originates. The table is intended to  characterize the dominant momentum dependence of the leading coefficients and their analytical structure, rather than to provide an exhaustive decomposition of the second-order area expansion rate. Although sub-leading contributions are retained in the full numerical evaluation and become increasingly relevant at low redshift, as discussed in Subsec.~\ref{subsec:numerics-CDM-LCDM}, listing all their  spectral coefficients would unnecessarily lengthen the  appendix without adding substantial additional physical insight.

For brevity of notation, we will use the following  definitions:
\begin{align}
    G&\equiv \frac{g(\eta_z)}{g(\eta\o)}\, , \nex
    A_v &\equiv \frac{27 \Omega^2_{\t{m},z}\Hcal^2_zr^2_z-30\Omega_{\t{m},z}\Hcal^2_zr^2_z-6\Omega_{\t{m},z}\Hcal_zr_z-12\Hcal^2_zr^2_z+20\Hcal_zr_z-8}{8 \Hcal^3_zr^3_z} \, , \nex
    A_{\Delta^2} &\equiv \frac{27 \Omega^2_{\t{m},z}\Hcal^2_zr^2_z-12\Omega_{\t{m},z}\Hcal^2_zr^2_z-6\Omega_{\t{m},z}\Hcal_zr_z-8\Hcal^2_zr^2_z+16\Hcal_zr_z-8}{8 \Hcal^3_zr^3_z}\, , \nex
    \mathcal{B}(\eta)&\equiv \frac{1}{3}B_3(\eta)+B_4(\eta) \qquad , \qquad 
    I_{\mc{B}, \t{o}} \equiv \int_{\eta_\t{in}}^{\eta\o} \t{d}\eta\, a(\eta) \mc{B}(\eta)\, , \nex
    I_{v ,\t{o}} &\equiv \frac{1}{3}\int_{\eta_\t{in}}^{\eta\o} \t{d}\eta\, a(\eta) \tilde{f}^2(\eta)\, .
\end{align}
Moreover, a \quotes{prime} indicates the time  derivative $\pa_\eta$ and $\Omega_{\t{m},z}\equiv \Omega_\t{m}(z)$, which originates from using the Friedmann equation  $\Hcal^\pr = \Hcal^2 \left (1-\frac{3}{2}\Omega_\t{m}(z)\right)$. The results in Table~\ref{tab:leadingk2} are valid for the $\Lambda$CDM model, and can be specialized to the CDM one by replacing $G\to 1$, $\tilde{f}\to f$ as defined in Eq.~\eqref{eq:f-def}, $\Omega_{\t{m},z}\to 1$, and by setting $\pa_\eta \Psi\equiv0$ on the last line of the table.
\begin{table}[htbp]
\centering
\renewcommand{\arraystretch}{1.45}

\begin{tabular}{
  @{}>{\centering\arraybackslash}m{0.62\textwidth}
  >{\centering\arraybackslash}m{0.34\textwidth}@{}
}
\toprule
\textbf{Leading Term} & \textbf{Spectral Coefficient} \\
\midrule
$\begin{gathered}
-\frac{\Hcal_zr_z -2}{\Hcal^2_zr_z}\Phi_z \pa_rv_{||z}+\frac{\Hcal_zr_z-1}{\Hcal^3_zr_z}\Psi_z\pa^2_r\Phi_z
-\frac{\Psi_z\pa^2_r\Psi_z}{\Hcal^2_z}
\\[6pt]
+\frac{3\Omega_{\t{m},z}\Hcal_zr_z-9\Omega_{\t{m},z}
-2\Hcal_zr_z+4}{\Hcal^2_zr_z}\Psi_z \pa_rv_{||z}
\end{gathered}$
&
$\begin{gathered}
\frac{G}{\Hcal^2_zr_z}
\bigg[
\frac{G}{\Hcal_z}
-\frac{1}{2}\left(3\Omega_{\t{m},z}\Hcal_zr_z
\right.\\[6pt]
\left.-9\Omega_{\t{m},z}-4\Hcal_zr_z+8
\right)\bigg]\frac{k^2}{3}
\end{gathered}$ \\
\midrule
$-\frac{(\Psi_z +v_{||z})D^2 (\Psi_z+\Phi_z)}{2\Hcal^2_zr^2_z}$ & $\frac{2Gk^2}{3\Hcal^2_z}\left (G +\frac{\tilde{f}_z}{r_z}\right)$\\
\midrule
$A_v v^2_{||z}+\frac{\pa_r\Phi_z v_{||z}}{\Hcal_z}+\frac{3\Omega_{\t{m},z}-2}{2\Hcal_z}\pa_r\Psi_z v_{||z}$ & $\tilde{f}_z\left ( A_v \tilde{f}_z +\frac{3\Omega_{\t{m},z}}{2\Hcal_z}G\right)\frac{k^2}{3}$\\
\midrule
$\frac{3\Omega_{\t{m},z}\Hcal_zr_z-4\Hcal_zr_z+4}{4\Hcal^2_zr^3_z}v_{||z}\int_{\eta_z}^{\eta\o}\t{d}\eta\,D^2 (\Psi + \Phi)$ & $\frac{3\Omega_{\t{m},z}\Hcal_zr_z-4\Hcal_zr_z+4}{\Hcal^2_zr_z}G\tilde{f}_z\frac{k^2}{3}$\\
\midrule
$A_{\Delta^2}v_{||\t{o}}^2$ & $\frac{A_{\Delta^2} \tilde{f}^2\o k^2}{3}$\\
\midrule
$\begin{gathered} \frac{3\Omega_{\t{m},z}\Hcal_zr_z+4\Hcal^2_zr^2_z-14\Hcal_zr_z+10}{4\Hcal^2_zr^4_z}v^a_{\perp z}v_{a\perp z} \\[6pt]
+\frac{\Hcal_zr_z-1}{\Hcal^2_zr^3_z}D_a \Psi_z v^a_{\perp z}\end{gathered}$ & $\begin{gathered} \bigg [\frac{1}{4r_z}\big(3\Omega_{\t{m},z}\Hcal_zr_z+4\Hcal^2_zr^2_z\\[6pt]
-14\Hcal_zr_z+10\tilde{f}_z\big)\\[6pt]
+(\Hcal_zr_z-1)G\bigg ]\frac{2 \tilde{f}_zk^2}{3\Hcal^2_zr_z}\end{gathered}$\\
\midrule
$\frac{2(\Hcal_zr_z-1)}{\Hcal^2_zr^3_z}v^a_{\perp z}\pa_rv_{a\perp z}$ & $\frac{4(\Hcal_zr_z-1)}{3\Hcal^2_zr^2_z} \tilde{f}^2_z k^2$\\
\midrule
$\frac{\Hcal_zr_z-1}{\Hcal^2_zr^3_z}\pa_rv^{a}_{\perp z} \int_{\eta_z}^{\eta\o}\t{d}\eta\, D_a (\Psi+\Phi)$  & $-\frac{\Hcal_zr_z-1}{\Hcal^2_zr_z}\frac{4G\tilde{f}_zk^2}{3}$\\
\midrule
$-\Hcal\o \frac{3\Omega_{\t{m},z}\Hcal_zr_z-2\Hcal_zr_z+2}{2\Hcal^2_zr^2_z}\int_{\eta_\t{in}}^{{\eta\o}}\t{d}\eta\, a \Phi^{(2)}$ & $-\frac{\Hcal\o}{2}\frac{3\Omega_{\t{m},z}\Hcal_zr_z-2\Hcal_zr_z+2}{2\Hcal^2_zr^2_z}I_{\mc{B},\t{o}}k^2$ \\
\midrule
$-\Hcal\o \frac{3\Omega_{\t{m},z}\Hcal_zr_z-2\Hcal_zr_z+2}{4\Hcal^2_zr^2_z}\int_{\eta_\t{in}}^{{\eta\o}}\t{d}\eta\, a v^2_{||}$ & $-\Hcal\o \frac{3\Omega_{\t{m},z}\Hcal_zr_z-2\Hcal_zr_z+2}{4\Hcal^2_zr^2_z}I_{v,\t{o}}k^2$\\
\midrule
$-\frac{3\Omega_{\t{m},z}\Hcal_zr_z-2\Hcal_zr_z+2}{2\Hcal^2_zr^2_z}\Psi^{(2)}\o$ &$-\frac{3\Omega_{\t{m},z}\Hcal_zr_z-2\Hcal_zr_z+2}{4\Hcal^2_zr^2_z}\mc{B}\o k^2$\\
\midrule
$\frac{3\Omega_{\t{m},z}\Hcal_zr_z-2\Hcal_zr_z+2}{4\Hcal^2_zr^2_z} v^2_{||\t{o}}$ & $\frac{3\Omega_{\t{m},z}\Hcal_zr_z-2\Hcal_zr_z+2}{12\Hcal^2_zr^2_z}\tilde{f}^2\o k^2$\\
\midrule
$\frac{1}{\Hcal_zr^2_z}\int_{\eta_\t{in}}^{\eta\o}\t{d}\eta\, a \left (\Phi^{(2)}+\frac{1}{2} v^2_{||}\right)$ & $\frac{k^2}{2\Hcal_zr^2_z}\left(I_{\mc{B}, \t{o}}+I_{v,\t{o}}\right)$\\
\midrule
$-\frac{1}{\Hcal_zr^2_z}\int_{\eta_z}^{\eta\o}\t{d}\eta\, \Psi^{(2)}$ & $-\frac{k^2}{2\Hcal_zr^2_z} \int_{\eta_z}^{\eta\o}\t{d}\eta\, \mc{B}$ \\
\midrule
$\frac{1}{\Hcal_zr_z}\Phi^{(2)}_z+\frac{3\Omega_{\t{m},z}\Hcal_zr_z+2}{2\Hcal^2_zr^2_z}\Psi^{(2)}_z$ & $\frac{\mc{B}_z}{2\Hcal_zr_z}k^2+\frac{3\Omega_{\t{m},z}\Hcal_zr_z+2}{4\Hcal^2_zr^2_z}\mc{B}_zk^2$\\
\midrule
$\frac{1}{\Hcal^2_zr_z}\pa_\eta \Psi^{(2)}_z$ & $\frac{\mc{B}^\pr_z}{2\Hcal^2_zr_z}k^2$\\
\midrule
$\frac{1}{\Hcal^3_zr_z}\left [\left ( \Hcal_zr_z+1\right )v_{||z}\pa_\eta\pa_r \Psi_z -\left ( \Hcal_zr_z-2\right )\pa_\eta \Psi_z \pa_r v_{||z}\right ]$ &$\frac{\tilde{f}_z G^\pr k^2 }{3\Hcal^3_zr_z}\left ( 2\Hcal_zr_z-1\right ) $ \\
\bottomrule
\end{tabular}

\caption{Leading  terms of $ E^{(2)}_\t{eff}(z)$ and their corresponding $k^2$-enhanced spectral coefficients.}
\label{tab:leadingk2}
\end{table}

\newpage

\bibliographystyle{JHEP}
\bibliography{references}

\end{document}